\documentclass[a4paper,11pt]{article}
\pdfoutput=1 
\usepackage{jheppub} 
\makeatletter
\renewcommand{\@fpheader}{}
\makeatother
\usepackage{yhmath}
\usepackage{setspace}
\usepackage{amsmath,amssymb}
\usepackage{xcolor} 
\usepackage{tikz}
\usetikzlibrary{arrows.meta,decorations.markings}
\usepackage{graphicx}
\usepackage{wrapfig}
\usepackage{caption}
\usepackage{subcaption}
\usepackage{hyperref}
\usepackage{natbib}
\usetikzlibrary{arrows}

\usepackage{empheq}
\usepackage{empheq}
\definecolor{refkey}{gray}{0.45}
\definecolor{labelkey}{RGB}{155,48,48}
\definecolor{UI_blue}{RGB}{32, 64, 151}
\definecolor{UI_red}{RGB}{187, 62, 24}
\definecolor{UI_blue2}{RGB}{0, 84, 147}
\definecolor{UI_red2}{RGB}{159, 32, 66}
\definecolor{UI_gray}{RGB}{169, 169, 169}
\definecolor{UI_sepia}{RGB}{112, 66, 20}
\definecolor{UI_bittersweet}{RGB}{254, 111, 94}
\definecolor{UI_emerald}{RGB}{80, 200, 120}
\definecolor{UI_olivegreen}{RGB}{181, 179, 92}
\definecolor{UI_cadetblue}{RGB}{95, 158, 160}
\definecolor{UI_fuchsia}{RGB}{255, 0, 255}
\definecolor{UI_midnightblue}{RGB}{25, 25, 112}
\definecolor{UI_royalblue}{RGB}{0,35, 102}
\definecolor{UI_periwinkle}{RGB}{204, 204, 255}
\definecolor{UI_redorange}{RGB}{255, 83, 73}
\definecolor{UI_brickred}{RGB}{203,65,84}	
\definecolor{UI_forestgreen}{RGB}{34, 139, 34}
\definecolor{UI_rubinered}{cmyk}{0,1,0.13,0}
\definecolor{UI_tan}{RGB}{210,180,140}	
\definecolor{UI_burlywood}{RGB}{222,184,135}
\definecolor{UI_burlywood}{RGB}{192,64,0}
\definecolor{UI_darkorchid}{RGB}{153,50,204}
\definecolor{tealblue}{RGB}{0,128,128}

\definecolor{brickredRGB}{RGB}{196,30,58}
\definecolor{redvioletRGB}{RGB}{220,20,60}
\definecolor{maroonRGB}{RGB}{128,0,0}
\definecolor{wildstrawberryRGB}{RGB}{255,105,180}
\definecolor{rubineredRGB}{RGB}{255,20,147}
\definecolor{mahoganyRGB}{RGB}{224,17,95}

\definecolor{midnightblueRGB}{RGB}{0,0,139}
\definecolor{royalblueRGB}{RGB}{65,105,225}
\definecolor{ceruleanRGB}{RGB}{30,144,255}
\definecolor{bluevioletRGB}{RGB}{123,104,238}
\definecolor{violetRGB}{RGB}{128,0,128}
\definecolor{orchidRGB}{RGB}{148,0,211}

\definecolor{forestgreenRGB}{RGB}{34,139,34}
\definecolor{junglegreenRGB}{RGB}{0,168,107}
\definecolor{yellowgreenRGB}{RGB}{50,205,50}
\definecolor{emeraldRGB}{RGB}{80,200,120}
\definecolor{tealblueRGB}{RGB}{0,128,128}
\definecolor{olivegreenRGB}{RGB}{128,128,0}

\definecolor{orangeRGB}{RGB}{255,140,0}
\definecolor{burntorangeRGB}{RGB}{210,105,30}
\definecolor{goldenrodRGB}{RGB}{218,165,32}
\definecolor{rawSiennaRGB}{RGB}{160,82,45}
\definecolor{dandelionRGB}{RGB}{184,134,11}

\usepackage{mathtools}
\usepackage{physics}
\usepackage{simplewick}
\usepackage[obeyFinal]{todonotes}

\usepackage{amsthm}
\newtheorem{theorem}{Theorem}[section]

\newtheorem{proposition}[theorem]{Proposition}
\newtheorem{corollary}{Corollary}[section]

\newcounter{propositionlemma}

\renewcommand{\thepropositionlemma}{%
	\thetheorem.\arabic{propositionlemma}%
}

\newenvironment{propositionlemma}
{%
	\refstepcounter{propositionlemma}%
	\par\noindent
	\textbf{Lemma \thepropositionlemma.}\itshape
}
{%
	\par
}

\def\Tr{\text{Tr}}

\def\bl{\beta_L}
\def\br{\beta_R}
\def\bz{\beta_0}
\def\b0{\beta_0}

\def\dbl{\frac{4\pi^2}{\beta_L}}
\def\dbr{\frac{4\pi^2}{\beta_R}}
\def\dbz{\frac{4\pi^2}{\beta_0}}
\def\db0{\frac{4\pi^2}{\beta_0}}

\def\db{\frac{4\pi^2}{\beta}}

\def\b0p{\frac{4\pi^2}{\beta_0}}

\def\dbla{\frac{4\pi^2A}{\beta_L}}
\def\dbra{\frac{4\pi^2A}{\beta_R}}

\def\b0pa{\frac{4\pi^2A}{\beta_0}}

\def\lfb{\left(}
\def\rfb{\right)}

\def\beq{\begin{eqnarray}}\def\eeq{\end{eqnarray}}
\def\be{\begin{equation}}\def\ee{\end{equation}}

\def\mes[#1]{d^{3}{#1}}

\reversemarginpar

\author{Indranil Dey}
\affiliation{\it Department of Theoretical Physics,
	Tata Institute of Fundamental Research,\\  Colaba, Mumbai, India, 400005\\}
\emailAdd{indranil.dey@tifr.res.in}

\vspace{1cm}

\abstract{We study the large spin spectrum of bosonic unitary 2d CFTs at fixed $c>1$ with a discrete spectrum, a unique normalizable vacuum and faithful discrete finite global symmetries, assuming strictly positive non-vacuum twist gaps in all defect sectors, including the untwisted sector. For invertible non-anomalous, anomalous, and non-invertible symmetries, we show that  the spectral density of spin-$J$ Virasoro primaries in each symmetry-resolved sector exhibits a universal Cardy-like asymptotic behaviour at large spin scaling as $\frac{1}{\sqrt{2J}}\exp(4\pi\sqrt{\frac{(c-1)J}{24}})$ with a sector and central charge dependent prefactor, while smeared against a half-twist window \([h_*-\lambda,h_*+\lambda]\) that lies at or above $(c-1)/24$. The width of the twist window may shrink to order $J^{-1/4+\epsilon}$ for any fixed $0<\epsilon<1/4$. The asymptotic number of large spin Virasoro primary states also exhibits universal Cardy-like behaviour and vanishing maximal spacing between two adjacent states in every symmetry resolved sector. The twist gaps in all symmetry-resolved and defect sectors for the three types of symmetries considered are proved to be bounded above by $(c-1)/12$.}

\title{Discrete Symmetry Resolved Spectral Universality at Large Spin}

\preprint{\parbox{3cm}{TIFR/TH/26-22}}

\begin{document}
	\maketitle

	\section{Introduction}
	In conformal field theories, locality, unitarity and crossing symmetry constrain the physical observables. These often lead to interesting universal structures which do not depend on the microscopic details of the theory. In 2d CFTs, a standard example is the Cardy formula which relates the asymptotic density of high energy states to the central charge $c$ of the theory \cite{Cardy1986}. More precisely, it provides a universal asymptotic expression for the microcanonical entropy, which is the logarithm of the number of states within a window $(\Delta-\delta,\Delta+\delta)$ for a sufficiently wide fixed half-width \(\delta\) around a given large scaling dimension $\Delta$ in terms of $c$ 
	\begin{equation}
		S_{\delta}(\Delta)=2\pi\sqrt{\frac{c\Delta}{3}}+O(\log \Delta).\quad \quad (\Delta\to\infty)
	\end{equation}
	There are many literatures on universal high-energy behaviour in 2d CFTs and quantum field theories, some of which are \cite{Kraus_2017, Cardy_2017, Das:2017cnq, MukhametzhanovZhiboedov,Mukhametzhanov_2020, PalSun2020, Pal_2020, Ganguly_2020, HarlowOoguri2021, cao2023}. While Cardy's original analysis focuses on the asymptotic spectrum at large scaling dimension in a two dimensional CFT on a torus, a complementary direction that reproduces Cardy-like universal behaviour is the large-spin regime. Unlike the conventional Cardy-limit, here one considers CFT operators whose spin becomes arbitrarily large while their twist remains finite. A series of papers have demonstrated the appearance of Cardy-like behaviour of some physical observables in this new regime using  modular invariance along with unitarity, strictly positive non-vacuum twist gap and a normalizable vacuum, see \cite{Benjamin_2019,Pal_2020, PQRychkov, Pal_2024, PalQiaoRees2025}. 
	An interesting semi-universal behaviour has also been obtained in $d$ dimensional CFTs, see \cite{Anand_2026}.A universal bound on the scaling dimension of the lightest nontrivial primary operator is obtained in \cite{Hellerman2009}. For a bosonic CFT with $c_L=c_R=c$, we assume the untwisted torus partition function to be modular invariant. S-modular invariance can be interpreted as a completeness condition on the spectrum, in terms of Haag duality, see \cite{benedetti2024}. 
	
	Now, lets consider CFTs with additional symmetries. Finite discrete global symmetries  come up in different areas like lattice models, statistical and spin systems and so on. In two dimensions, such symmetries are generally represented by topological defect lines. For an ordinary finite-group symmetry $G$, these lines are invertible and are labeled by the elements of $G$. The symmetry is non-anomalous when their associativity property is cohomologically trivial, whereas an anomalous symmetry possesses a nontrivial cohomology class which encodes an 't Hooft anomaly. More generally, the topological lines may form a unitary fusion category $\mathcal C$ whose simple objects need not be invertible, hence describing genuinely non-invertible symmetries. In the fusion category formalism, an ordinary finite-group symmetry  corresponds to the pointed fusion category
	$\operatorname{Vec}_{G}^{\omega}$. A nontrivial class \(([\omega]\neq [1])\) gives an anomalous symmetry. For the trivial class one can choose \(\omega = 1\).
	
	In the presence of this finite global symmetry \cite{PalSun2020, HarlowOoguri2021, Mag_n_2021, Lin:2022etc, cao2023}, the torus path integrals involving the topological lines form a family of defect partition functions. These partition functions are generally not individually modular invariant, rather, they transform covariantly among themselves under the modular group \cite{Chang:2018iay,Lin2019}. For an ordinary finite-group symmetry, a line wrapping the spatial circle of a rectangular torus at fixed Euclidean time acts as the symmetry operator on the Hilbert space. This statement applies to both non-anomalous and anomalous finite-group symmetries. For a genuinely non-invertible symmetry, the spatial line represents a conserved topological operator which is generally not unitary and does not necessarily have an inverse.
	
	 Modular \(S\)-transformation exchanges the spatial and Euclidean-time cycles of the torus. In the simplest configuration, a topological line along the spatial cycle acting as an operator in the untwisted Hilbert space is mapped to a temporal line defining the corresponding defect Hilbert space. More generally, if a temporal line \(g\) defines a defect sector \(\mathcal H_g\) and a commuting line \(h\) wraps the spatial cycle as an operator insertion, then under modular \(S\) their roles are exchanged. Now, the \(h\)-line, with the orientation determined by convention, defines the dual defect sector, while the \(g\)-line becomes an operator insertion in that sector. For anomalous finite-group symmetries, this relation is modular covariant and can carry anomaly-dependent phases. For non-invertible symmetries, the refined defect partition functions are labelled by defect sectors and tube-algebra informations, and modular \(S\) generally acts through a matrix that mixes them linearly. 
	
	Here, we consider bosonic unitary 2d CFTs at fixed \(c > 1\) with a discrete spectrum, convergent thermal traces, a unique normalizable vacuum and a faithful finite discrete global symmetry. We assume strictly positive gaps in the non-vacuum primary twist in all the defect Hilbert spaces including the identity defect sector. The existence of such a symmetry leads to a decomposition of the entire Hilbert space into different ``symmetry sectors". In this basic set up, the purpose of the present work is to demonstrate a universal Cardy-like asymptotic behaviour of the large spin spectrum within each symmetry resolved sector, primarily keeping the central charge $c$ of the theory finite. This paper extends the analysis of \cite{PalQiaoRees2025} where the universality of large spin spectral density was established in any fixed twist interval at or above $\frac{c-1}{12}$ for a modular invariant unitary $c>1$ 2d CFT with appropriate sparseness condition, but without any additional symmetry. Note that the twist of a primary operator in a CFT is defined as 
	\begin{equation}
		\label{twstdef}
		\tau=\Delta-|J|=2\min(h,\bar{h})
	\end{equation}

	In section \ref{sec2} to \ref{cons}, we broadly discuss the large spin analysis for the non-anomalous symmetries, and in section \ref{sec:extensions}, we extend the analysis for the anomalous and further for the non-invertible symmetries, and from there, we recover the non-anomalous analysis by specialization.
	In section \ref{sec2}, we give a preliminary idea about the CFTs specified above with additional non-anomalous finite symmetries, describe the concept of modular covariance, topological defect lines, defect Hilbert space and symmetry-resolved partition functions.
	
	In section \ref{lspin}, we give a basic estimate of the large spin spectral density to motivate a rigorous proof of the universal Cardy-like behaviour of the density of states. 
	In section \ref{lapF} we formulate the analysis by introducing the spin-$J$ spectral density for a particular symmetry sector $\alpha$, through its Laplace transformed representation, $F_{\alpha}(\bl,J)$ and obtain universal large spin asymptotic upper bounds on its vacuum and non-vacuum part. Section \ref{smr} uses the bounds and large spin asymptotics derived in the earlier section and perform inverse Laplace transform smeared against a smooth test function compactly supported in twist space and obtains the universality of coarse-grained symmetry resolved spin-$J$ spectral density. Section \ref{cons} proves the consequences of the above analysis which includes the universality of the number of spin$-J$ Virasoro primaries within a shrinking window of twist and the bound on level spacing between adjacent states in the large spin limit. In Section \ref{sec:extensions}, we discuss introductory ideas about the anomalous and non-invertible symmetries and how the analysis we discussed for the non-anomalous case is extended in the invertible anomalous and non-invertible cases. Then, we end this paper with a discussion and acknowledgements in section \ref{discus} and \ref{ackno} respectively. In  Appendix
	\ref{app:nochiral}, we prove the exclusion of twist zero primaries with weights $(0,h_*)$ and $(h_*,0)$ for $h_*>0$ from the Virasoro spectrum for all three types of symmetries considered.\footnote{\label{fn:proof}
		Both proofs for the non-anomalous case are due to Sridip Pal. I extended these arguments to anomalous finite group symmetries and to non-invertible symmetries, recovering his results by specialization.} Appendix \ref{app:twistgap} derives the upper bound on the twist gap in each symmetry resolved and defect sectors for non-anomalous, anomalous and non-invertible symmetries.\textsuperscript{\ref{fn:proof}} Upper bound in the twist gap has been obtained in 2d CFTs without additional symmetry \cite{CollierLinYin2016,Benjamin_2019,PQRychkov},and for a compact unitary 2d CFT with an abelian conserved current ,\cite{BenjaminU1} proves a vanishing twist gap for charged primaries w.r.t the $u(1)\times$ Virasoro algebra. Appendix \ref{dctappen} provides the justification behind applying dominated convergence theorem to prove Proposition \ref{rhojvacc}. Appendix \ref{app:cornerorthogonality}
	derives character orthogonality in case of non-invertible symmetries and then reduces the generic formalism to the anomalous and non-anomalous cases. Appendix \ref{app:partitiontraces} explicitly derives the partition functions for all the three cases of discrete symmetries.\\[10pt]	
	\noindent\textbf{Central Result}\\[7pt]
	\noindent\textbullet\  Let $\rho_{J,\mathrm{sym}}(J+2h)$ denote the spectral density of spin-$J$ Virasoro primaries in a resolved symmetry sector. The label
	$``\mathrm{sym}''$ stands for an ordinary irrep $\alpha$ in the non-anomalous case, a projective irrep $\alpha$ with multiplier $\omega_g$ in the anomalous case, or a tube sector $(\mu,a)$ where $\mu$ is the tube-irrep. associated with the defect sector $a(\mu)$ in the non-invertible case.
	
	In the untwisted sector of a bosonic CFT, $J\in\mathbb Z$. In a tube sector $(\mu,a)$, the Dehn twist acts by a single phase
	$\theta_\mu$ \cite{Lin:2022etc}. With our convention $J=\bar h-h$, this phase is $e^{2\pi i(h-\bar h)}=e^{-2\pi iJ}$. Let $j_\mu\in[0,1)$ be defined by $e^{-2\pi i j_\mu}=\theta_\mu$.
	We therefore take the large-spin limit along $J=j_\mu+n$ with $n\in\mathbb Z$ and $n\to+\infty$. This also applies to the
	projective sector $(\alpha,(g))$ by taking $\mu=([g],\alpha)$, where $[g]$ is the conjugacy class of $g$.\\[-10pt]
	
	 We coarse-grain the symmetry resolved spectral density of spin-$J$ Virasoro primaries over half-twist $h$ with a non-negative smooth function  $\psi_{h_*,\lambda}(h)$ defined in \eqref{scbump} which is compactly supported in the half-twist window $[h_*-\lambda,h_*+\lambda]\subset [A,\infty)$. Then the smeared large spin$-J$ spectral density satisfies
	\begin{equation}
		\label{keyresin}
		\int dh~ \psi_{h_{\ast},\lambda}(h)\rho_{J,sym}(J+2h)\underset{J\to\infty}{=}\frac{1}{2\sqrt{2J}}e^{4\pi\sqrt{AJ}}\left[\int dh~ \psi_{h_{\ast},\lambda}(h)\rho_{c,sym}(h)+o(1)\right]
	\end{equation}
	\begin{equation}
		\label{defa}
		A:=(c-1)/24
	\end{equation}
	The $o(1)$ error in \eqref{keyresin} tends to zero uniformly at large spin  for $h_*$ in any fixed compact interval\footnote{ Here, $o(1)$ denotes a quantity that tends to zero as
		$J\to\infty$, whereas $O(1)$ denotes a quantity whose absolute value
		is bounded by a $J$-independent constant for all sufficiently large
		$J$ and need not tend to zero.} and for the width of the window satisfying
	\begin{equation}
		\frac{\delta}{J^{1/4-\epsilon}}\leqslant \lambda\leqslant \lambda_0\qquad (0<\epsilon<1/4,~\delta>0~{\rm fixed})
	\end{equation}
	The upper bound $\lambda_0$ is a fixed positive  quantity independent of $J$. In \eqref{keyresin}, $\rho_{c,sym}(h)$ is given by 
	\begin{equation}
		\label{nonrhocal}
		\begin{split}
			\rho_{c,sym}(h) = 
			\begin{cases}
				\rho_{c,\alpha}(h)=\frac{d_\alpha^2}{|G|}\,\rho_c(h),
				& {\rm non-anomalous}
				\\ \\
				\rho_{c,\alpha}^{(g)}(h)=\frac{(d_\alpha^{(g)})^2}{|C_G(g)|}\,\rho_c(h) & {\rm anomalous}
				\\ \\
				\rho_{c,\mu,a}(h)=\frac{n_{\mu,a}d_\mu}{\mathrm{Dim}(\mathcal C)}\,\rho_c(h)& {\rm non-invertible}
			\end{cases}
		\end{split}	
	\end{equation}
	with $\rho_{c}(h)$ taking the form
	\begin{equation}
		\label{rhochdef}
		\begin{split}
			\rho_{c}(h) = 
			\begin{cases}
				\sqrt{\frac{2}{h-A}}
				\left\{\cosh{(4\pi\sqrt{A(h-A)})}-\cosh{(4\pi\sqrt{(A-1)(h-A)})}\right\}
				& h> A
				\\ \\
				~0 & h\leqslant A
			\end{cases}
		\end{split}	
	\end{equation}
	For an anomalous finite-group symmetry, the normalized three-cocycle $\omega$ represents a nontrivial class $[\omega]\neq [1]$.
	In the $g$-twisted Hilbert space $\mathcal H_g$ where $g$ labels a generic element of the group $G$, the centralizer $C_G(g)=\{k\in G:kg=gk\}$ acts projectively with multiplier $\omega_g$ induced by $\omega$. We denote the dimension of a
	projective irrep $\alpha$ by $d_\alpha^{(g)}$.
	
	For a non-anomalous symmetry, we choose $\omega=1$, so the multipliers $\omega_g$ are trivial. The non-anomalous result in \eqref{nonrhocal} corresponds to the untwisted sector $g=e$ of the anomalous symmetries. Here $C_G(e)=G$ and $d_\alpha^{(e)}=d_\alpha$ where $e$ is the identity element and $d_{\alpha}$ is the dimension of the ordinary irrep.
	$\alpha$ of $G$.
	
	More generally, a unitary fusion category $\mathcal C$ describes fusion of topological lines. If for at least one simple line there is no inverse under fusion then the symmetry is non-invertible. A simple line $a$ defines a defect Hilbert space $\mathcal H_a$. The irreps. of the tube algebra are labelled by simple objects $\mu$ of the Drinfeld centre $Z(\mathcal C)$. The integer $n_{\mu,a}$ is the dimension of the $a$-component of the tube irrep $\mu$, and the sector $(\mu,a)$ exists when $n_{\mu,a}>0$ \cite{Lin:2022etc}. Here $d_\mu$ and $d_a$ are quantum dimensions, and $\mathrm{Dim}(\mathcal C)=\sum_a d_a^2$.
	
	When all simple lines are invertible, $\mathcal C$ reduces to the pointed category $\mathrm{Vec}_G^\omega$. In this case, $\mu=([g],\alpha)$, $n_{\mu,g}=d_\alpha^{(g)}$, $d_\mu=|[g]|d_\alpha^{(g)}$, and $\mathrm{Dim}(\mathcal C)=|G|$. Using $|[g]|=|G|/|C_G(g)|$, the fusion-category coefficient reduces to
	$(d_\alpha^{(g)})^2/|C_G(g)|$ for the anomalous case. Further choosing $\omega=1$ and $g=e$
	specializes to the non-anomalous coefficient $d_\alpha^2/|G|$.\\[-1pt]

	 \noindent\textbullet\ As a consequence of the above result, we estimate the number of Virasoro Spin-$J$ primary states for non-anomalous, anomalous and non-invertible symmetries in each of their respective symmetry sectors , schematically written as $\mathcal{N}_{sym}(h_{\ast},\delta,\gamma,J)$ within a half-twist interval $h\in [h_{\ast}-\delta J^{-\gamma},h_{\ast}+\delta J^{-\gamma}]$ with $\delta>0$ and $\gamma\in [0,1/4)$
	\begin{equation}
		\lim_{J\to\infty}\left[\sqrt{2J}e^{-4\pi\sqrt{AJ}} J^{\gamma}\mathcal{N}_{sym}(h_{\ast},\delta,\gamma,J)\right]=
		\begin{cases}
			\int_{h_{\ast}-\delta}^{h_{\ast}+\delta} dh\, \rho_{c,sym}(h), & \gamma=0\\
			2\delta \rho_{c,sym}(h_{\ast}), & \gamma \in (0,1/4)	
		\end{cases}
	\end{equation}
	where $\mathcal{N}_{sym}(h_{\ast},\delta,\gamma,J)$ refers to $\mathcal{N}_{\alpha}(h_{\ast},\delta,\gamma,J)$, $\mathcal{N}_{\alpha,(g)}(h_{\ast},\delta,\gamma,J)$ and $\mathcal{N}_{\mu,a}(h_{\ast},\delta,\gamma,J)$ for non-anomalous, anomalous and non-invertible symmetries respectively.\\[-2pt]
	
	\noindent\textbullet\ If $\ell_{J,sym}(a,b)$ be the maximum spacing between two adjacent spin-$J$ states with half-twist such that $h\in (a,b)$ with $A<a<b<\infty$ in the corresponding symmetry sectors of non-anomalous, anomalous and non-invertible symmetries, then in the large spin limit
	\begin{equation}
		\lim_{J\to\infty}J^{1/4-\epsilon}\ell_{J,sym}(a,b)=0, \qquad \epsilon>0
	\end{equation}

	 \noindent\textbullet\ Strictly positive non-vacuum twist gaps of all the defect sectors including the identity defect are shown to satisfy the same upper bound, $\frac{c-1}{12}$, in each individual symmetry sector, see Appendix \ref{app:twistgap}.
	
		\section{Non-Anomalous Discrete Symmetries and Defect Hilbert Spaces}\label{sec2}
	
	Here, we will give a brief review of the action of finite non-anomalous discrete symmetries on the standard modular-invariant 2d CFT partition function on a torus. In this analysis we assume that the vacuum is unique and normalizable, the symmetry acts faithfully, and that the non-vacuum primary twist gaps in all defect sectors, including the untwisted sector, are strictly positive.
	
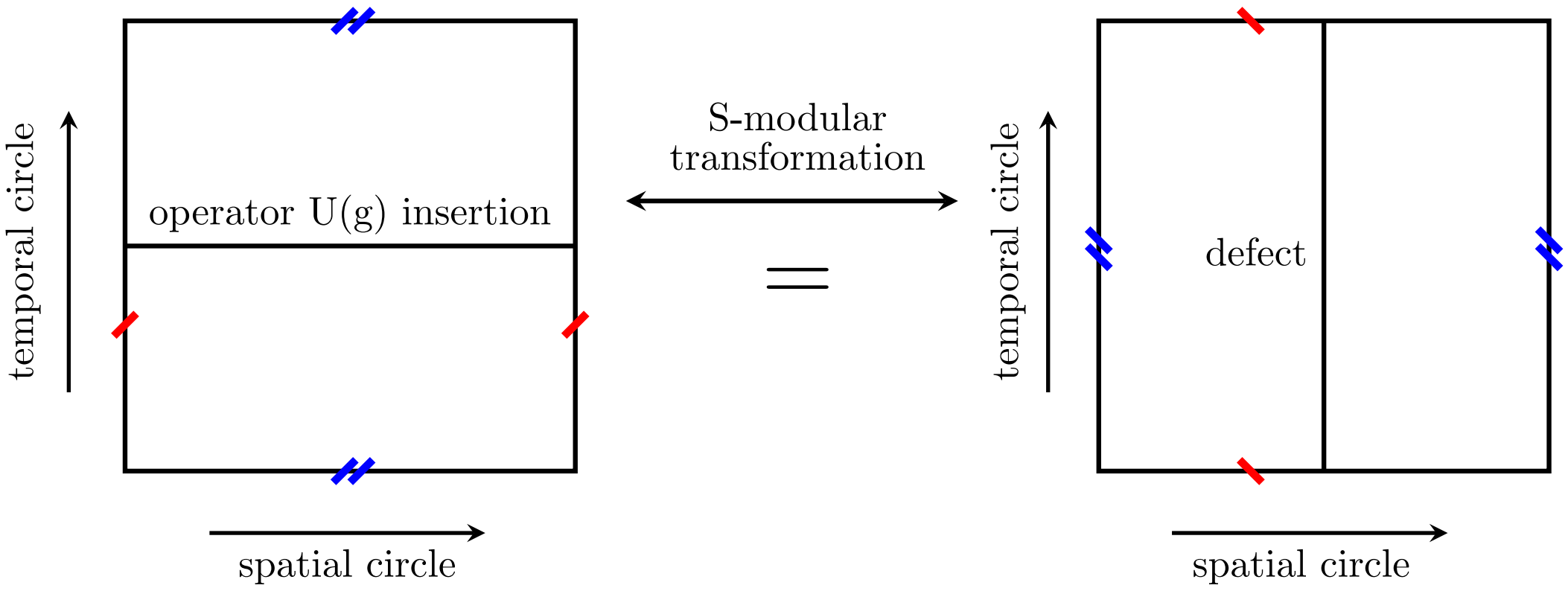
\begin{figure}[ht]
		\centering
		
		\begin{tikzpicture}[
			line width=1.2pt,
			>=stealth,
			scale=1
			]
			
			
			\begin{scope}[xshift=-0.45cm]
				
				\draw (0.8,0.5) rectangle (4.8,4.5);
				
				\draw (0.8,2.5) -- (4.8,2.5);
				
				\node at (2.8,2.78) {\small ${\rm operator~U(g)~insertion}$};

				
				\draw[red, line width=2pt]
				(0.70,1.70) -- (0.90,1.90);
				
				\draw[red, line width=2pt]
				(4.70,1.70) -- (4.90,1.90);

				
				\draw[blue, line width=2pt]
				(2.65,4.40) -- (2.85,4.60);
				
				\draw[blue, line width=2pt]
				(2.80,4.40) -- (3.0,4.60);
				
				\draw[blue, line width=2pt]
				(2.65,0.40) -- (2.85,0.60);
				
				\draw[blue, line width=2pt]
				(2.80,0.40) -- (3.0,0.60);

				
				\draw[->, line width=1pt]
				(1.55,-0.05) -- (4.00,-0.05);
				
				\node at (2.775,-0.35)
				{\small spatial circle};

				
				\draw[->, line width=1pt]
				(0.3,1.20) -- (0.3,3.70);
				
				\node[
				rotate=90,
				anchor=south
				] at (0.2,2.45)
				{\small temporal circle};
				
			\end{scope}

			
			\begin{scope}[xshift=-0.25cm]
				
				\draw[<->, line width=1.2pt]
				(5.05,2.9) -- (8.00,2.9);
				
				\node at (6.575,3.65)
				{\small S-modular};
				
				\node at (6.575,3.30)
				{\small transformation};
				
				\node at (6.575,2.15)
				{\Huge $=$};
				
			\end{scope}

			
			\draw (9,0.5) rectangle (13,4.5);
			
			\draw (11,0.5) -- (11,4.5);
			
			\node at (10.4,2.45)
			{\small ${\rm defect}$};

			
			\draw[red, line width=2pt]
			(10.45,4.40) -- (10.25,4.60);
			
			\draw[red, line width=2pt]
			(10.45,0.40) -- (10.25,0.60);

			
			\draw[blue, line width=2pt]
			(8.90,2.65) -- (9.10,2.45);
			
			\draw[blue, line width=2pt]
			(8.90,2.50) -- (9.10,2.30);
			
			\draw[blue, line width=2pt]
			(12.90,2.65) -- (13.10,2.45);
			
			\draw[blue, line width=2pt]
			(12.90,2.50) -- (13.10,2.30);

			
			\draw[->, line width=1pt]
			(9.65,-0.05) -- (12.10,-0.05);
			
			\node at (10.8,-0.35)
			{\small spatial circle};

			
			\draw[->, line width=1pt]
			(8.55,1.20) -- (8.55,3.70);
			
			\node[
			rotate=90,
			anchor=south
			] at (8.5,2.45)
			{\small temporal circle};
			
		\end{tikzpicture}
		
		\caption{\vspace{0.15cm} The left diagram refers to $Z^g(\bl,\br)$ where one inserts symmetry operator along the spatial circle within the original Hilbert space. The right diagram refers to $Z_g\left(\dbl,\dbr\right)$ where the TDL lies along the temporal circle causing defect in the Hilbert space.
		}
		\label{fig:smod}
		
	\end{figure}

	For a finite group $G$, the symmetry operator $U(g)$ acts unitarily on the identity-defect Hilbert space $\mathcal H\equiv\mathcal H_e$. The associated partition function with an insertion lives in the untwisted sector
	\begin{equation}
		Z^g(\bl,\br)=\Tr_{\mathcal H}\!\left[U(g)e^{-\bl(L_0-c/24)-\br(\bar L_0-c/24)}\right],\label{untwdef}
	\end{equation}
	In the path-integral formalism, $U(g)$ is represented by a topological defect line (TDL) along the spatial circle \cite{Petkova_2001} of the rectangular torus. The TDLs commute with the Virasoro generators. Under S-modular transformation, the temporal and spatial circles of the torus are exchanged. Therefore, after S-modular transformation, the TDL initially aligned along the spatial circle in the direct channel, is rotated to align along the temporal circle, forming a defect at one point on  the spatial circle of the torus, see figure \ref{fig:smod}. This amounts to considering trace over a Hilbert space with a twisted boundary condition without any insertion of symmetry operator. This new g-twisted Hilbert space is called the ``Defect Hilbert Space ($\mathcal{H}_g$)" and the associated partition function is called $g$-twisted partition function defined as 
	\begin{equation}
		Z_g\left(\bl,\br\right)=\Tr_{\mathcal H_g}\!\left[e^{-\bl(L_0-c/24)-\br(\bar L_0-c/24)}\right]\label{twdef}
	\end{equation}
	Therefore, the covariant relation under the S-modular transformation is \cite{Chang:2018iay,PalSun2020}
	\begin{equation}
		\label{modzdfct}
		Z^g(\bl,\br)=Z_g\lfb\dbl,\dbr\rfb
	\end{equation}
	
	Substituting $g=e$ in \eqref{modzdfct}, we recover the usual modular-invariant partition function which is the one in the absence of any additional symmetry. The presence of additional discrete non-anomalous symmetry group decomposes the total Hilbert space of the theory into several finite number of symmetry resolved Hilbert spaces $\mathcal{H}_{\alpha}$ labelled by associated ordinary irreducible representation $\alpha$. The corresponding symmetry resolved  partition function $Z_{\alpha}$ is defined as
	\begin{equation}\label{sec2:resolvedtrace}
		Z_\alpha(\bl,\br)=\Tr_{\mathcal H_{\alpha}}\!\left[ e^{-\bl(L_0-c/24)-\br(\bar L_0-c/24)}\right],
	\end{equation}
	In appendix \ref{app:nochiral} we show that Virasoro primaries of weights $(h,0)$ or $(0,\bar h)$, $h_*>0$, are absent in any sector. The proof is described in detail for the non-invertible symmetry and then specializes to the anomalous and non-anomalous finite groups. So there are no Virasoro primaries of type $(0,h_*)$ or $(h_*,0)$ in the spectrum of any of the non-anomalous partition functions. Moreover, in any pure defect Hilbert space associated with a non-identity group element, the $(0,0)$ state is excluded, see \cite{PalSun2020}\cite{Lin2019}.
	Based on these informations, explicit evaluation of these traces is shown in Appendix \ref{app:partitiontraces}, with the non-anomalous specialization from the formalism of  anomalous symmetries is given in Appendix \ref{partnonanom}. Comparing the functional form of $Z^g$ and $Z_{\alpha}$ as obtained in Appendix \ref{app:partitiontraces}, we obtain
	\begin{equation}
		\label{sec2:characterexpansion}
		Z^g(\bl,\br)=\sum_\gamma\frac{\chi_\gamma(g)}{d_\gamma}Z_\gamma(\bl,\br).
	\end{equation}
	where $\gamma$ labels the ordinary irrep., $d_{\alpha}$ is the dimensionality and $\chi_{\alpha}(g)$ is the character of the irrep.
	\begin{equation}
		\label{chrdef}
		\chi_{\alpha}(g)=\Tr[\pi_{\alpha}(U(g))]
	\end{equation}
	Here, $\pi_{\alpha}(U(g))$ is the matrix representation of $U(g)$ in the symmetry sector$-\alpha$. Using character orthogonality, 
	\begin{equation}
		\label{chronon}
		\frac{1}{|G|}\sum_{g\in G}\chi_\alpha(g)^*\chi_\gamma(g)=\delta_{\alpha\gamma}
	\end{equation}
	in \eqref{sec2:characterexpansion}, we obtain
	\begin{equation}\label{zalexp}
		Z_\alpha(\bl,\br)=\frac{d_\alpha}{|G|}\sum_{g\in G}\chi_\alpha(g)^*Z^g(\bl,\br).
	\end{equation}
	This orthogonality theorem in \eqref{chronon} is derived in Appendix \ref{app:cornerorthogonality} by specialization from the non-invertible case; see \eqref{co:nonanomalousorthogonality}. Explicit functional form of the partition functions in \eqref{untwdef} and \eqref{modzdfct} are given by\\[-15pt] 
	\begin{multline}\label{zupl}
		Z^g(\bl,\br)=\frac{e^{(\bl+\br)A}}{\eta(\bl)\eta(\br)}\Biggl[(1-e^{-\bl})(1-e^{-\br})\\
		+\int_T^\infty dh\int_T^\infty d\bar h\,
		\underbrace{\left(\sum_\gamma\frac{\chi_\gamma(g)}{d_\gamma}\rho_\gamma(h,\bar h)\right)}_{\rho_g^{\rm ins}(h,\bar h)}e^{-\bl h-\br\bar h}\Biggr],
	\end{multline}
	\\[-40pt]
	\begin{multline}\label{zalpha}
		Z_\alpha(\bl,\br)=\frac{e^{(\bl+\br)A}}{\eta(\bl)\eta(\br)}\Biggl[\delta_{\alpha,\alpha_0}(1-e^{-\bl})(1-e^{-\br})\\
		+\int_{t_\alpha}^\infty dh\int_{t_\alpha}^\infty d\bar h\,\rho_\alpha(h,\bar h)e^{-\bl h-\br\bar h}\Biggr].
	\end{multline}
	$\gamma$ labels the usual irrep in \eqref{zupl}. Here $\rho_g^{\rm ins}(h,\bar h)$ is a complex quantity such that $|\rho_g^{\rm ins}(h,\bar h)|\leqslant\sum_\gamma\rho_\gamma(h,\bar h)$, which follows from the fact that
	\begin{equation}
		\label{chibound}
		|\chi_\gamma(g)|\leqslant d_\gamma
	\end{equation}
	The quantity 2T is the twist gap of the untwisted partition function, related to the twist gap in the ordinary symmetry sector $2t_{\alpha}$ as
	\begin{equation}
		\label{Talpharel}
		T=\min_\alpha t_\alpha
	\end{equation}
	which is independent of $g$. In Appendix \ref{app:twistgap}, we prove that the above half-twist gaps which are assumed to be strictly positive, have the same upper bound
	\begin{equation}
		\label{tboun}
		0<T\leqslant A\quad {\rm and }\quad 0<t_{\alpha}\leqslant A
	\end{equation}
	In \eqref{zalpha}, $\alpha_0$ is the trivial ordinary irrep, with $d_{\alpha_0}=1$.The quantity $\rho_{\alpha}(h,\bar{h})$ in \eqref{zalpha} can be written as 
	\begin{equation}
		\label{rhojalpdef}
		\rho_{\alpha}(h,\bar{h})=2\sum_{J\in \mathbb{Z}} \rho_{J,\alpha}(h+\bar{h})\delta(J-\bar{h}+h)
	\end{equation}
	where $\rho_{J,\alpha}(J+2h)$ is the density of spin-J states in the ordinary irrep. sector $\alpha$.
	The factor of 2 in \eqref{rhojalpdef} ensures that
	\begin{equation}
		\label{rhoalpnon}
		\rho_{\alpha}(h,\bar{h})=\sum_{\substack{k\in\mathcal{H}_{\alpha}\\\text{individual states}}} \delta(h-h_{\alpha,k})\delta(\bar{h}-\bar{h}_{\alpha,k})=d_{\alpha}\sum_{\substack{i\in\mathcal{H}_{\alpha}\\\text{multiplets}}} \delta(h-h_{\alpha,i})\delta(\bar{h}-\bar{h}_{\alpha,i})
	\end{equation}
	for a discrete spectrum where k is the sum over nonvacuum individual Virasoro primary states and i label the individual nonvacuum Virasoro primary multiplets. Here, $d_{\alpha}$ is the number of states within each multiplet. In our analysis, we have used the following definition of conformal weights of primary operators
	\begin{equation}
		\label{defh}
		h=\frac{1}{2}(\Delta-J) ,~~ \bar{h}=\frac{1}{2}(\Delta+J)
	\end{equation}
	where $\Delta$ being the scaling dimension and $J$ being the spin of the conformal primary operators, which leads to considering $\bar{h}>h$ in the analysis.
	The quantity $\eta(\beta)$ in \eqref{zupl} and \eqref{zalpha} is the Dedekind eta function which provides the descendant contribution:
	\begin{equation}
		\eta(\beta)=e^{-\beta/24}\prod_{n=1}^\infty(1-e^{-n\beta}),\label{dedef}
	\end{equation}
	Dedekind eta in \eqref{dedef} transforms in the following way under S-modular transformation 
	\begin{equation}
		\label{dedtrans}
		\eta(\beta)=\sqrt{\frac{2\pi}{\beta}}\,\eta\left(\db\right)
	\end{equation}
	Similarly, the $g$-twisted partition function in \eqref{modzdfct} takes the form as derived in Appendix \ref{partnonanom}:
	\begin{multline}\label{zdwnl}
		Z_g\left(\dbl,\dbr\right)=\frac{e^{(\dbl+\dbr)A}}{\eta(\dbl)\eta(\dbr)}\Biggl[\delta_{g,e}(1-e^{-\dbl})(1-e^{-\dbr})\\
		+\int_{\mathcal T(g)}^\infty dh\int_{\mathcal T(g)}^\infty d\bar h\,\rho_g(h,\bar h)e^{-\dbl h-\dbr\bar h}\Biggr].
	\end{multline}
	Here $2\mathcal T(g)$ is the non-vacuum primary twist gap in the $g$-defect sector, with $\mathcal T(e)=T$. Their positivity is assumed, while Appendix \ref{app:twistgap} proves the upper bound, implying
	\begin{equation}\label{deftwgpos}
		0<\mathcal T(g)\leqslant A,\qquad g\in G.
	\end{equation}
	So all these twist gaps are bounded above by $2A=(c-1)/12$. Let us define the reduced partition functions as follows
	\begin{equation}\label{hatdef}
		\hat Z^g=\eta(\bl)\eta(\br)Z^g,\qquad
		\hat Z_g=\eta(\bl)\eta(\br)Z_g,\qquad
		\hat Z_\alpha=\eta(\bl)\eta(\br)Z_\alpha,
	\end{equation}
	with common arguments $(\bl,\br)$. Then, equations \eqref{modzdfct} and \eqref{dedtrans}  imply
	\begin{equation}
		\hat Z^g(\bl,\br)=\sqrt{\frac{4\pi^2}{\bl\br}}\,\hat Z_g\left(\dbl,\dbr\right),\label{hatmod}
	\end{equation}
	and similarly, from \eqref{zalpha}, \eqref{zalexp} and \eqref{dedtrans}, one obtains
	\begin{align}
		\hat Z_\alpha&(\bl,\br)=\frac{d_\alpha}{|G|}\sum_{g\in G}\chi_\alpha(g)^*\hat Z^g(\bl,\br).\label{zexp} \\
		&=e^{(\beta_L+\beta_R)A}\left[\delta_{\alpha,\alpha_0}(1-e^{-\beta_L})(1-e^{-\beta_R})+\int_{t_{\alpha}}^{\infty} dh \int_{t_{\alpha}}^{\infty}d\bar{h}~ \rho_{\alpha}(h,\bar{h})e^{-\beta_L h-\beta_R \bar{h}}\right]\label{expzalp}
	\end{align}
	We now study the asymptotic behaviour of spin-$J$ spectral density for an irrep $\alpha$ with this basic set-up. The quantity $\rho_{J,\alpha}(\Delta=J+2h)$ is defined in \eqref{rhojalpdef}.

	\section{A Basic Estimate of Spectral Density}
	\label{lspin}
	As a first step to roughly estimate the large spin asymptotics at fixed twist, we now take the large $\bar{h}$ limit of the density of states, by definition \eqref{twstdef} and \eqref{defh}, while keeping h arbitrarily fixed to some finite value. We can roughly probe this limit by going to its Laplace transformed domain, which is the partition function $Z_{\alpha}$, and exploring the $\beta_R\to0$ regime while keeping $\beta_L$ finite and fixed.
	\begin{proposition}
		\label{vacdom}
		For fixed real $\beta_L>0$, in the limit $\beta_R\to 0^+$, the following approximation holds
		\begin{equation}
			\label{rhocfull}
			\hat{Z}_{\alpha}\,\,\,\raisebox{-2pt}{$\overset{\kern -5pt\beta_R\to0}{\sim}$}\,\,\,\frac{d_{\alpha}}{|G|}\sqrt{\frac{4\pi^2}{\beta_L\beta_R}}\sum_g\chi_{\alpha}^{\ast}(g)\hat{Z}_g^{\rm vac}\left(\dbl,\dbr\right)
		\end{equation}
		where the dual-channel vacuum is only the identity Virasoro family:
		\begin{equation}
			\hat Z_g^{\rm vac}\left(\dbl,\dbr\right)
			=\delta_{g,e}\,e^{\dbla+\dbra}
			\left(1-e^{-\dbl}\right)\left(1-e^{-\dbr}\right).
		\end{equation}
		All primaries with both weights positive are included in
		$\hat Z_g^{\rm nonvac}$.
		
	\end{proposition}
	\begin{proof}
		Consider the upper bound on the following quantity
		
		\begin{equation}
			\left|\sum_{g} \chi_{\alpha}^{*}(g) \hat{Z}_{g}^{\text {nonvac }}\left(\dbl, \dbr\right)\right| \leqslant \sum_{g}\left|\chi_{\alpha}^{*}(g)\right| \int_{\mathcal{T}(g)}^\infty dh \int_{\mathcal{T}(g)}^{\infty}d\bar h\, \rho_{g}(h, \bar{h}) e^{-\dbr(\bar{h}-A)-\dbl(h-A)} \nonumber
		\end{equation}
		\begin{align}
			\label{nonvacbpre}
			& \leqslant d_\alpha \sum_{g} e^{\left(\dbr-\dbz\right)(A-\mathcal{T}(g))} \hat{Z}_{g}\left(\dbl, \dbz\right) \\
			\label{nonvacb}
			& =d_\alpha \sum_g e^{(A-\mathcal{T}(g))\left(\dbr-\dbz\right)} \sqrt{\frac{\beta_{0} \beta_{L}}{4 \pi^{2}}} \hat{Z}^g\left(\beta_{L}, \beta_{0}\right)
		\end{align}
		In order to obtain \eqref{nonvacbpre}, at first, we used $|\chi_{\alpha}(g)|\leqslant d_{\alpha}$, introduced $\bz$ such that $\beta_R\leqslant \beta_0< \beta_L$ and added the vacuum contribution to $\hat Z_g^{\rm nonvac}(\dbl,\dbz)$ which is positive. To get \eqref{nonvacb}, we used S-modular transformation of $\hat{Z}_g(\dbl,\dbz)$. Now, we can write
		\begin{equation}
			\label{Zlbound}
			\hat{Z}^g(\beta_L,\beta_0)
			\leqslant e^{(\beta_0+\beta_L) A}\left[1+\int _{T}^\infty dh \int_{T}^{\infty}d\bar h \,\rho(h,\bar{h})e^{-\beta_0(h+\bar{h})}\right]:=e^{\bl A}\tilde{D}(\beta_0)
		\end{equation}
		in order to obtain the above, we used \eqref{zupl} and \eqref{hatdef}, $(1-e^{-\bl})(1-e^{-\bz})\leqslant 1$ and the triangular inequality. Using \eqref{Zlbound}, in \eqref{nonvacb}, we obtain
		\begin{equation}
			\label{nvb2}
			\left|\sum_{g} \chi_{\alpha}^{*}(g) \hat{Z}_{g}^{\text {nonvac }}\left(\dbl, \dbr\right)\right| \leqslant  d_{\alpha}|G| e^{-\left(\min(\{\mathcal{T}(g)\})-A\right) \dbr} \sqrt{\beta_{L}} e^{\beta_{L} A} \widehat{D}\left(\beta_{0}\right)
		\end{equation}
		where $\widehat{D}(\bz)$ is given by 
		\begin{equation}
			\label{dhbz}
			\widehat{D}(\bz)=e^{-A\left(\dbz-\bz\right)+\min(\{\mathcal{T}(g)\})\dbz}\sqrt{\frac{\bz}{4\pi^2}}\left(1+\sum_{h,\bar{h}\geqslant T}\rho(h,\bar{h})e^{-\beta_0(h+\bar{h})}\right)
		\end{equation}
		Following this, we compare the non-vacuum contribution with the vacuum contribution for the identity element 
		\begin{align}
			\frac{\left|\sum_{g} \chi_{\alpha}^{*}(g) \hat{Z}_{g}^{\text {nonvac }}\left(\dbl, \dbr\right)\right|}{\chi_{\alpha}^{*}(e) \hat{Z}_{e}^ {\rm vac}\left(\dbl, \dbr\right)} & \leqslant \frac{|G| e^{-\min(\{\mathcal{T}(g)\}) \dbr} \sqrt{\beta_{L}} e^{A\left(\beta_{L}-\dbl\right)} \widehat{D}\left(\beta_{0}\right)}{\left(1-e^{-\dbl}\right)\left(1-e^{-\dbr}\right)}
			\label{ratio}
		\end{align}
		which as $\beta_R\to 0^+$ while keeping $\bl$ and $A$ finite, implies
		\begin{align}
			\label{smallratio}
			\lim_{\beta_{R} \rightarrow 0} \frac{\left|\sum_{g} \chi_{\alpha}^{*}(g) \hat{Z}_{g}^{\text {nonvac }}\left(\dbl, \dbr\right)\right|}{\chi_{\alpha}^{*}(e) \hat{Z}_{e}^ {\rm vac}\left(\dbl, \dbr\right)}=0
		\end{align}
		This completes the proof of the Proposition \ref{vacdom}.
	\end{proof}
	Now, RHS of \eqref{rhocfull} can be thought of as the Laplace transform of some density of states $\sigma_{c,\alpha}(h,\bar{h})$ as shown below
	\begin{multline}
		\label{defrhoch}
		\hat{Z}_{\alpha}(\bl,\br)\,\,\,\raisebox{-2pt}{$\overset{\kern -5pt\beta_R\to0}{\sim}$}\,\,\, \frac{d_{\alpha}}{|G|}\sqrt{\frac{4\pi^2}{\beta_L\beta_R}}\sum_g\chi_{\alpha}^{\ast}(g)\hat{Z}_g^{\rm vac}\left(\dbl,\dbr\right)\\
		\overset{?}{=}\int_{A}^{\infty}dh \int_{A}^{\infty}  d\bar{h}\,\sigma_{c,\alpha}(h,\bar{h})~e^{-\beta_L(h-A)-\beta_R(\bar{h}-A)}
	\end{multline}
	
	The lower limit of integration is $A$ instead of $t_{\alpha}$ because the vacuum contribution to the partition function is given by the Laplace transformation of some effective density. In the above eqn. we assumed that the non-vacuum contribution, which is subdominant in the small $\br$ regime in the partition-function domain, is also subdominant after inverse Laplace transformation. In the following sections,we will rigorously test this assumption. But for the sake of getting a rough estimate though, we move forward with this assumption for now
	\\
	In the $\beta_R\to0$ limit, the $\beta_L$ and $\beta_R$ dependence in the LHS of \eqref{defrhoch} becomes separable
	\begin{multline}
		\label{zvacapprox}
		\frac{d_{\alpha}}{|G|}\sqrt{\frac{4\pi^2}{\beta_L\beta_R}}\sum_g\chi_{\alpha}^{\ast}(g)\hat{Z}_g^{\rm vac}\left(\dbl,\dbr\right) \\
		\raisebox{-2pt}{$\overset{\kern -5pt\beta_R\to0}{\sim}$}\,\,\,\frac{d_ \alpha}{|G|}\left(d_{\alpha}\sqrt{\frac{2 \pi}{\beta_{L}}}e^{\frac{4 \pi^{2}A}{\beta_{L}}}\left(1-e^{-\frac{4 \pi^{2}}{\beta_{L}}}\right)\right)\left(\sqrt{\frac{2 \pi}{\beta_{R}}} e^{\frac{4 \pi^{2}A}{\beta_{R}}}\right)
	\end{multline}
	which implies we can write the above  equation separately by considering 
	\begin{equation}
		\sigma_{c,\alpha}(h, \bar{h})=\rho_{c,\alpha}(h) \bar{\rho}_{c,\alpha}(\bar{h})
	\end{equation}
	Then from \eqref{rhocfull} and \eqref{zvacapprox}, we write 
	\begin{align}
		\label{rhol}
		\frac{d_\alpha^2}{|G|} \sqrt{\frac{2 \pi}{\beta_{L}}} e^{\frac{4 \pi^{2}A}{\beta_{L}}} \left(1-e^{-\frac{4 \pi^{2}}{\beta_{L}}}\right)= \int_{A}^\infty d h \,\rho_{c,\alpha}(h) e^{-\beta_{L}(h-A)} \\
		\label{rhor}
		\sqrt{\frac{2 \pi}{\beta_{R}}} e^{\frac{4 \pi^{2}A}{\beta_{R}}}=\int_{A}^{\infty} d \bar{h}\, \bar\rho_{c,\alpha}(\bar{h}) e^{-\beta_{R}(\bar{h}-A)} \stackrel{}{\approx} \int_{A}^\infty d \bar{h}\, \bar{\rho}_{c,\alpha}(\bar{h}) e^{-\beta_{R} \bar{h}}
	\end{align}
	Performing inverse Laplace transform of \eqref{rhol}, one obtains
	\begin{equation}
		\label{rhoch}
		\begin{split}
			\rho_{c,\alpha}(h) = 
			\begin{cases}
				\frac{d_{\alpha}^2}{|G|}\sqrt{\frac{2}{h-A}}
				\left\{\cosh{(4\pi\sqrt{A(h-A)})}-\cosh{(4\pi\sqrt{(A-1)(h-A)})}\right\}
				& h> A
				\\ \\
				~0 & h\leqslant A
			\end{cases}
		\end{split}	
	\end{equation}
	In a similar way, doing an inverse Laplace transformation from \eqref{rhor} yields $\bar\rho_{c,\alpha}(\bar{h})$ as follows
	\begin{equation}
		\label{rhochbar}
		\bar{\rho}_{c,\alpha}(\bar{h})
		=\sqrt{\frac{2}{\bar h-A}} \cosh (4 \pi \sqrt{A( \bar{h}-A)})
		\xrightarrow{\bar{h} \rightarrow \infty} \frac{1}{\sqrt{2 \bar{h}}} e^{4 \pi \sqrt{A \bar{h}}} \approx \frac{1}{\sqrt{2 J}} e^{4 \pi \sqrt{A J}}
	\end{equation}
	Therefore, in the large spin limit, we expect to have 
	\begin{equation}
		\label{largejrhoc}
		\sigma_{c,\alpha}(h, \bar{h}=J+h) \overset{?}{\sim} \frac{1}{\sqrt{2 J}} e^{4 \pi \sqrt{A J}} \rho_{c,\alpha}(h), \qquad J\to\infty
	\end{equation}
	where $\rho_{c,\alpha}(h)$ is given by \eqref{rhoch}. To see the behaviour of $\rho_{c,\alpha}(h)$ in the neighbourhood of $h= A$, we expand \eqref{rhoch} around $h=A$
	\begin{equation}
		\label{exprhoc}
		\rho_{c,\alpha}(h)=\frac{d_\alpha^2}{|G|} \Bigl[ 8\sqrt{2}\pi^2(h-A)^{1/2}+O((h-A)^{3/2})\Bigr] \Theta(h-A),\qquad h\to A^{+}
	\end{equation}
	which vanishes continuously as $\sqrt{h-A}$ at threshold.
	
	\section{Laplace Representation of Spin-J Spectral Density}\label{lapF}
	
	Now we check in a rigorous way if the rough estimate given by \eqref{largejrhoc} is true or not. In order to do it, we start with defining the Laplace transformation of $\rho_{J,\alpha}(J+2h)$ as follows
	\begin{equation}
		\label{Fdef}
		F_{\alpha}\left(\beta_{L}, J\right):=2 \int d h \rho_{J, \alpha}(J+2 h) e^{-\beta_{L}(h-A)}
	\end{equation}
	where $\rho_{J,\alpha}$ is the spin-J spectral density in symmetry sector$-\alpha$ defined in \eqref{rhojalpdef}. The domain of $\beta_L$ is in the complex plane satisfying
	\begin{equation}
		\Re(\beta_L):=\beta>0
	\end{equation}
	Using triangular inequality, \eqref{Fdef} directly tells us 
	\begin{equation}
		\label{fineq}
		|F_{\alpha}(\beta+is,J)|\leqslant F_{\alpha}(\beta,J)
	\end{equation}
	
	Eqn.\eqref{Fdef} can be written as
	\begin{equation}
		F_{\alpha}(\beta_L,J)=2\int_{-\pi}^{\pi}\frac{dt}{2\pi}e^{(\tilde\alpha+it)J}\sum_{\tilde{J}}\int_{t_{\alpha}}^{\infty} dh \rho_{\tilde{J},\alpha}(\tilde J+2h) e^{-(\tilde\alpha+it)\tilde J}e^{-\beta_L(h-A)}
	\end{equation}
	In order to obtain the above equation from \eqref{Fdef}, we inserted Kronecker delta with a term $e^{\tilde\alpha(J-\tilde{J})}$ where $\tilde\alpha$ is an auxiliary variable.
	Manipulation using \eqref{rhojalpdef} leads to 
	\begin{align}
		\label{falphared}
		F_{\alpha}(\beta_L,J)&=\int_{C_{z}}\frac{dz}{2\pi i}e^{z J}\int_{t_{\alpha}}^{\infty}dh\int_{t_{\alpha}}^{\infty} d\bar{h}\rho_{\alpha}(h,\bar{h})e^{-(\beta_L-z)(h-A)-z(\bar{h}-A)}\\
		\label{falphaz}
		&=\int_{C_{z}}\frac{dz}{2\pi i}e^{z J}\hat{Z}_{\alpha}(\beta_L-z,z)\quad \quad (|J|>1)\\
		\label{falpdual}
		&=\frac{d_{\alpha}}{|G|}\int_{C_{z}}\frac{dz}{2\pi i}e^{z J}\sqrt{\frac{4 \pi^{2}}{z\left(\beta_{L}-z\right)}}\sum_g \chi_{\alpha}^{\ast}(g)\hat{Z}_g\left(\frac{4\pi^2}{\beta_L-z},\frac{4\pi^2}{z}\right)
	\end{align}
	
	In order to obtain \eqref{falphaz} from \eqref{falphared}, we ignored the identity or vacuum block since we are interested in the large spin limit. To obtain \eqref{falpdual}, we used \eqref{hatmod} in \eqref{zexp}. Here, $C_{z}$ denotes a vertical straight line segment in complex-$z$ plane 
	\begin{equation}
		\label{defz}
		z=\tilde\alpha+it, \quad \quad (\tilde{\alpha}\in \mathbb{R},\,\, t\in [-\pi,\pi])
	\end{equation}
	From \eqref{falphared}, convergence of the contour integral imposes the condition $\tilde\alpha>0$ and since the contour should lie in a strip where the integrand in \eqref{falpdual} is analytic, imposes further.
	\begin{equation}
		0<\tilde\alpha<\Re(\bl)
	\end{equation}
	Now, for the large-J saddle point analysis with $A\ll J$, later the contour with 
	\begin{equation}
		\label{alpdef}
		\tilde\alpha=2\pi\sqrt{\frac{A}{J}}
	\end{equation}
	is conveniently chosen which places the contour through the saddle point of the contour integral of $F_{\alpha,{\rm vac}}(\bl,J)$ in \eqref{fvac3}. This choice of $\tilde\alpha$ in \eqref{alpdef} stays within the regime of analyticity of $\hat{Z}_{\alpha}(\bl-z,z)$. Therefore, our choice of the contour $C_{z}$ 
	\begin{equation}
		\label{contour}
		C_{z}=\bigl\{{z\in \mathbb{C}: \Re(z)=2\pi\sqrt{\frac{A}{J}},\,-\pi\leqslant \Im(z)\leqslant \pi}\bigr\}
	\end{equation}
	
	\subsection{Vacuum and Non-vacuum Contribution}
	Expanding the dual-channel partition function in \eqref{falpdual} into vacuum and non-vacuum contributions, we get
	\begin{equation}\label{Fdecom}
		F_{\alpha}(\beta_L,J)=F_{\alpha,{\rm vac}}(\beta_L,J)
		+F_{\alpha,{\rm nonvac}}(\beta_L,J).
	\end{equation}
	In Appendix \ref{app:nochiral} it has been shown that the spectrum excludes primaries of weights $(h,0)$ or $(0,\bar h)$. Every primary with both weights positive belongs to the non-vacuum density. The vacuum and non-vacuum part of $F_{\alpha}(\bl,J)$ are given by
	\begin{equation}\label{fvac3}
		F_{\alpha,{\rm vac}}(\beta_L,J)
		=\frac{d_\alpha^2}{|G|}\int_{C_{z}}\frac{dz}{2\pi i}
		e^{zJ}\sqrt{\frac{4\pi^2}{z(\beta_L-z)}}
		e^{\frac{4\pi^2A}{\beta_L-z}+\frac{4\pi^2A}{z}}
		\left(1-e^{-\frac{4\pi^2}{\beta_L-z}}\right)
		\left(1-e^{-\frac{4\pi^2}{z}}\right)
	\end{equation}
	\begin{multline}\label{fnonvac}
		F_{\alpha,{\rm nonvac}}(\beta_L,J)
		=\frac{d_\alpha}{|G|}\int_{C_{z}}\frac{dz}{2\pi i}
		e^{zJ}\sqrt{\frac{4\pi^2}{z(\beta_L-z)}}\sum_g\chi_\alpha^*(g)\\
		{}\times\int_{\mathcal T(g)}^\infty dh\int_{\mathcal T(g)}^\infty d\bar h\,
		\rho_g(h,\bar h)
		e^{-\frac{4\pi^2}{\beta_L-z}(h-A)-\frac{4\pi^2}{z}(\bar h-A)}.
	\end{multline}
	The contour and $\tilde\alpha$ are as in \eqref{contour} and $2\mathcal{T}(g)$ satisfies the positivity condition, see \eqref{deftwgpos}.
	
	\begin{figure}[htbp]
		\centering
		\includegraphics[width=0.7\textwidth]{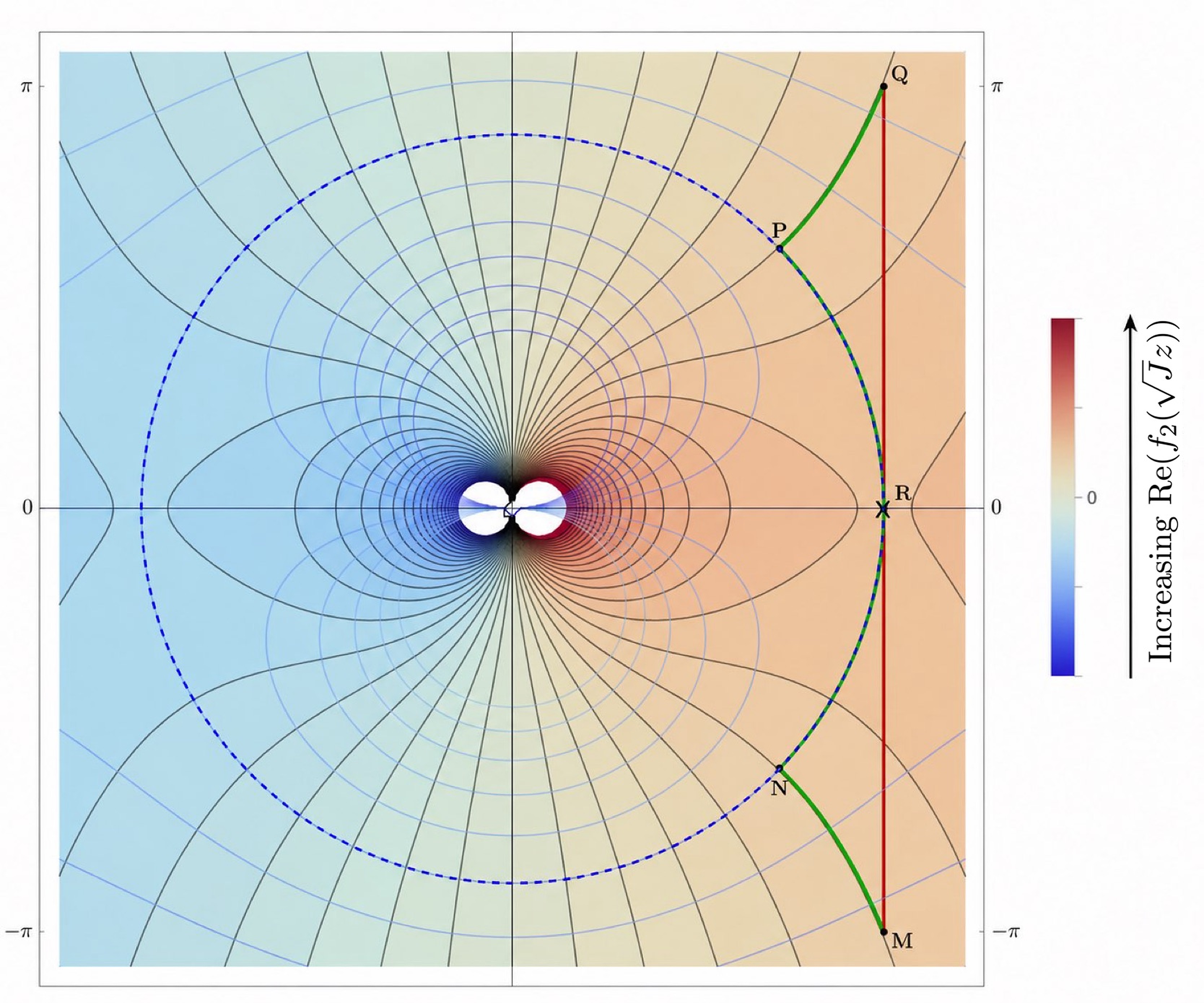}
		\caption{Contour diagram for $F_{\alpha,{\rm vac}}(\bl,J)$. The red straight vertical line MRQ is the original integration contour in the complex $z$ plane. The dashed blue circle is the contour of steepest descent. Point R is the saddle point $z=2\pi\sqrt{A/J}$. We deform the contour along MNRPQ. The light-blue solid lines are the contours of constant $\Im(f_2(\sqrt{J}z))$. The black lines are the contours of different constant $\Re(f_2(\sqrt{J}z))$. The constant $\Re(f_2(\sqrt{J}z))$ contour intersects the steepest descent circle at points N and P. The increasing value of $\Re(f_2(\sqrt{J}z))$ is depicted by the background colour and the plot-legend.}	\label{fig:F2contour}
	\end{figure}

	\subsection{Vacuum Contribution}
	We see that, in \eqref{fvac3}, the functional form of $F_{\alpha,{\rm vac}}(\bl,J)$ has exactly same structure as also obtained in \cite{PalQiaoRees2025}. We summarize the proof of the two propositions below
	\begin{proposition}\label{propfvaclim}
		For fixed $\beta_L$ with $\Re\beta_L>0$,
		\begin{equation}\label{largeJfvac}
			F_{\alpha,{\rm vac}}(\beta_L,J)\underset{J\to\infty}{\sim}
			\frac{d_\alpha^2}{|G|}\frac{e^{4\pi\sqrt{AJ}}}{\sqrt{2J}}
			\sqrt{\frac{2\pi}{\beta_L}}e^{\frac{4\pi^2A}{\beta_L}}
			\left(1-e^{-\frac{4\pi^2}{\beta_L}}\right).
		\end{equation}
	\end{proposition}
	\begin{proof}
		Introduce
		\begin{equation}\label{omgadef}
			\omega=\sqrt J\,z,\qquad
			C_\omega=\{2\pi\sqrt A+iv:-\pi\sqrt J\leqslant v\leqslant\pi\sqrt J\}.
		\end{equation}
		Then \eqref{fvac3} becomes
		\begin{equation}\label{fvac23w}
			F_{\alpha,{\rm vac}}(\beta_L,J)
			=\frac{d_\alpha^2}{|G|J^{1/4}}
			\int_{C_\omega}\frac{d\omega}{2\pi i}
			e^{\sqrt J f_2(\omega)}g_2(\beta_L,\omega,J),
		\end{equation}
		where $f_2(\omega)$ and $g_2(\beta_L,\omega,J)$ are defined as
		\begin{align}
			f_2(\omega)&=\omega+\frac{4\pi^2A}{\omega},\label{deff23}\\
			g_2(\beta_L,\omega,J)
			&=\sqrt{\frac{4\pi^2}{\omega(\beta_L-\omega/\sqrt J)}}
			e^{\frac{4\pi^2A}{\beta_L-\omega/\sqrt J}}
			\left(1-e^{-\frac{4\pi^2\sqrt J}{\omega}}\right)
			\left(1-e^{-\frac{4\pi^2}{\beta_L-\omega/\sqrt J}}\right).
			\label{defg3}
		\end{align}
		In the integral given by \eqref{fvac23w}, the saddle point is located at $\omega_{\ast}=2\pi\sqrt{A}$ satisfying $f_2'(\omega_{\ast})=0$ with
		$f_2(\omega_*)=4\pi\sqrt A$ and
		$f_2''(\omega_*)=1/(\pi\sqrt A)>0$. The equation of the contour of steepest descent $|\omega|^2=4\pi^2A$ along which $\Im(f_2(\omega))=0$. So we can deform the contour along  $\widetilde{MNRPQ}$, see Fig. \ref{fig:F2contour}. We choose the line segment $MN$ and $PQ$ such that $\Re{f_2(\omega)}$ remains constant.
		Along the segment of the steepest descent curve $\widetilde{NRP}$, we expand around the saddle point and obtain at sufficiently large $J$
		\begin{equation}
			\frac{1}{J^{1/4}}\int_{C_{\omega}}\frac{d\omega}{2\pi i}e^{\sqrt{J}f_2(\omega)}g_2(\beta_L,\omega,J)\,\stackrel{J\to\infty}{\sim}\,\frac{e^{\sqrt{J}f_2(\omega_{\ast}=2\pi\sqrt{A})}}{\sqrt{2\pi J f_2''(\omega_{\ast}=2\pi\sqrt{A})}}g_2(\beta_L,\omega_{\ast}=2\pi\sqrt{A},J)\nonumber
		\end{equation}
		\begin{equation}
			\hspace{150pt}\approx\frac{1}{\sqrt{2J}}e^{4\pi\sqrt{AJ}}\sqrt{\frac{2\pi}{\beta_L}}e^{\frac{4\pi^2A}{\beta_L}}(1-e^{-\frac{4\pi^2}{\beta_L}})
		\end{equation}
		Along the segments $\widetilde{MN}$ and $ \widetilde{PQ}$,  $\Re{f_2(\omega)}={\rm constant}<\Re{f_2(\omega_{\ast}=2\pi\sqrt{A})}$, and also along these segments, we have 
		\begin{equation}
			|g_2(\beta_L=\beta+is,\omega=\omega_R+i\omega_I,J)|\leqslant 4\sqrt{\frac{4\pi^2}{\omega_R|\beta-\omega_R/\sqrt{J}|}}e^{\frac{4\pi^2 A}{|\beta-\omega_R/\sqrt{J}|}}
		\end{equation} 
		which can be obtained using the inequalities below
		\begin{equation}
			\left|\beta_L-\frac{\omega}{\sqrt{J}}\right|\geqslant \left|\beta-\frac{\omega_R}{\sqrt{J}}\right|, \quad \quad 
			|\omega|=\sqrt{\omega_R^2+\omega_I^2}\geqslant |\omega_R|
		\end{equation}
		So, contributions from these contour segments are exponentially suppressed. This leads to obtaining \eqref{largeJfvac} which completes the proof of Proposition \ref{propfvaclim}. 
	\end{proof}
	
	\begin{proposition}\label{fvacbound}
		For each $\beta>0$, there is a finite $\mathcal D_\alpha(\beta)$,
		independent of $s$ and $J$, such that for sufficiently large $J$,
		\begin{equation}\label{Fbound}
			|F_{\alpha,{\rm vac}}(\beta+is,J)|
			\leqslant\frac{e^{4\pi\sqrt{AJ}}}{\sqrt{2J}}
			\frac{\mathcal D_\alpha(\beta)}{(1+|s|)^{3/2}}.
		\end{equation}
	\end{proposition}
	\begin{proof}
		The upper bound on $F_{\alpha,{\rm vac}}(\beta_L,J)$ is primarily obtained as 
		\begin{equation}
			\label{f2b1}
			|F_{\alpha,{\rm vac}}(\beta_L,J)|\leqslant \frac{2d_{\alpha}^2}{|G|}\tilde\alpha^{-1/2}\int_{-\pi}^{\pi}\frac{dt}{2\pi} \left|\frac{4\pi^2}{\beta_L-z}\right|^{3/2}e^{\tilde\alpha J+\frac{4\pi^2 A\tilde\alpha}{\tilde\alpha^2+t^2}}e^{\frac{4\pi^2 A(\beta-\tilde\alpha)}{(\beta-\tilde\alpha)^2+(s-t)^2}}
		\end{equation}
		where in the above we used  $|(1-e^{-\frac{4\pi^2}{z}})|\leqslant 2$ and $ |(1-e^{-\frac{4\pi^2}{\beta_L-z}})|\leqslant \left|\frac{4\pi^2}{\beta_L-z}\right|$ and $\chi_{\alpha}(e)=d_{\alpha}$. Eqn. \eqref{f2b1} is further bounded as
		
		\begin{equation}
			\label{f2b2}
			\leqslant \frac{2d_{\alpha}^2}{|G|}\tilde\alpha^{-1/2}e^{\frac{4\pi^2 A}{\beta-\tilde\alpha}}\sup_{|t|\leqslant \pi}\left|\frac{4\pi^2}{\beta_L-z}\right|^{3/2}\int_{-\pi}^{\pi}\frac{dt}{2\pi} e^{\tilde\alpha J+\frac{4\pi^2 A\tilde\alpha}{\tilde\alpha^2+t^2}}
		\end{equation}
		Now, using saddle point approximation, we obtain 
		\begin{equation}
			\label{tsaddle}
			\int_{-\pi}^{\pi}\frac{dt}{2\pi} e^{\frac{4\pi^2 A\tilde\alpha}{\tilde\alpha^2+t^2}}\,\stackrel{\tilde\alpha\to0}{\sim}\, \frac{\tilde{\alpha}^{3/2}}{4\pi^{3/2}\sqrt{A}}e^{\frac{4\pi^2A}{\tilde\alpha}}
		\end{equation}
		and using the inequality \cite{PalQiaoRees2025}
		\begin{equation}
			\label{bmzb}
			\left|\frac{4\pi^2}{\beta_L-z}\right|\leqslant \frac{8\pi^2(1+\pi+2(\beta-
				\tilde\alpha))}{(\beta-\tilde{\alpha})(1+|s|)}
		\end{equation} 	
		Substituting \eqref{alpdef} \eqref{tsaddle} and \eqref{bmzb} in \eqref{f2b1}, followed by taking the large $J$ limit while keeping A fixed, we obtain
		\begin{equation}
			\label{F3bound}
			|F_{\alpha,{\rm vac}}(\beta+is,J)|\leqslant \frac{1}{\sqrt{2 J}}e^{4\pi\sqrt{AJ}}\frac{\cal{D}_{\alpha}(\beta)}{(1+|s|)^{3/2}}
		\end{equation}
		In the above equation, $J$ dependence arises from $\tilde\alpha J+4\pi^2A/\tilde\alpha=4\pi\sqrt{AJ}$ in the exponent and $\tilde\alpha^{-1/2}\tilde\alpha^{3/2}=O(J^{-1/2})$ as a power law.
		This proves the upper bound on the absolute value of $F_{\alpha,{\rm vac}}(\bl,J)$ as given by \eqref{Fbound} in Proposition \ref{fvacbound}.
	\end{proof}
	
	\subsection{Non-vacuum Contribution}
	
	We will now estimate the upper bound on $F_{\alpha,{\rm nonvac}}(\beta_L,J)$  as given by \eqref{fnonvac}. We obtain two complementary bounds on $F_{\alpha,{\rm nonvac}}$ as given by Propositions \ref{fnvacb} and \ref{fnvac2nd}, one of them puts a stronger bound on $F_{\alpha,{\rm nonvac}}(\bl,J)$ depending on the value of $\Im(\bl)=s$. We need these bounds while computing its contribution in the inverse Laplace transformed domain, as we will see in Proposition \ref{errorvac}. 
	
	\begin{proposition}
		\label{fnvacb}
		For sufficiently large $J$, the absolute value of the non-vacuum contribution to $F_{\alpha}(\beta_L,J)$ has the following upper bound
		\begin{equation}
			\label{fnvb}
			|F_{\alpha,{\rm nonvac}}(\beta+is,J)|\leqslant \tilde{C}_{\alpha}(\beta)\sqrt{J}\sqrt{\beta^2+(|s|+\pi)^2}e^{4\pi\sqrt{AJ}(1-\xi)}e^{\frac{2A}{\beta}|s|^2}
		\end{equation}
		for $\beta>0$ and $s\in \mathbb{R}$. The quantity $\xi$ is defined as 
		\begin{equation}
			\label{taudef}
			\xi:=\min\left(\frac{3}{8},\frac{\min_g(\mathcal{T}(g))}{2A}\right)
		\end{equation}
		where $\mathcal{T}(g)$ is defined in \eqref{deftwgpos}.
	\end{proposition}
	
	\begin{proof}
		Equation \eqref{taudef} implies $1-\xi\in [5/8,1)$.  With positivity
		assumed,  Appendix \ref{app:twistgap} proves $\mathcal T(g)\leqslant A$ for every defect sector. Thus the relevant property of \eqref{fnvb} is that the large spin asymptotics is suppressed compared to the vacuum contribution. But there exists an exponential factor $\exp(\frac{2A}{\beta}|s|^2)$ which grows exponentially fast as $|s|$ becomes large. Hence, for sufficiently large s, we instead use a complementary s-independent bound as discussed in Proposition \ref{fnvac2nd}. We use Proposition \ref{fnvacb} and \ref{fnvac2nd} to later estimate the error in approximating $2\rho_{J,\alpha}(J+2h)$ by $2\rho_{J,\alpha}^{\rm vac}(J+2h)$ which is the inverse Laplace transform of $F_{\alpha,{\rm vac}}(\bl,J)$, see \eqref{rhovac}.
		
		Its derivation is very similar to what has been obtained in \cite{PalQiaoRees2025} but in a different context. So we summarize the distinguishing features. For each defect sector, Appendix \ref{app:twistgap} likewise establishes $\mathcal T(g)\leqslant A$. Now, based on this, we further decompose the non-vacuum \eqref{fnonvac} into two parts as follows depending  on the range of the domain of $\bar h$ in the spectral integral of $F_{\alpha,{\rm nonvac}}(\bl,J)$
		\begin{equation}
			\label{fnvsum}
			F_{\alpha,{\rm nonvac}}(\beta_L,J)=\sum_{i=1}^2 F_{\alpha,{\rm nonvac}}^{(i)}(\beta_L,J)
		\end{equation}
		where the two contributions are defined as
		\begin{multline}
			\label{fnonvac1}
			F_{\alpha,{\rm nonvac}}^{(1)}(\beta_L,J)=\frac{d_\alpha}{|G|} \int_{C_{z}} \frac{d z}{2 \pi i} e^{z J} \sqrt{\frac{4 \pi^{2}}{z\left(\beta_{L}-z\right)}}\\
			\times \sum_{g\in G}\chi_{\alpha}^{\ast}(g)\int_{\mathcal{T}(g)}^{\infty} dh \int_{[\mathcal{T}(g),A)} d\bar{h}~\rho_g(h,\bar{h})e^{-\frac{4\pi^2}{\beta_L-z}(h-A)-\frac{4\pi^2}{z}(\bar{h}-A)}
		\end{multline}
		\begin{multline}
			\label{fnonvac2}
			F_{\alpha,{\rm nonvac}}^{(2)}(\beta_L,J)=\frac{d_\alpha}{|G|} \int_{C_{z}} \frac{d z}{2 \pi i} e^{z J} \sqrt{\frac{4 \pi^{2}}{z\left(\beta_{L}-z\right)}}\\
			\times \sum_{g\in G}\chi_{\alpha}^{\ast}(g)\int_{\mathcal{T}(g)}^{\infty} dh \int_{A}^{\infty} d\bar{h}~\rho_{g}(h,\bar{h})e^{-\frac{4\pi^2}{\beta_L-z}(h-A)-\frac{4\pi^2}{z}(\bar{h}-A)}
		\end{multline}
		Now, let us obtain the upper bound on the absolute value of $F_{\alpha,{\rm nonvac}}^{(i)}(\bl,J)$	separately	
		
		\begin{propositionlemma}
			\label{fnvac1b}
			For sufficiently large $J$, there exists the following bound 
			\begin{equation}
				\label{fnv1b}
				|F_{\alpha,{\rm nonvac}}^{(1)}(\beta+is,J)|\leqslant C_{\alpha}^{(1)}(\beta,A)J^{1/4}\sqrt{\beta^2+(|s|+\pi)^2}~e^{4\pi\sqrt{AJ}\left(1-\frac{\min_g(\mathcal{T}(g))}{2A}\right)+\frac{2A}{\beta}s^2}
			\end{equation}
			where $C_{\alpha}^{(1)}(\beta,A)$ is independent of $s\in R$ and J.
		\end{propositionlemma}
		\begin{proof} Using eqn.\eqref{defz}, \eqref{alpdef} in \eqref{fnonvac1}, one can write
			\begin{multline}
				\label{fnvieq1}
				|F_{\alpha,{\rm nonvac}}^{(1)}(\beta+is,J)|\leqslant \frac{d_\alpha}{|G|}e^{\tilde\alpha J} \sqrt{\frac{4 \pi^{2}}{\tilde\alpha\left(\beta-\tilde\alpha\right)}}\\
				\times \sum_{g\in G}|\chi_{\alpha}^{\ast}(g)|\int_{\mathcal{T}(g)}^{\infty} dh \int_{\mathcal{T}(g)}^{A} d\bar{h}~\rho_{g}(h,\bar{h})\,e^{\frac{4\pi^2}{\tilde\alpha}(A-\bar{h})}\int_{-\pi}^{\pi} \frac{dt}{2\pi}\sup_{t\in[-\pi,\pi]}|e^{-\frac{4\pi^2}{\beta_L-z}(h-A)}|
			\end{multline}
			Since A is the upper limit of the $\bar{h}$ integral in $F_{\alpha,{\rm nonvac}}^{(1)}(\bl,J)$, here we have $A>\bar{h}$. Now, two quantities in the above equations admit the following upper bounds 
			\begin{multline}
				\label{h1}
				\sup_{t\in[-\pi,\pi]}|e^{-\frac{4\pi^2}{\beta_L-z}(h-A)}|\leqslant\sup_{t\in[-\pi,\pi]}e^{-\frac{4\pi^2(\beta-\tilde\alpha)h}{(\beta-\tilde\alpha)^2+(s-t)^2}+\frac{4\pi^2 A}{\beta-\tilde\alpha}}\leqslant e^{-\frac{4\pi^2(\beta-\tilde\alpha)h}{(\beta-\tilde\alpha)^2+(|s|+\pi)^2}+\frac{4\pi^2 A}{\beta-\tilde\alpha}}\\
				=e^{-\frac{4\pi^2(\beta-\tilde\alpha)(h-A)}{(\beta-\tilde\alpha)^2+(|s|+\pi)^2}}e^{\frac{4\pi^2 A}{\beta-\tilde\alpha}-\frac{4\pi^2(\beta-\tilde\alpha)A}{(\beta-\tilde\alpha)^2+(|s|+\pi)^2}}
			\end{multline}
			where in the third step, we used $\max[(s-t)^2]=(|s|+\pi)^2$ for $t\in[-\pi,\pi]$. Similarly, we write 
			\begin{multline}
				\label{hbar1}
				e^{\frac{4\pi^2}{\tilde\alpha}(A-\bar{h})}=e^{-\frac{4\pi^2}{\tilde\alpha}(\bar{h}-\mathcal{T}(g))-\frac{4\pi^2}{\tilde\alpha}(\mathcal{T}(g)-A)}\leqslant e^{-2\pi(\bar{h}-\mathcal{T}(g))-\frac{4\pi^2}{\tilde\alpha}(\mathcal{T}(g)-A)}\\
				= e^{-2\pi(\bar{h}-A)}e^{-\left(\frac{4\pi^2}{\tilde\alpha}-2\pi \right)(\mathcal{T}(g)-A)}
			\end{multline}
			where in the third line in the above inequalities, we imposed the fact that $\tilde\alpha<2\pi$ at large J since at large enough J, $A/J<1$. Now,  using \eqref{h1} and \eqref{hbar1} in \eqref{fnvieq1}, one finally obtains
			\begin{multline}
				\label{fal1zl}
				|F_{\alpha,{\rm nonvac}}^{(1)}(\beta+is,J)|\leqslant \frac{d_\alpha}{|G|}e^{\tilde\alpha J} \sqrt{\frac{4 \pi^{2}}{\tilde\alpha\left(\beta-\tilde\alpha\right)}} e^{\frac{4\pi^2 A}{\beta-\tilde\alpha}-\frac{4\pi^2(\beta-\tilde\alpha)A}{(\beta-\tilde\alpha)^2+(|s|+\pi)^2}}\\
				\times \sum_{g\in G}|\chi_{\alpha}^{\ast}(g)|e^{-\left(\frac{4\pi^2}{\tilde\alpha}-2\pi \right)(\mathcal{T}(g)-A)}\hat{Z}_g\left(\frac{4\pi^2(\beta-\tilde\alpha)}{(\beta-\tilde\alpha)^2+(|s|+\pi)^2},2\pi\right)
			\end{multline}
			\begin{multline}
				\label{falmodtr}
				\leqslant \frac{d_\alpha^2}{|G|}e^{\tilde\alpha J} \sqrt{\frac{2\pi((\beta-\tilde\alpha)^2+(|s|+\pi)^2)}{{\tilde\alpha}(\beta-\tilde\alpha)^2}} e^{\frac{4\pi^2 A}{\beta-\tilde\alpha}-\frac{4\pi^2(\beta-\tilde\alpha)A}{(\beta-\tilde\alpha)^2+(|s|+\pi)^2}}\\
				\times \sum_{g\in G}e^{-\left(\frac{4\pi^2}{\tilde\alpha}-2\pi \right)(\mathcal{T}(g)-A)}\hat{Z}^g\left(\frac{(\beta-\tilde\alpha)^2+(|s|+\pi)^2}{\beta-\tilde\alpha},2\pi\right)
			\end{multline}
			To obtain \eqref{falmodtr}, use modular covariance and $|\chi_\alpha(g)|\leqslant d_\alpha$. Fix $\beta>0$ and take $J$ large enough keeping A fixed so that $\tilde\alpha$ satisfies $0<\tilde\alpha=2\pi\sqrt{A/J}\leqslant \min(\beta/4,2\pi)$. Then write $b=\beta-\tilde\alpha$ and $X=b+(|s|+\pi)^2/b$. Then $b\geqslant3\beta/4$ and $X\geqslant b\geqslant 3\beta/4\geqslant \beta/2$. Applying the above, in the large spin limit, we write
			\begin{equation}\label{zupbound}
				|\hat Z^g(X,2\pi)|\leqslant\hat Z^e(X,2\pi)
				\leqslant e^{A(X+2\pi)}
				\left[1+e^{-A(\beta/2+2\pi)}\hat Z^e(\beta/2,2\pi)\right].
			\end{equation}
			To obtain the above, we first used the trace norm inequality and then the fact that $e^{-Xh-2\pi\bar h}\leqslant e^{-(\beta/2)h-2\pi\bar h}$ for each non-vacuum term. The partition function $\hat Z^e(\beta/2,2\pi)$ is also finite since its arguments are fixed to finite values. Now, the following inequalities hold for every real $s$:
			\begin{equation}\label{sineq}
				\frac{(|s|+\pi)^2}{b}\leqslant\frac{2s^2}{\beta}+\frac{4\pi^2}{\beta},\qquad \implies
				X\leqslant\beta+\frac{2s^2}{\beta}+\frac{4\pi^2}{\beta}.
			\end{equation}
			The first comes from $b\geqslant 3\beta/4$ and from ${1\over 2}(|s|-2\pi)^2\geqslant 0$ which implies $\frac43(|s|+\pi)^2\leqslant 2s^2+4\pi^2$. In \eqref{falmodtr}, we use $\exp[-4\pi^2A/X]\leqslant 1$ and considering $b\geqslant 3\beta/4$ at sufficiently large spin, we use
			$4\pi^2A/b\leqslant 16\pi^2A/(3\beta)$ and
			\[
			\sqrt{\frac{2\pi(b^2+(|s|+\pi)^2)}{\tilde\alpha b^2}}
			\leqslant\frac{4J^{1/4}}{3\beta A^{1/4}}\sqrt{\beta^2+(|s|+\pi)^2}.
			\]
			For each $g$, the remaining spin-dependent exponential obeys
			\[
			e^{\tilde\alpha J+(4\pi^2/\tilde\alpha-2\pi)(A-\mathcal T(g))}
			\leqslant e^{4\pi\sqrt{AJ}(1-\mathcal T(g)/(2A))},
			\]
			since $0<\mathcal T(g)\leqslant A$. Combining these bounds yields \eqref{fnv1b} which proves Lemma \ref{fnvac1b}.
		\end{proof}
		\begin{propositionlemma}
			\label{fnvac2b}
			For sufficiently large J, there exists the following bound
			\begin{equation}
				\label{fnv2bound}
				|F_{\alpha,{\rm nonvac}}^{(2)}(\beta+is,J)|\leqslant C_{\alpha}^{(2)}(\beta,A)J^{1/2}\sqrt{\beta^2+(|s|+\pi)^2}~e^{\frac{5\pi}{2}\sqrt{AJ}}e^{\frac{2A}{\beta}s^2}
			\end{equation}
		\end{propositionlemma}
		\begin{proof}
			In contrast to $F_{\alpha,{\rm nonvac}}^{(1)}(\beta+is,J)$,  $F_{\alpha,{\rm nonvac}}^{(2)}(\bl,J)$ admits $\bar{h}\geqslant A$. Therefore, using $\bar{h}\geqslant A$, now we get
			\begin{equation}
				\label{hbrmod}
				\sup_{t\in[-\pi,\pi]}|e^{-\frac{4\pi^2}{z}(\bar{h}-A)}|= e^{-\frac{4\pi^2 \tilde \alpha}{\tilde\alpha^2+\pi^2}(\bar{h}-A)}
			\end{equation}
			Using eqn. \eqref{h1} and  \eqref{hbrmod} firstly in \eqref{fnonvac2} followed by addition of vacuum contribution to $\hat{Z}_g$ and a subsequent modular transformation of $\hat{Z}_g$ to $\hat{Z}^g$, one obtains
			\begin{multline}
				\label{znv2b}
				|F_{\alpha,{\rm nonvac}}^{(2)}(\beta+is,J)|\leqslant \frac{d_\alpha^2}{|G|}e^{\tilde\alpha J} \sqrt{\frac{(\tilde\alpha^2+\pi^2)((\beta-\tilde\alpha)^2+(|s|+\pi)^2)}{\tilde\alpha^2(\beta-\tilde\alpha)^2}} e^{\frac{4\pi^2 A}{\beta-\tilde\alpha}-\frac{4\pi^2(\beta-\tilde\alpha)A}{(\beta-\tilde\alpha)^2+(|s|+\pi)^2}}\\
				\times \sum_{g\in G}\left|\hat{Z}^g\left(\frac{(\beta-\tilde\alpha)^2+(|s|+\pi)^2}{\beta-\tilde\alpha},\frac{\tilde\alpha^2+\pi^2}{\tilde\alpha}\right)\right|
			\end{multline}
			Use the same $b=\beta-\tilde\alpha$ and $X=b+(|s|+\pi)^2/b$ as introduced in the proof of Lemma \ref{fnvac1b}, and further set $Y=\tilde\alpha+\pi^2/\tilde\alpha$. Here, $b$ and $X$ are auxiliary variables. We fix $\beta>0$ and take $J$ sufficiently large keeping $A$ fixed so that $\tilde\alpha=2\pi\sqrt{A/J}\leqslant \min(\beta/4,2\pi)$, implying $b\geqslant 3\beta/4$ and  $X\geqslant b\geqslant 3\beta/4 \geqslant \beta/2$ and $Y\geqslant\pi/2$. Applying the above, we write in the large spin limit
			\begin{equation}\label{zl2bound}
				|\hat Z^g(X,Y)|\leqslant\hat Z^e(X,Y)
				\leqslant e^{A(X+Y)}
				\left[1+e^{-A(\beta/2+\pi/2)}\hat Z^e(\beta/2,\pi/2)\right].
			\end{equation}
			In the first inequality of \eqref{zl2bound}, we used trace-norm inequality. Here, $\hat Z^e(\beta/2,\pi/2)$ is fixed and finite. The exponent containing $J$ in \eqref{znv2b} satisfies
			\begin{equation}
				\label{eqj}
				\tilde\alpha J+AY=\frac{5\pi}{2}\sqrt{AJ}+A\tilde\alpha,
				\qquad A\tilde\alpha\leqslant2\pi A~{\rm since ~at~large~J,A/J\leqslant 1}
			\end{equation}
			Apply \eqref{sineq}, \eqref{zl2bound},\eqref{eqj}, $4\pi^2A/b\leqslant16\pi^2A/(3\beta)$, and $\exp[-4\pi^2A/X]\leqslant 1$ in \eqref{znv2b}. Then it follows that, in the large spin limit
			\begin{equation}\label{bfnv23}
				|F^{(2)}_{\alpha,{\rm nonvac}}(\beta+is,J)|
				\leqslant C^{(2)}_\alpha(\beta,A)\sqrt J\sqrt{\beta^2+(|s|+\pi)^2}
				e^{(5\pi/2)\sqrt{AJ}+2As^2/\beta},
			\end{equation}
			where one may take
			\[
			C^{(2)}_\alpha(\beta,A)=K_\alpha(\beta,A)
			\left[1+e^{-A(\beta/2+\pi/2)}\hat Z^e(\beta/2,\pi/2)\right]
			\]
			for a finite constant $K_\alpha(\beta,A)$ independent of $J$ and $s$. This proves \eqref{fnv2bound}.
		\end{proof}
		Combining Lemma \ref{fnvac1b} and \ref{fnvac2b} completes the proof of the Proposition \ref{fnvacb}.
	\end{proof}
	\begin{proposition}
		\label{fnvac2nd}
		A second upper bound on $|F_{\alpha,{\rm nonvac}}(\beta+is,J)|$ in the large J limit is given by
		\begin{equation}
			\label{fnvb2}
			|F_{\alpha,{\rm nonvac}}(\beta+is,J)|\leqslant \mathfrak{C}_{\alpha}(\beta) \frac{1}{\sqrt{J}} e^{4\pi\sqrt{AJ}}
		\end{equation}
	\end{proposition}
	\begin{proof}
		Using triangular inequality in \eqref{Fdecom} and \eqref{fineq}, we write
		\begin{align}
			|F_{\alpha,{\rm nonvac}}(\beta+is,J)|
			&\leqslant	|F_{\alpha,{\rm vac}}(\beta+is,J)|+|F_{\alpha}(\beta,J)|\nonumber\\
			&\leqslant |F_{\alpha,{\rm vac}}(\beta+is,J)|
			+|F_{\alpha,{\rm vac}}(\beta,J)|
			+|F_{\alpha,{\rm nonvac}}(\beta,J)|\nonumber
		\end{align}
		Apply \eqref{Fbound} to the first two terms and \eqref{fnvb} at $s=0$
		to the last. The latter is
		$O_\beta(\sqrt J e^{4\pi\sqrt{AJ}(1-\xi)})$, which is exponentially small compared to 
		$J^{-1/2}e^{4\pi\sqrt{AJ}}$ coming from the upper bound of $F_{\alpha,{\rm vac}}(\beta+is,J)$ because $\xi>0$. Using $(1+|s|)^{-3/2}\leqslant 1$ gives \eqref{fnvb2}, uniformly for real $s$.
		
		In this subsection we derived two bounds on $|F_{\alpha,{\rm nonvac}}(\beta+is,J)|$, given by Propositions \ref{fnvacb} and \ref{fnvac2nd}.  To identify the scale at which the bounds become comparable, we define $s_*$ by comparing the bounds in \eqref{fnvb} and \eqref{fnvb2} after dropping the factor $\sqrt{\beta^2+(|s|+\pi)^2}$ and the fixed constants
		\begin{equation}
			\label{defsast}
			s_{\ast}=J^{1/4}\sqrt{\frac{2\pi\beta\xi}{\sqrt{A}}}\left(1-\frac{\log J}{4\pi\xi\sqrt{AJ}}\right)^{\frac{1}{2}},
		\end{equation}
		which satisfies $-4\pi\xi\sqrt{AJ}+2A s_*^2/\beta+\log J=0$. The exact cross over of the two bounds, lets say $s=s_{\times}$ is slightly below $s_*$ at large $J$ but both scales are of order $J^{1/4}$.  Proposition \ref{fnvacb} provides a stronger upper bound for $|s|\leqslant s_{\times}$, and Proposition \ref{fnvac2nd}  for $|s|\geqslant s_{\times}$.
	\end{proof}	
	
	\section{Smearing and Inverse Laplace Transformed Domain}\label{smr}
	Given that so far we obtained the large spin asymptotic behaviour and upper bounds on $F_{\alpha,{\rm vac}}(\bl,J)$ and $F_{\alpha,{\rm nonvac}}(\bl,J)$, we now apply them in order to show that $\rho_{J,\alpha}(J+2h)$ averaged over some interval of twist, is determined by the inverse Laplace transform of $F_{\alpha,{\rm vac}}(\bl,J)$, defined as $2\rho_{J,\alpha}^{\rm vac}(J+2h)$. The contribution to $F_{\alpha,{\rm nonvac}}(\bl,J)$ is suppressed by $O(J^{-p})$ $(p\in \mathbb{N}_{>1})$ relative to the scale $e^{4\pi\sqrt{AJ}}/\sqrt{J}$, see Proposition \ref{errorvac}. Followed by this, Proposition \ref{rhojvacc}, relates $\rho_{J,\alpha}^{\rm vac}(J+2h)$ with a known function $\rho_{c,\alpha}(h)$ for each ordinary symmetry sector $\alpha$. But first, we start the discussion by introducing the smearing test function.
	\subsection{Smooth Compactly Supported Test Functions}
	In the following analysis we need a test function which is smooth non-negative and compactly supported. We take it to be compactly supported because it only probes a certain range of twists of the primary operators. As we will see, these test functions provide a smeared spectral density at large spin, see \eqref{keyres}. For our analysis, we choose a particular type of compactly supported test function, which is called the Bump function
	\begin{equation}
		\label{bumpdef}
		\begin{split}
			\psi(h) = 
			\begin{cases}
				e^{\frac{1}{h^2-a^2}} & |h|< a
				\\ \\
				~0 & |h|\geqslant a
			\end{cases}
		\end{split}	
	\end{equation}
	where $a$ can take any positive value but through out the paper we take $a=1$. Now, in order to shift and scale the half-twist intervals, we introduce a shift and scale parameter $h_*$ and $\lambda$ respectively such that
	\begin{equation}
		\label{scbump}
		\psi_{h_{\ast},\lambda}(h):=\frac{1}{\lambda}\psi\left(\frac{h-h_{\ast}}{\lambda}\right)\quad \quad \lambda,h_{\ast}>0
	\end{equation}
	which vanishes outside  $[h_{\ast}-\lambda,h_{\ast}+\lambda]$.  The
	proofs discussed below apply to every fixed smooth compactly supported test functions. However, the Fourier transform of $\psi(h)$ is  defined as
	\begin{equation}
		\label{defftst}
		\hat{\psi}(s):=\int dh e^{ish}\psi(h)
	\end{equation}
	Then, $\hat{\psi}_{h_{\ast}, \lambda}(s-i\beta)$ satisfies the following bound \cite{PalQiaoRees2025}\cite{hormander}
	\begin{equation}
		\label{psihatb}
		|\hat{\psi}_{h_{\ast},\lambda}(s-i\beta)|\leqslant \frac{B_N e^{(\lambda+h_{\ast})\beta}}{(1+\lambda|s|)^N}
	\end{equation}
	where $N$ is any natural number and s is a real number.
	
	\subsection{Estimation of Non-vacuum Error and Universality}
	
	As we previously mentioned in the beginning of section \ref{smr} that we estimate the coarse-grained error in approximating $\rho_{J,\alpha}(J+2h)$ by its vacuum contribution $\rho_{J,\alpha}^{\rm vac}(J+2h)$ at large spin in some fixed twist interval
	\begin{equation}
		\label{lapf}
		F_{\alpha,{\rm vac}}(\beta_L, J)=2\int_{t_{\alpha}}^{\infty} dh~ \rho_{J,\alpha}^{\rm vac}(J+2 h) e^{-\beta_L (h-A)}.
	\end{equation}
	Therefore, $2\rho_{J,\alpha}^{\rm vac}(J+2h)$ is the inverse Laplace transform of $F_{\alpha,{\rm vac}}(\bl,J)$. 
	
	\begin{proposition}
		\label{errorvac}
		In the large J limit, the quantity $\rho_{J,\alpha}(J+2h)-\rho_{J,\alpha}^{\rm vac}(J+2h)$ smeared against a smooth function $\psi_{h_{\ast},\lambda}(h)$ that is compactly supported in the interval $h\in [h_{\ast}-\lambda,h_{\ast}+\lambda]$ is polynomially suppressed compared to the Cardy-like growth. For $p$ being any natural number, $1/4>\epsilon>0$ and $\delta>0$ 
		\begin{equation}
			\label{error}
			\int_{t_\alpha}^{\infty}dh\, \psi_{h_{\ast},\lambda}(h)(\rho_{J,\alpha}(J+2h)-\rho_{J,\alpha}^{\rm vac}(J+2h))= \frac{1}{\sqrt{2J}}e^{4\pi\sqrt{AJ}}\,o(J^{-p})
		\end{equation}
		as $J\to\infty$, uniformly for  $h_*$ in any fixed compact interval and for 
		\begin{equation}
			\label{lamboun}
			\frac{\delta}{J^{1/4-\epsilon}}\leqslant \lambda\leqslant \lambda_0\qquad (\lambda_0>0,\,\,\mathrm{finite ~indep. ~of~J})
		\end{equation}
		In the above relation, $\psi_{h_{\ast},\lambda}(h)$  and $\rho_{J,\alpha}^{\rm vac}(J+2h)$ are defined in \eqref{scbump} and \eqref{lapf} respectively.
	\end{proposition}
	\begin{proof}
		For fixed \(\beta>0\), Fourier inversion gives
		\begin{multline}
			2\int dh\psi_{h_{\ast},\lambda}(h)(\rho_{J,\alpha}(J+2h)-\rho_{J,\alpha}^{\rm vac}(J+2h))\\
			\label{errorsp}
			=\int_{-\infty}^{\infty} \frac{ds}{2\pi}e^{-(\beta+is)A}\hat{\psi}_{h_{\ast},\lambda}(s-i\beta)F_{\alpha,{\rm nonvac}}(\beta+is,J)
		\end{multline}
		where $\hat{\psi}_{h_{\ast},\lambda}(s)$ is defined in \eqref{defftst}.
		Now, we decompose the s integral in \eqref{errorsp} at $|s|=s_{\ast}/2$ using $s_*$ from \eqref{defsast}. We can instead choose to decompose at some $s_{\ast}/n$ with $n\in \mathbb{Z}_{>1}$. In this case, we choose $n=2$.
		So, for $|s|\leqslant s_{\ast}/2$, putting the upper bound on \eqref{errorsp} using \eqref{psihatb} and \eqref{fnvb} and further manipulating 
		
		\begin{align}
			&\leqslant  
			B_N e^{(\lambda+h_{\ast})\beta}e^{-\beta A}\widetilde{C}_{\alpha}(\beta)\sqrt{J}\sqrt{\beta^2+(\pi+s_{\ast}/2)^2}e^{4\pi\sqrt{AJ}(1-\xi)}\nonumber \\
			\label{sdecom}
			&\hspace{160pt}\times\biggl[\int_{1\leqslant |s|\leqslant s_{\ast}/2} \frac{ds}{2\pi}|s|e^{\frac{2A}{\beta}|s|^2}+\int_{-1}^{1} \frac{ds}{2\pi}e^{2A|s|^2/\beta}\biggr]\\
			&\leqslant C'_{\alpha}(\beta) e^{(\lambda_0+h_*)\beta}\sqrt{\beta^2+\left(\frac{s_{\ast}}{2}+\pi\right)^2}\sqrt{J}e^{4\pi\sqrt{AJ}(1-\xi)}\biggl[e^{\frac{A s_{\ast}^2}{2\beta}}+e^{\frac{2A}{\beta}}\left(\frac{4A}{\beta}-1\right)\biggr]\nonumber\\
			\label{slesfnvb}
			&=O\left(J^{\frac{1}{2}}\,e^{4\pi\sqrt{AJ}(1-\frac{3}{4}\xi)+(\lambda_0+h_*)\beta}\right)=\frac{1}{\sqrt{2J}}e^{4\pi\sqrt{AJ}}O(J\,e^{-3\pi\xi\sqrt{AJ}+(\lambda_0+h_*)\beta})
		\end{align}
		We have inserted $|s|$ inside the first integral in \eqref{sdecom} because its integration range satisfies $|s|\geqslant 1$. In \eqref{slesfnvb}, we used \eqref{psihatb} and  $e^{As_*^2/2\beta}=J^{-1/4}e^{\pi\xi\sqrt{AJ}}$. In \eqref{slesfnvb}, $\exp[\beta(\lambda_0+h_*)]$ is finite since $h_*$ is bounded in a compact interval and $\lambda_0$ is a finite positive $J$-independent quantity.

		Now, on the other hand, for $|s|\geqslant s_{\ast}/2$, \eqref{errorsp} is upper bounded using \eqref{fnvb2} and \eqref{psihatb}
		\begin{align}
			\label{upbfnv}
			\leqslant \frac{\mathfrak{C}_{\alpha}(\beta)}{\sqrt{J}}e^{4\pi\sqrt{AJ}}\int_{|s|\geqslant s_{\ast}/2}\frac{ds}{2\pi}|\hat{\psi}_{h_{\ast},\lambda}(s-i\beta)|&\leqslant
			\frac{\mathfrak{C}_{\alpha}(\beta)}{\sqrt{J}}e^{4\pi\sqrt{AJ}}\frac{B_N e^{\beta(h_*+\lambda)}}{\pi\lambda(N-1)(1+\lambda s_{\ast}/2)^{N-1}}\\
			&=\frac{1}{\sqrt{2J}}e^{4\pi\sqrt{AJ}}O\left(e^{h_*\beta}J^{\frac{1}{4}-N\epsilon}\right)
			\label{sgorder}
		\end{align}
		where in the last line,we substituted the lower bound on $\lambda$ given by \eqref{lamboun}.
		For any $\epsilon>0$, we can take $N$ to be sufficiently large so that $N\epsilon-\frac{1}{4}>p$ with $N>1$ where $p$ is some natural number. Therefore, combining the results given by \eqref{slesfnvb} and \eqref{sgorder} directly proves Proposition \ref{errorvac}.
	\end{proof}	
	\begin{proposition}
		\label{rhojvacc}
		At sufficiently large spin, for $h$ in any finite interval, the inverse Laplace transform of $F_{\alpha,{\rm vac}}(\bl,J)$ , namely $\rho_{J,\alpha}^{\rm vac}(J+2h)$ can be expressed uniformly in $h$ in terms of the known function $\rho_{c,\alpha}(h)$ as follows
		\begin{equation}
			\label{rhojc}
			\lim_{J\to \infty} 2\sqrt{2J}e^{-4\pi\sqrt{AJ}}\rho_{J,\alpha}^{\rm vac}(J+2h)=\rho_{c,\alpha}(h)
		\end{equation}
		where $\rho_{c,\alpha}(h)$ is defined in \eqref{rhoch}.
	\end{proposition}
	\begin{proof}
		Performing the inverse Laplace transformation of \eqref{lapf}, we get
		\begin{equation}
			\label{rhovac}
			2\rho_{J,\alpha}^{\rm vac}(J+2h)=\int \frac{ds}{2\pi} F_{\alpha,{\rm vac}}(\beta+is,J)e^{(\beta+is)(h-A)}
		\end{equation}
		Similarly, from \eqref{rhol}, we obtain 
		\begin{equation}
			\label{rhoc}
			\rho_{c,\alpha}(h)=\int \frac{ds}{2\pi} f(\beta+is)e^{(\beta+is)(h-A)}
		\end{equation}
		where
		\begin{equation}\label{fbldef}
			f(\beta_L):=\frac{d_\alpha^2}{|G|}\sqrt{\frac{2\pi}{\beta_L}}
			e^{\frac{4\pi^2A}{\beta_L}}\left(1-e^{-\frac{4\pi^2}{\beta_L}}\right).
		\end{equation}
		Define the quantities
		\begin{align}
			\label{rjvacdef}
			R_{\alpha}^{\rm vac}(J,h)&= 2\sqrt{2J}e^{-4\pi\sqrt{AJ}}\rho_{J,\alpha}^{\rm vac}(J+2h)-\rho_{c,\alpha}(h)\\
			\label{ejdef}
			E_J(\beta,s)&=\sqrt{2J}e^{-4\pi\sqrt{AJ}}F_{\alpha,\rm vac}(\beta+is,J)-f(\beta+is)
		\end{align}
		From \eqref{rhovac} and \eqref{rhoc}, using triangular inequality, yields
		\begin{equation}
			\label{rhodiff}
			\limsup_{J\to\infty}\left|R_{\alpha}^{\rm vac}(J,h)\right|
			\leqslant e^{\beta(h-A)} \lim_{J\to\infty}\int_{-\infty}^{+\infty} \frac{d s}{2 \pi}\left|E_J(\beta,s)\right|
		\end{equation}
		 We exchange the large J limit and the s-integral in the RHS of \eqref{rhodiff} using dominated convergence theorem described in Appendix \ref{dctappen}. Now, \eqref{largeJfvac} implies that the RHS of \eqref{rhodiff} approaches $0^{+}$. The additional factor $e^{\beta(h-A)}$ is bounded for $h$ in any finite interval. This completes the proof of the Proposition \ref{rhojvacc}. \\
		\\[4pt]
		\textbf{Universality of Coarse grained Spectral Density}\\
		\\
		The non-vacuum error has the rapid decay established in Proposition \ref{errorvac}. For centres in a fixed compact interval and widths $\lambda\leqslant \lambda_0$ where $\lambda_0$ is positive finite and independent of $J$, the vacuum limit proved in Proposition \ref{rhojvacc} implies
		\begin{equation}
			\nonumber
			\left|\int dh\, \psi_{h_*,\lambda}(h)R_{\alpha}^{\rm vac}(J,h)\right|=o(1)
		\end{equation}
		uniformly as the centre and width vary. Together with Proposition \ref{errorvac}, this implies
		\begin{equation}
			\label{keyres}
			\int dh~ \psi_{h_{\ast},\lambda}(h)\rho_{J,\alpha}(J+2h)
			\underset{J\to\infty}{=}\frac{e^{4\pi\sqrt{AJ}}}{2\sqrt{2J}}\left[\int dh~ \psi_{h_{\ast},\lambda}(h)\rho_{c,\alpha}(h)+o(1)\right]
		\end{equation}
		The quantity $\rho_{c,\alpha}(h)$ is given by \eqref{rhoch}. In the above, $\psi_{h_{\ast},\lambda}(h)$ is a bump function defined in \eqref{bumpdef} and \eqref{scbump}. It allows us to pick any window of twist of the primary operators satisfying $2h\in (2h_{\ast}-2\lambda, 2h_{\ast}+2\lambda)$ where $\lambda$ satisfies the bound 
		\begin{equation}
			\frac{\delta}{J^{1/4-\epsilon}}\leqslant\lambda\leqslant \lambda_0 \qquad (\delta>0,0<\epsilon <1/4)
		\end{equation}
		The smearing of $\rho_{J,\alpha}(J+2h)$ against a compactly supported test function in \eqref{keyres} somewhat provides a coarse-grained result for the symmetry-resolved large spin-J spectral density.
	\end{proof}

	\section{Implications}\label{cons}
	Eqn. \eqref{keyres} implies that in the large spin limit, the spectral density in each symmetry sector smeared against a compactly supported bump function demonstrates a universal Cardy-like behaviour accompanied by factors that depend on the irreducible representation through the function $\rho_{c,\alpha}(h)$. But the smeared density by a compactly supported smooth test function can not directly count the number of states in a given twist interval. The reason is that the test function is a smooth function and does not weight each state inside the window equally. Physical states are counted by indicator functions defined by 
	\begin{equation}
		\label{indicdef}
		\theta_{[a,b]}(h)=\begin{cases}
			1, & h\in [a,b]\\
			0, & h\notin [a,b] 
		\end{cases}
		\quad\quad  (a,b\in \mathbb{R}, \, b>a)
	\end{equation}
	that provide equal weight to every state in some interval of twist, but it is not smooth although it is compactly supported. Using the main result \eqref{keyres}, we estimate the number of states in each individual symmetry sector in a twist interval of width bounded below by some $4\delta J^{-1/4+\epsilon}$ located anywhere in the domain $\bigl[\frac{c-1}{12},\infty\bigr)$. As a result, the maximum spacing between two adjacent states in the large-J limit vanishes with a particular spin dependent scaling.
	
	\begin{corollary}
		\label{cor:statenumber}
		In a particular symmetry sector $\alpha$, if $\mathcal{N}_{\alpha}(h_{\ast},\delta,\gamma,J)$ denotes the number of Virasoro primary states within any window of twist satisfying $h\in [h_{\ast}-\delta J^{-\gamma},h_{\ast}+\delta J^{-\gamma}]$ around some twist value $2h_{\ast}$ with $\delta>0$ and $\gamma\in[0,1/4)$, then we obtain 
		\begin{equation}
			\label{corolnumst}
			\lim_{J\to\infty}\left[\sqrt{2J}e^{-4\pi\sqrt{AJ}} J^{\gamma}\mathcal{N}_{\alpha}(h_{\ast},\delta,\gamma,J)\right]=
			\begin{cases}
				\int_{h_{\ast}-\delta}^{h_{\ast}+\delta} dh\, \rho_{c,\alpha}(h), & \gamma=0\\
				2\delta \rho_{c,\alpha}(h_{\ast}), & \gamma \in (0,1/4)	
			\end{cases}
		\end{equation}
		where mathematically, 
		\begin{equation}
			\label{numstatesdef}
			\mathcal{N}_{\alpha}(h_{\ast},\delta,\gamma,J):=2\int dh \, \theta_{[h_{\ast}-\delta J^{-\gamma},h_{\ast}+\delta J^{-\gamma}]}(h)\, \rho_{J,\alpha}(J+2h)
		\end{equation}
		with $\theta_{[a,b]}(h)$ is an indicator function defined in \eqref{indicdef}.
	\end{corollary}
	
	\begin{proof}[Proof of Corollary~\ref{cor:statenumber}]
		We follow the argument of Corollary~4.6 in
		\cite{PalQiaoRees2025}, for the symmetry sector $\alpha$.
		Let us consider a non-negative smooth compactly supported function $\psi(h)$
		such that $\psi(h)\geqslant\theta_{[-1,1]}(h)$, and rescale it using \eqref{scbump} with $\lambda=\delta J^{-\gamma}$.
		Positivity of the spectral density and \eqref{numstatesdef} give
		\[
		\mathcal{N}_{\alpha}(h_{\ast},\delta,\gamma,J)
		\leqslant
		2\delta J^{-\gamma}\int dh\,
		\psi_{h_{\ast},\delta J^{-\gamma}}(h)\,
		\rho_{J,\alpha}(J+2h).
		\]
		Since $\gamma<1/4$, this scale satisfies \eqref{lamboun} for any
		fixed $0<\epsilon<1/4-\gamma$. Applying \eqref{keyres} and using
		the continuity of $\rho_{c,\alpha}(h)$, we obtain
		\[
		\limsup_{J\to\infty}
		\left[
		\sqrt{2J}\,e^{-4\pi\sqrt{AJ}}J^{\gamma}
		\mathcal{N}_{\alpha}(h_{\ast},\delta,\gamma,J)
		\right]
		\leqslant
		\begin{cases}
			\displaystyle
			\delta\int dh\,
			\psi_{h_{\ast},\delta}(h)\rho_{c,\alpha}(h),
			& \gamma=0,\\[6pt]
			\displaystyle
			\delta\rho_{c,\alpha}(h_{\ast})\int dh\,\psi(h),
			& 0<\gamma<1/4.
		\end{cases}
		\]
		The LHS of the above eqn. does not contain $\psi_{h_*,\lambda}$.
		Therefore, taking the infimum over smooth upper approximations to $\theta_{[-1,1]}$ on both sides gives
		\[
		\limsup_{J\to\infty}
		\left[
		\sqrt{2J}\,e^{-4\pi\sqrt{AJ}}J^{\gamma}
		\mathcal{N}_{\alpha}(h_{\ast},\delta,\gamma,J)
		\right]
		\leqslant
		\begin{cases}
			\displaystyle
			\int_{h_{\ast}-\delta}^{h_{\ast}+\delta}
			dh\,\rho_{c,\alpha}(h),
			& \gamma=0,\\[6pt]
			2\delta\rho_{c,\alpha}(h_{\ast}),
			& 0<\gamma<1/4.
		\end{cases}
		\]
		Repeating the argument with smooth lower approximations
		$0\leqslant\psi(h)\leqslant\theta_{[-1,1]}(h)$ and taking their supremum
		gives the same above expression involving $\rho_{c,\alpha}(h)$, now as a lower bound on the $\liminf$. Hence, the two bounds coincide, proving \eqref{corolnumst}.
	\end{proof}

	\begin{corollary}
		\label{corolsp}
		In each symmetry sector $``\alpha"$, define a quantity $\ell_{J,\alpha}(a,b)$ which represents the maximum spacing between two adjacent spin-J states with half-twist such that $h\in (a,b)$ with $A<a<b<\infty$, then we have the following asymptotic fall-off of $\ell_{J,\alpha}(a,b)$ in the large spin limit as a function of $J$  
		\begin{equation}
			\lim_{J\to\infty}J^{1/4-\epsilon}\,\ell_{J,\alpha}(a,b)=0, \quad \forall \epsilon>0
		\end{equation}
	\end{corollary}	
	\begin{proof}[Proof of Corollary~\ref{corolsp}]
		Following the argument of Corollary~4.7 in \cite{PalQiaoRees2025},
		consider, $\lambda=\delta J^{-1/4+\epsilon}$, $0<\epsilon<1/4$ and any $\delta>0$.
		Choose the positive bump $\psi(h)$ as given in \eqref{bumpdef},
		so that $\hat\psi(0)>0$.
		By \eqref{keyres} and continuity of $\rho_{c,\alpha}$,
		\[
		2\sqrt{2J}\,e^{-4\pi\sqrt{AJ}}
		\int dh\,\psi_{h_{\ast},\lambda}(h)\rho_{J,\alpha}(J+2h)
		=\hat\psi(0)\rho_{c,\alpha}(h_{\ast})+o(1),
		\]
		uniformly for $h_{\ast} \in [a,b]$. Since we have $A<a<b$, the continuous function $\rho_{c,\alpha}$ is positive on $[a,b]$ and attains a positive minimum there. Hence the integral is positive for all such $h_*$ if $J$ is large enough. Any gap in $(a,b)$ longer than $2\lambda$ would make the integral vanish.
		Therefore $\ell_{J,\alpha}(a,b)\leqslant 2\delta J^{-1/4+\epsilon}$
		for sufficiently large $J$, and
		\[
		0\leqslant\limsup_{J\to\infty}
		J^{1/4-\epsilon}\ell_{J,\alpha}(a,b)\leqslant 2\delta.
		\]
		Since $\delta>0$ is arbitrary, the desired limit is zero. The case $\epsilon\geq1/4$ is obvious  from the result for $0<\epsilon<1/4$.
	\end{proof}

	\section{Anomalous and Non-invertible Discrete Symmetry Sectors}\label{sec:extensions}
	The tube algebra background for anomalous and  non-invertible symmetry follows \cite{Lin:2022etc}\cite{Chang:2018iay}\cite{Lin2019}.
	In this section, we extend the large spin analysis from non-anomalous to anomalous and non-invertible discrete finite symmetries. Appendix \ref{app:nochiral} proves the absence of primaries
	with weights $(h,0)$ or $(0,\bar h)$ from the spectrum in the partition functions. Appendix \ref{app:twistgap} derives the upper bound on the resolved twist gaps
	
	\subsection{Anomalous Discrete Symmetries}\label{sec:anomalous}
	Consider a finite group $G$ of invertible internal symmetries in a 2d CFT. Each group element $g\in G$ is represented by a topological symmetry defect line. These lines fuse
	according to group multiplication. There exists normalized junction that joins the lines labelled
	by $g$ and $h$ into the line labelled by $gh$.
	
	For three lines, lets say, we first fuse $g$ with $h$ and then with $k$, or first fuse $h$ with $k$ and then with $g$, which obtains the same line $ghk$. But, the two compositions of choosing the junctions can differ by a phase. We write this relation schematically as
	\begin{equation}
		\label{anfu}
		g(hk)=\omega(g,h,k)(gh)k,
		\qquad \omega(g,h,k)\in U(1).
	\end{equation}
	In the above junction composition, $\omega(g,h,k)$ is some phase. This phase is constrained using four lines $g,h,k,l$. There are two ways to go from
	$((gh)k)l$ to $g(h(kl))$:
	\begin{align}
		((gh)k)l
		&\xrightarrow{\omega(g,h,k)}
		(g(hk))l
		\xrightarrow{\omega(g,hk,l)}
		g((hk)l)
		\xrightarrow{\omega(h,k,l)}
		g(h(kl)),
		\notag\\
		((gh)k)l
		&\xrightarrow{\omega(gh,k,l)}
		(gh)(kl)
		\xrightarrow{\omega(g,h,kl)}
		g(h(kl)).
		\label{an:pentagonroutes}
	\end{align}
	Comparing the phase accumulation in both the pathways, one obtains the condition 
	\begin{equation}
		\label{an:threecocycle}
		\omega(h,k,l)\,\omega(g,hk,l)\,\omega(g,h,k)
		=
		\omega(g,h,kl)\,\omega(gh,k,l).
	\end{equation}
	This is the three-cocycle condition. Thus $\omega\in Z^3(G,U(1))$, where $Z^3(G,U(1))$ is the group of $U(1)$-valued functions of
	three group elements satisfying \eqref{an:threecocycle}. The normalization condition we choose for the three-cocycle is
	\begin{equation}
		\omega(e,h,k)=\omega(g,e,k)=\omega(g,h,e)=1.
	\end{equation}

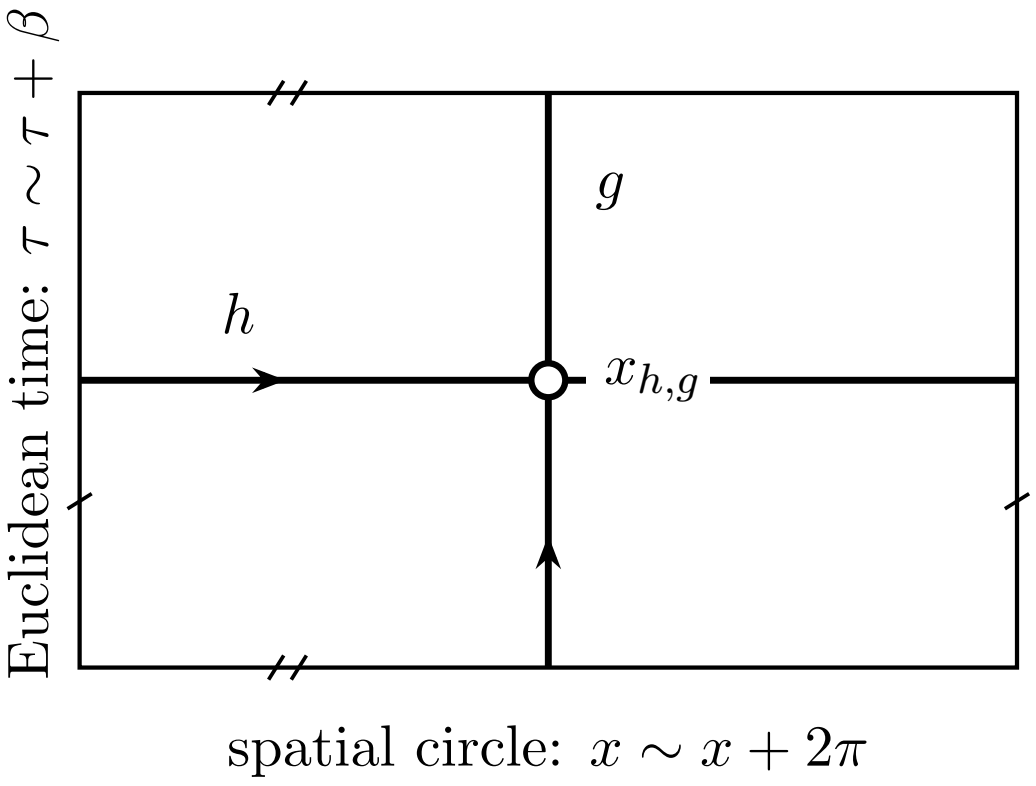
\begin{figure}[t]
		\centering
		\begin{tikzpicture}[scale=1.0]

			\def\W{6.2}
			\def\H{3.8}
			\def\gx{3.1}
			\def\hy{1.9}

			\draw[line width=0.8pt] (0,0) rectangle (\W,\H);

			\node[below=7pt] at (\W/2,0)
			{spatial circle: \(x\sim x+2\pi\)};
			
			\node[rotate=90,above=7pt] at (0,\H/2)
			{Euclidean time: \(\tau\sim\tau+\beta\)};

			\draw[line width=0.7pt] (-0.08,1.05) -- (0.08,1.15);
			\draw[line width=0.7pt] (\W-0.08,1.05) -- (\W+0.08,1.15);

			\draw[line width=0.7pt] (1.25,-0.08) -- (1.35,0.08);
			\draw[line width=0.7pt] (1.40,-0.08) -- (1.50,0.08);
			
			\draw[line width=0.7pt] (1.25,\H-0.08) -- (1.35,\H+0.08);
			\draw[line width=0.7pt] (1.40,\H-0.08) -- (1.50,\H+0.08);

			\draw[
			line width=1.3pt,
			decoration={
				markings,
				mark=at position 0.23 with
				{\arrow{Stealth[length=2.2mm]}}
			},
			postaction={decorate}
			]
			(\gx,0) -- (\gx,\H);
			
			\node[right=5pt] at (\gx,3.15) {\(g\)};

			\draw[
			line width=1.3pt,
			decoration={
				markings,
				mark=at position 0.22 with
				{\arrow{Stealth[length=2.2mm]}}
			},
			postaction={decorate}
			]
			(0,\hy) -- (\W,\hy);
			
			\node[above=5pt] at (1.05,\hy) {\(h\)};

			\filldraw[fill=white,line width=1.2pt]
			(\gx,\hy) circle (3.2pt);
			
			\node[
			right=7pt,
			fill=white,
			inner sep=1.5pt
			]
			at (\gx,\hy)
			{\(\,x_{h,g}\)};

		\end{tikzpicture}
		
		\caption{
			Rectangular presentation of the torus with unitary operator $U_g(h)$ inserted in the defect Hilbert space $\mathcal{H}_g$. Operator insertion is represented by the \(h\)-line and defect is represented by the \(g\)-line. The \(h\)-line wraps the spatial circle and meets the vertical \(g\)-line at a chosen junction
			\(x_{h,g}\in\operatorname{Hom}(h\otimes g,g\otimes h)\). Such a junction exists for \(h\in C_G(g)\), so that \(hg=gh\).}
		\label{fig:Ug-h-junction}
	\end{figure}

	Now, suppose the junction joining $g$
	and $h$ is multiplied by $e^{i\lambda(g,h)}$. Then the left and right of \eqref{anfu} acquire phases as follows
	\begin{equation}
		{\rm left:}~e^{i[\lambda(h,k)+\lambda(g,hk)]},
		\qquad
		{\rm right:}~e^{i[\lambda(g,h)+\lambda(gh,k)]}.
	\end{equation}
	which changes the three-cocycle $\omega$ to $\omega'$
	\begin{equation}
		\label{an:threecoboundary}
		\omega'(g,h,k)
		=
		e^{i[\lambda(h,k)+\lambda(g,hk)-\lambda(g,h)-\lambda(gh,k)
			]}
		\omega(g,h,k).
	\end{equation}
	The phase multiplying $\omega$ is a three-coboundary $\omega'/\omega$.  Considering $\omega$ and $\omega'$ related by a 3-coboundary equivalent, since they describe equivalent choices of junction phases, forms an equivalence class\\[-5pt]
	\begin{equation}
		[\omega]\in H^3(G,U(1)),
		\qquad
		H^3(G,U(1))
		=
		\frac{Z^3(G,U(1))}{B^3(G,U(1))},
	\end{equation}\\[-10pt]
	where $B^3(G,U(1))$ is the group of three-coboundaries. The above equivalence class $[\omega]$ is called the anomaly class. We next consider the $g$-twisted Hilbert space $\mathcal H_g$. Acting with $h\in G$ sends the defect $g$ to $hgh^{-1}$. Schematically, 
	\begin{equation}
		h\cdot  g\phi(x)=h\phi(x+2\pi)
		\implies (h g h^{-1})(h\phi(x))=h\phi(x+2\pi)
	\end{equation}
	The subgroup preserving the defect sector
	$\mathcal H_g$ is called the centralizer
	\begin{equation}
		C_G(g)=\{h\in G:hg=gh\}.
	\end{equation}
	For $h\in C_G(g)$, the operator $U_g(h)$ represents a $h$-line wrapping the spatial circle and it meets the vertical defect line $g$ at a chosen junction as depicted in Figure \ref{fig:Ug-h-junction}. 
	
	The product $U_g(h_1)U_g(h_2)$ is represented by two successive insertions, with $h_2$ acting first. Away from the $g$-line, the two insertion lines fuse into $h_1h_2$. Since the corresponding junction space is one-dimensional, choosing a normalized junction basis would lead to the fact that the two constructions differ by
	a phase. This phase can be obtained by resolving the junctions
	and applying \eqref{anfu}. 
	\begin{align}
		(h_1h_2)g
		&\xrightarrow{\omega(h_1,h_2,g)}
		h_1(h_2g)
		\xrightarrow{\text{$h_2$--$g$ junction}}
		h_1(gh_2),
		\notag\\
		h_1(gh_2)
		&\xrightarrow{\omega(h_1,g,h_2)^{-1}}
		(h_1g)h_2
		\xrightarrow{\text{$h_1$--$g$ junction}}
		(gh_1)h_2,
		\notag\\
		(gh_1)h_2
		&\xrightarrow{\omega(g,h_1,h_2)}
		g(h_1h_2)
		\label{an:inducedmultiplierderivation}
	\end{align}
	The inverse phase in the second line is due to the association in the inverse direction, see \eqref{anfu}. Comparison with direct insertion gives
	\begin{equation}
		\label{an:inducedmultiplier}
		\omega_g(h_1,h_2)
		=
		\frac{\omega(g,h_1,h_2)\,\omega(h_1,h_2,g)}
		{\omega(h_1,g,h_2)},
		\qquad h_1,h_2\in C_G(g)
	\end{equation}
	Inserting the above local relation into the unitary representations of these symmetry insertion lines in g-twisted sector therefore gives
	\begin{equation}
		\label{an:projective}
		U_g(h_1)U_g(h_2)
		=
		\omega_g(h_1,h_2)U_g(h_1h_2),
		\qquad |\omega_g(h_1,h_2)|=1.
	\end{equation}
	Now, in order to retain the associativity of operator multiplication, $\omega_g$ satisfies
	\begin{equation}
		\label{an:twococycle}
		\omega_g(h_1,h_2)\,\omega_g(h_1h_2,h_3)
		=\omega_g(h_2,h_3)\,\omega_g(h_1,h_2h_3)
	\end{equation}
	This is the two-cocycle condition. So,
	$\omega_g\in Z^2(C_G(g),U(1))$ which is the group of  $U(1)$ valued functions involving two elements belonging to $C_G(g)$ that satisfies \eqref{an:twococycle}. The phases of the insertion junctions are not fixed uniquely. Under the following redefinition of $U(g)$
	\begin{equation}
		U'_g(h)=e^{i\lambda_g(h)}U_g(h).
	\end{equation}
	leads \eqref{an:projective} into the form
	\begin{align}
		U'_g(h_1)U'_g(h_2)
		&=
		e^{i[\lambda_g(h_1)+\lambda_g(h_2)
			-\lambda_g(h_1h_2)]}
		\omega_g(h_1,h_2)U'_g(h_1h_2).
	\end{align}
	The new multiplier is therefore
	\begin{equation}
		\label{an:twocoboundary}
		\omega'_g(h_1,h_2)
		=
		e^{i[\lambda_g(h_1)+\lambda_g(h_2)
			-\lambda_g(h_1h_2)]}
		\omega_g(h_1,h_2).
	\end{equation}
	The additional phase is a two-coboundary. Multipliers
	related by \eqref{an:twocoboundary} belong to the same
	cohomology class,
	\begin{equation}
		[\omega_g]\in H^2(C_G(g),U(1)),
		\qquad
		H^2(C_G(g),U(1))
		=
		\frac{Z^2(C_G(g),U(1))}{B^2(C_G(g),U(1))}.
	\end{equation}
	
	The induced class $[\omega_g]$ depends only on the
	anomaly class $[\omega]$. Substituting
	\eqref{an:threecoboundary} into
	\eqref{an:inducedmultiplier} gives
	\eqref{an:twocoboundary} with
	\begin{equation}
		\lambda_g(h)=\lambda(h,g)-\lambda(g,h).
	\end{equation}
	Thus, the fusion junctions modify the induced multiplier only by a two-coboundary.\\
	\\
	\textbf{Character Orthogonality}\\
	\\
	We now fix the phases of $U_g(h)$, and hence a
	particular multiplier $\omega_g$. Every irreducible representation
	appearing in this space then satisfies
	\eqref{an:projective} with the same two-cocycle
	$\omega_g$. The label $\alpha$ denotes different projective irreducible representations that share the same
	multiplier $\omega_g$. We denote the dimension and character of such a representation by $d_\alpha^{(g)}$ and
	$\chi_\alpha^{(g)}(h)$, respectively. The characters $\chi_\alpha^{(g)}(h)$ are therefore defined using
	the same representative $\omega_g$ of the
	cohomology class $[\omega_g]$. 
	\begin{equation}
		\label{an:chr}
		\chi_\alpha^{(g)}(h)=\operatorname{Tr}_{\alpha} U_g(h),
		\chi_\alpha^{(g)}(e)=d_\alpha^{(g)},
	\end{equation}
	where the trace is taken over one copy of the
	irreducible representation labelled by $\alpha$,
	and we choose $U_g(e)=\mathbf 1$. For two irreducible representations with the same
	multiplier $\omega_g$, projective character orthogonality gives
	\begin{equation}
		\label{an:orthog}
		\frac{1}{|C_G(g)|}
		\sum_{h'\in C_G(g)}
		\chi_\alpha^{(g)}(h')^*
		\chi_\gamma^{(g)}(h')
		=
		\delta_{\alpha\gamma}.
	\end{equation}
	Unitarity also implies
	\begin{equation}
		\label{an:chrbounds}
		|\chi_\alpha^{(g)}(h')|
		\leqslant d_\alpha^{(g)}.
	\end{equation}
	If the two representations are initially written with different but cohomologous multipliers, one must rephase them to a common multiplier before applying \eqref{an:orthog}. In general, the orthogonality relation \eqref{an:orthog} does not hold for characters belonging to different cohomology classes.
	
	The above character orthogonality given by \eqref{an:orthog} has also been found from the more general character orthogonality relation for non-invertible symmetries. Non-invertible character orthogonality is obtained from the definition of dual tube algebra operators corresponding to the Markov trace on the corner algebra, see Appendix \ref{app:cornerorthogonality}. We will talk about the fusion category formalism for the non-invertible symmetries in detail later in section \ref{sec:noninvertible}.
	
	However, let $i$ labels primary multiplets of weights
	$(h_{\alpha,i},\bar h_{\alpha,i})$ transforming under the irreducible representation $\alpha$ in the defect sector g.
	The index within one $\omega_g-$projective irreducible representation copy runs from $1$ to $d_\alpha^{(g)}$.
	The state-counting density is therefore
	\begin{equation}\label{an:density}
		\rho_\alpha^{(g)}(h,\bar h)
		=d_\alpha^{(g)}\sum_{i\ {\rm nonvac}}
		\delta(h-h_{\alpha,i})\delta(\bar h-\bar h_{\alpha,i})
	\end{equation}
	Here $d_\alpha^{(g)}$ is the projective irrep. dimension and the label $``i" $ counts the non-vacuum primary multiplets transforming under projective irrep. $\alpha$ associated with multiplier \(\omega_g\).\\
	\\[1pt]
	\textbf{Partition Functions}\\
	\\
	For particular anomalous group element $g\in G$, the twisted Hilbert space is $\mathcal{H}_g$. Then
	\begin{equation}
		\mathcal{H}_g=\bigoplus_{\alpha}W_{g}^{\alpha}\otimes V_{\alpha}
	\end{equation}
	where $W_{g}^\alpha$ is the finite dimensional vector space carrying one copy of the projective irrep.$\alpha$ of $C_G(g)$ with  multiplier $\omega_g$ and $V_{\alpha}$ is multiplicity vector space containing all the copies of projective irrep. $\alpha$ (different multiplets) in $\mathcal{H}_g$ including the conformal weights and descendants. 
	\begin{equation}
		\dim W^\alpha_g=d_{\alpha}^{(g)}>0
	\end{equation}
	The twisted-twining partition function $Z_{g,k}$ and projective irrep. resolved partition function $Z_{\alpha}^{(g)}$ in g-twisted sector are defined as follows
	\begin{align}
		Z_{g,k}(\beta_L,\beta_R)
		&=\Tr_{\mathcal H_g}\!\left[
		U_g(k)e^{-\beta_L(L_0-c/24)-\beta_R(\bar L_0-c/24)}\right],
		\label{an:Ztrace}\\
		\label{an:zalphag}
		Z_\alpha^{(g)}(\beta_L,\beta_R)
		&=d_{\alpha}^{(g)}\,\Tr_{V_{\alpha}}\!\left[
		e^{-\beta_L(L_0-c/24)-\beta_R(\bar L_0-c/24)}\right]\\
		\label{an:primrel}
		\implies Z_{g,k}(\beta_L,\beta_R)&=\sum_\alpha \frac{\chi_{\alpha}^{(g)}(k)}{d_{\alpha}^{(g)}}Z_{\alpha}^{(g)}(\beta_L,\beta_R)
	\end{align}
	The quantity $\chi_{\alpha}^{(g)}(h)$ is the character for the $\omega_g-$projective irrep $\alpha$ in g-twisted sector
	\begin{equation}
		\label{an:chranom}
		\chi_{\alpha}^{(g)}(k)=\Tr_{W^\alpha_g}\left[\pi_{\alpha,g}(U_g(k))\right]
	\end{equation}
	where $\pi_{\alpha,g}(U_g(k))$ is the matrix representation of unitary operator  $U_g(k)$. Now, using character orthogonality theorem as given by \eqref{an:orthog} in \eqref{an:primrel} , one obtains
	\begin{equation}
		\label{an:zalpexp}
		Z_{\alpha}^{(g)}(\beta_L,\beta_R)=\frac{d_{\alpha}^{(g)}}{|C_G(g)|}\sum_{k\in C_G(g)}\chi_{\alpha}^{(g)*}(k)Z_{g,k}(\bl,\br)
	\end{equation}
	
	The explicit derivation of the vacuum and non-vacuum contribution to the partition functions in its functional form are obtained in Appendix \ref{app:partitionanomalous}. It is obtained as follows
	\begin{multline}\label{an:Zfunctional}
		Z_{g,k}(\beta_L,\beta_R)
		=\frac{e^{A(\beta_L+\beta_R)}}{\eta(\beta_L)\eta(\beta_R)}
		\Biggl[\delta_{g,e}(1-e^{-\beta_L})(1-e^{-\beta_R})\\
		{}+\sum_\gamma\frac{\chi_\gamma^{(g)}(k)}{d_\gamma^{(g)}}
		\int_{t_\gamma^{(g)}}^\infty dh
		\int_{t_\gamma^{(g)}}^\infty d\bar h\,
		\rho_\gamma^{(g)}(h,\bar h)e^{-\beta_Lh-\beta_R\bar h}
		\Biggr].
	\end{multline}
	\begin{multline}\label{an:Zresolved}
		Z_\alpha^{(g)}(\beta_L,\beta_R)
		=\frac{e^{A(\beta_L+\beta_R)}}{\eta(\beta_L)\eta(\beta_R)}
		\Biggl[\delta_{g,e}\delta_{\alpha,\alpha_0}\,
		(1-e^{-\beta_L})(1-e^{-\beta_R})\\
		{}+\int_{t_\alpha^{(g)}}^\infty dh
		\int_{t_\alpha^{(g)}}^\infty d\bar h\,
		\rho_\alpha^{(g)}(h,\bar h)e^{-\beta_Lh-\beta_R\bar h}
		\Biggr],
	\end{multline}
	where $\rho_{\alpha}^{(g)}$ is defined in \eqref{an:density} and $\alpha_0$ in the above equation denotes the trivial representation in the untwisted
	sector. Here, $2t_{\alpha}^{(g)}$ is the twist gap of the symmetry resolved sector $(\alpha,g)$ satisfying 
	\begin{equation}
		\label{tg:tgbound}
		0<t_{\alpha}^{(g)}\leqslant A
	\end{equation}
	where the upper bound is proved in Appendix \ref{talpgbound}. The vacuum term contains the $(0,0)$ primary and its descendants in the Virasoro family. Under S-modular transformation, the partition function transforms as follows
	\begin{equation}\label{an:S}
		Z_{g,k}(\beta_L,\beta_R)
		=\epsilon_S^\omega(g,k)\,
		Z_{k,g^{-1}}\!\left(\frac{4\pi^2}{\beta_L},
		\frac{4\pi^2}{\beta_R}\right),
		\qquad |\epsilon_S^\omega(g,k)|=1.
	\end{equation}
	We normalize
	\begin{equation}
		\label{an:phnorm}
		\epsilon_S^\omega(g,e)=1
	\end{equation}
	The phase is determined by the three-cocycle and the junction convention. The reduced  partition functions are defined as 
	\begin{align}
		\label{an:zgkred}
		\hat Z_{g,k}(x,y)&:=\eta(x)\eta(y)Z_{g,k}(x,y)\qquad \hat Z_{\alpha}^{(g)}(x,y):=\frac{d_{\alpha}^{(g)}}{|C_G(g)|}\sum_{k\in C_G(g)}\chi_{\alpha}^{(g)*}(k)\hat Z_{g,k}(x,y) \\
		\label{an:zgkredd}
		\widetilde Z_{g,k}(x,y)&:=\eta(x)\eta(y)e^{-A(x+y)}Z_{g,k}(x,y)\qquad \widetilde Z_{\alpha}^{(g)}(x,y):=\frac{d_{\alpha}^{(g)}}{|C_G(g)|}\sum_{k\in C_G(g)}\chi_{\alpha}^{(g)*}(k)\widetilde Z_{g,k}(x,y)
	\end{align}
	where $\eta(x)$ is the Dedekind eta functions defined in \eqref{dedef}. Eqn.\eqref{an:zgkred} and \eqref{dedtrans} translate \eqref{an:S} in terms of reduced partition functions as
	\begin{equation}\label{an:Sred}
		\hat Z_{g,k}(\beta_L,\beta_R)
		=\frac{2\pi \epsilon_S^\omega(g,k)}{\sqrt{\bl\br}}\,
		\hat Z_{k,g^{-1}}\!\left(\frac{4\pi^2}{\beta_L},
		\frac{4\pi^2}{\beta_R}\right),
		\qquad |\epsilon_S^\omega(g,k)|=1.
	\end{equation}
	Now, let us briefly discuss the large spin analysis for the anomalous case that is in analogy with the large spin analysis for the non-anomalous case as discussed in section \ref{lspin}--\ref{cons}.
	\subsubsection{Large Spin Analysis for Anomalous Symmetries} 
	Define $F_\alpha^{(g)}(\bl,J)$ from $\rho_{J,\alpha}^{(g)}(J+2h)$ as in \eqref{Fdef}
	\begin{equation}
		\label{an:Fdef}
		F_{\alpha}^{(g)}\left(\beta_{L}, J\right):=2 \int_{t_{\alpha}^{(g)}}^{\infty} d h\, \rho_{J, \alpha}^{(g)}(J+2 h) e^{-\beta_{L}(h-A)}
	\end{equation}
	With $\hat Z=\eta(\beta_L)\eta(\beta_R)Z$ and $\rho_{J,\alpha}^{(g)}(J+2h)$ is the fixed spin$-J$ spectral density in the projective symmetry sector $(\alpha,(g))$ that is related to $\rho_{\alpha}^{(g)}(h,\bar h)$ in \eqref{an:Zresolved} in the following way
	\begin{equation}
		\label{an:rhojalpdef}
		\rho_{\alpha}^{(g)}(h,\bar{h})=2\sum_J \rho_{J,\alpha}^{(g)}(h+\bar{h})\delta(J-\bar{h}+h)
	\end{equation}
	As commented above eqn. \eqref{keyresin}, in this resolved sector,$J,J'\in j_{[g],\alpha}+\mathbb{Z}$. Thus $J-J'\in\mathbb{Z}$ and $\int_{-\pi}^{\pi}\frac{dt}{2\pi}e^{it(J-J')}=\delta_{JJ'}$. Applying this projection at sufficiently large $J$ gives
	
		\begin{multline}\label{an:Fdual}
		F_\alpha^{(g)}(\beta_L,J)
		=\frac{d_\alpha^{(g)}}{|C_G(g)|}
		\int_{C_{z}}\frac{dz}{2\pi i}\,
		e^{zJ}\sqrt{\frac{4\pi^2}{z(\beta_L-z)}}\\
		{}\times\sum_{k\in C_G(g)}
		\chi_\alpha^{(g)}(k)^*\epsilon_S^\omega(g,k)
		\hat Z_{k,g^{-1}}\!\left(\frac{4\pi^2}{\beta_L-z},
		\frac{4\pi^2}{z}\right).
	\end{multline}
	Now we decompose $F_{\alpha}^{(g)}(\bl,J)$ in the above equation as per the vacuum and non-vacuum contribution to $\hat Z_{k,g^{-1}}$. In the vacuum sector, only $k=e$ contributes. Hence, using \eqref{an:Zfunctional} \eqref{an:phnorm} and
	$\chi_\alpha^{(g)}(e)=d_\alpha^{(g)}$, the vacuum contribution becomes 
	\begin{multline}\label{an:Fvac}
		F_{\alpha,{\rm vac}}^{(g)}(\beta_L,J)
		=\frac{(d_\alpha^{(g)})^2}{|C_G(g)|}
		\int_{C_{z}}\frac{dz}{2\pi i}\,
		e^{zJ}\sqrt{\frac{4\pi^2}{z(\beta_L-z)}}\,
		e^{\frac{4\pi^2A}{\beta_L-z}+\frac{4\pi^2A}{z}}\\
		{}\times\left(1-e^{-\frac{4\pi^2}{\beta_L-z}}\right)
		\left(1-e^{-\frac{4\pi^2}{z}}\right).
	\end{multline}
	On the other hand, the non-vacuum part is
	\begin{equation}
		F_{\alpha,{\rm nonvac}}^{(g)}(\bl,J)=\sum_{i=1}^2 F_{\alpha,{(g)},{\rm nonvac}}^{(i)}(\bl,J)
	\end{equation}
	where $F_{\alpha,{(g)},{\rm nonvac}}^{(1)}(\bl,J)$ and $F_{\alpha,{(g)},{\rm nonvac}}^{(2)}(\bl,J)$ are given by 
	\begin{multline}
		\label{an:Fnv1}
		F_{\alpha,{(g)},{\rm nonvac}}^{(1)}(\beta_L,J)
		=\frac{d_\alpha^{(g)}}{|C_G(g)|}
		\int_{C_{z}}\frac{dz}{2\pi i}\,
		e^{zJ}\sqrt{\frac{4\pi^2}{z(\beta_L-z)}}\sum_{k\in C_G(g)}\chi_\alpha^{*(g)}(k)
		\epsilon_S^\omega(g,k)
		\sum_\gamma\frac{\chi_\gamma^{(k)}(g^{-1})}{d_\gamma^{(k)}}\\
		{}\times\int_{t_\gamma^{(k)}}^\infty dh
		\int_{[t_\gamma^{(k)},A)} d\bar h\,
		\rho_\gamma^{(k)}(h,\bar h)
		e^{-\frac{4\pi^2}{\beta_L-z}(h-A)
			-\frac{4\pi^2}{z}(\bar h-A)}
	\end{multline}
	\begin{multline}
		\label{an:Fnv2}
		F_{\alpha,{(g)},{\rm nonvac}}^{(2)}(\beta_L,J)
		=\frac{d_\alpha^{(g)}}{|C_G(g)|}
		\int_{C_{z}}\frac{dz}{2\pi i}\,
		e^{zJ}\sqrt{\frac{4\pi^2}{z(\beta_L-z)}}\sum_{k\in C_G(g)}\chi_\alpha^{*(g)}(k)
		\epsilon_S^\omega(g,k)
		\sum_\gamma\frac{\chi_\gamma^{(k)}(g^{-1})}{d_\gamma^{(k)}}\\
		{}\times\int_{t_\gamma^{(k)}}^\infty dh
		\int_{A}^\infty d\bar h\,
		\rho_\gamma^{(k)}(h,\bar h)
		e^{-\frac{4\pi^2}{\beta_L-z}(h-A)
			-\frac{4\pi^2}{z}(\bar h-A)}
	\end{multline}
	Now,  taking absolute value and  inserting $\beta_L=\beta+is$ and $z=\tilde\alpha+it$, with $0<\tilde\alpha<\beta$ and $-\pi\leqslant t\leqslant\pi$ and using the character bound in \eqref{an:chrbounds}, we get
	\begin{multline}\label{an:majorant}
		|F_{\alpha,{(g)},{\rm nonvac}}^{(1)}(\beta+is,J)|
		\leqslant \frac{(d_\alpha^{(g)})^2}{|C_G(g)|}
		\frac{2\pi e^{\tilde\alpha J}}
		{\sqrt{\tilde\alpha(\beta-\tilde\alpha)}}
		\int_{-\pi}^{\pi}\frac{dt}{2\pi}\\
		{}\times\sum_{k\in C_G(g)}\sum_\gamma\int_{t_\gamma^{(k)}}^\infty dh
		\int_{[t_\gamma^{(k)},A)} d\bar h\,
		\rho_\gamma^{(k)}(h,\bar h)
		e^{-\frac{4\pi^2(\beta-\tilde\alpha)}
			{(\beta-\tilde\alpha)^2+(s-t)^2}(h-A)
			-\frac{4\pi^2\tilde\alpha}
			{\tilde\alpha^2+t^2}(\bar h-A)}.
	\end{multline}
	\begin{multline}\label{an:majorant2}
		|F_{\alpha,{(g)},{\rm nonvac}}^{(2)}(\beta+is,J)|
		\leqslant \frac{(d_\alpha^{(g)})^2}{|C_G(g)|}
		\frac{2\pi e^{\tilde\alpha J}}
		{\sqrt{\tilde\alpha(\beta-\tilde\alpha)}}
		\int_{-\pi}^{\pi}\frac{dt}{2\pi}\\
		{}\times\sum_{k\in C_G(g)}\sum_\gamma\int_{t_\gamma^{(k)}}^\infty dh
		\int_{A}^\infty d\bar h\,
		\rho_\gamma^{(k)}(h,\bar h)
		e^{-\frac{4\pi^2(\beta-\tilde\alpha)}
			{(\beta-\tilde\alpha)^2+(s-t)^2}(h-A)
			-\frac{4\pi^2\tilde\alpha}
			{\tilde\alpha^2+t^2}(\bar h-A)}.
	\end{multline}
	Now in the above we can see that all the anomaly phases are gone. The remaining densities are positive. Now, in a similar way as we proceeded in the case of non-anomalous symmetry, we decompose the above sum in \eqref{an:majorant} into two parts depending on the domain $\bar{h}\in[t_{\gamma}^{(k)},A)$ and $\bar{h}\in[A,\infty)$. Now, Since $h\geqslant0$, similar to \eqref{h1}, we obtain
	\begin{equation}\label{ext:lowleft}
		\sup_{t\in[-\pi,\pi]}e^{-\frac{4\pi^2(\beta-\tilde\alpha)}
			{(\beta-\tilde\alpha)^2+(s-t)^2}(h-A)}
		\leqslant
		e^{-\frac{4\pi^2(\beta-\tilde\alpha)(h-A)}
			{(\beta-\tilde\alpha)^2+(|s|+\pi)^2}} e^{\frac{4\pi^2A}{\beta-\tilde\alpha}
			-\frac{4\pi^2A(\beta-\tilde\alpha)}
			{(\beta-\tilde\alpha)^2+(|s|+\pi)^2}}
	\end{equation}
	For $t_\gamma^{(k)}\leqslant\bar h<A$ and
	$\tilde\alpha\leqslant2\pi$, as obtained in \eqref{hbar1}
	\begin{equation}\label{ext:low}
		e^{-\frac{4\pi^2\tilde\alpha}{\tilde\alpha^2+t^2}(\bar h-A)}
		\leqslant e^{\frac{4\pi^2}{\tilde\alpha}(A-\bar h)}
		\leqslant e^{-2\pi(\bar h-A)}
		e^{(\frac{4\pi^2}{\tilde\alpha}-2\pi)
			(A-t_\gamma^{(k)})}.
	\end{equation}
	For $\bar h\geqslant A$, instead, asper \eqref{hbrmod}
	\begin{equation}\label{ext:high}
		\sup_{t\in[-\pi,\pi]} e^{-\frac{4\pi^2\tilde\alpha}{\tilde\alpha^2+t^2}(\bar{h}-A)}
		\leqslant e^{-\frac{4\pi^2\tilde\alpha}{\tilde\alpha^2+\pi^2}(\bar h-A)}.
	\end{equation}
	After adding the non-negative vacuum term in a similar way as we derived \eqref{fal1zl} and \eqref{znv2b}, the remaining thermal traces are bounded by, respectively,
	\begin{multline}\label{ext:majorant3}
		|F_{\alpha,{(g)},{\rm nonvac}}^{(1)}(\beta+is,J)|
		\leqslant \frac{(d_\alpha^{(g)})^2}{|C_G(g)|}
		\frac{2\pi e^{\tilde\alpha J}}
		{\sqrt{\tilde\alpha(\beta-\tilde\alpha)}} e^{\frac{4\pi^2 A}{\beta-\tilde\alpha}-\frac{4\pi^2(\beta-\tilde\alpha)A}{(\beta-\tilde\alpha)^2+(|s|+\pi)^2}}\\
		\times e^{-\left(\frac{4\pi^2}{\tilde\alpha}-2\pi \right)(\min_{\{\gamma,k\in C_G(g)\}} (t_{\gamma}^{(k)})-A)}
		\sum_{k\in C_G(g)}\hat Z_{k,e}\!\left(
		\frac{4\pi^2(\beta-\tilde\alpha)}
		{(\beta-\tilde\alpha)^2+(|s|+\pi)^2},2\pi\right)
	\end{multline}
	On the other hand, for $\bar h\geqslant A$ use 
	\eqref{ext:high}. Then one obtains
	\begin{multline}\label{ext:majorant4}
		|F_{\alpha,{(g)},{\rm nonvac}}^{(2)}(\beta+is,J)|
		\leqslant \frac{(d_\alpha^{(g)})^2}{|C_G(g)|}
		\frac{2\pi e^{\tilde\alpha J}}
		{\sqrt{\tilde\alpha(\beta-\tilde\alpha)}} e^{\frac{4\pi^2 A}{\beta-\tilde\alpha}-\frac{4\pi^2(\beta-\tilde\alpha)A}{(\beta-\tilde\alpha)^2+(|s|+\pi)^2}}\\
		\times \sum_{k\in C_G(g)}\hat Z_{k,e}\!\left(
		\frac{4\pi^2(\beta-\tilde\alpha)}
		{(\beta-\tilde\alpha)^2+(|s|+\pi)^2},
		\frac{4\pi^2\tilde\alpha}{\tilde\alpha^2+\pi^2}\right)
	\end{multline}
	For the low-$\bar h$ piece the preceding exponential factor can be bounded uniformly in $\gamma$ by replacing $t_\gamma^{(k)}$ by $\min_{\{\gamma,k\in C_G(g)\}} t_\gamma^{(k)}$ before summing. For real $x,y>0$, modular covariance and the trace norm inequality defined in \eqref{nc:traceineq} with the unity operator-norm of the unitary operator $U_e(k^{-1})$, that is $\|U_e(k^{-1})\|_{\rm op}=1$ gives
	\begin{equation}
		\label{an:thermalbound}
		0\leqslant\hat Z_{k,e}(x,y)
		\leqslant\frac{2\pi}{\sqrt{xy}}\,
		\hat Z_{e,e}\!\left(\frac{4\pi^2}{x},\frac{4\pi^2}{y}\right)
	\end{equation}
	Implementing the above equation in \eqref{ext:majorant3} and \eqref{ext:majorant4} yields
	\begin{multline}\label{ext:majorant5}
		|F_{\alpha,{(g)},{\rm nonvac}}^{(1)}(\beta+is,J)|
		\leqslant \frac{(d_\alpha^{(g)})^2}{|C_G(g)|}
		\sqrt{\frac{2\pi((\beta-\tilde\alpha)^2+(|s|+\pi)^2)}{{\tilde\alpha}(\beta-\tilde\alpha)^2}} e^{\tilde\alpha J+\frac{4\pi^2 A}{\beta-\tilde\alpha}-\frac{4\pi^2(\beta-\tilde\alpha)A}{(\beta-\tilde\alpha)^2+(|s|+\pi)^2}}\\
		\times e^{-\left(\frac{4\pi^2}{\tilde\alpha}-2\pi \right)(\min_{\{\gamma,k\in C_G(g)\}} (t_{\gamma}^{(k)})-A)}
		\sum_{k\in C_G(g)}\hat Z_{e,e}\!\left(
		\frac{(\beta-\tilde\alpha)^2+(|s|+\pi)^2}
		{(\beta-\tilde\alpha)},2\pi\right)
	\end{multline}
	\begin{multline}\label{ext:majorant6}
		|F_{\alpha,{(g)},{\rm nonvac}}^{(2)}(\beta+is,J)|
		\leqslant \frac{(d_\alpha^{(g)})^2}{|C_G(g)|}  \sqrt{\frac{(\tilde\alpha^2+\pi^2)((\beta-\tilde\alpha)^2+(|s|+\pi)^2)}{\tilde\alpha^2(\beta-\tilde\alpha)^2}}\\
		\times e^{\tilde\alpha J+\frac{4\pi^2 A}{\beta-\tilde\alpha}-\frac{4\pi^2(\beta-\tilde\alpha)A}{(\beta-\tilde\alpha)^2+(|s|+\pi)^2}}
		\sum_{k\in C_G(g)}\hat Z_{e,e}\!\left(
		\frac{(\beta-\tilde\alpha)^2+(|s|+\pi)^2}
		{(\beta-\tilde\alpha)},
		\frac{\tilde\alpha^2+\pi^2}{\tilde\alpha}\right)
	\end{multline}
	The spectral integrals in the equations \eqref{ext:majorant5} and \eqref{ext:majorant6} above are now completely positive. So, the remaining manipulations are performed in a similar way as we obtained in Proposition \ref{fnvacb}.  Apply \eqref{zupbound} and \eqref{zl2bound} in \eqref{ext:majorant5} and \eqref{ext:majorant6}, keeping $\beta-\tilde\alpha\geqslant3\beta/4$ and using \eqref{sineq}. So, in this anomalous group case, the final upper bound of $|F_{\alpha,(g),{\rm nonvac}}(\bl,J)|$ takes the following form
	\begin{equation}
		\label{an:fnvb}
		|F_{\alpha,(g),{\rm nonvac}}(\beta+is,J)|\leqslant \tilde{C}_{\alpha,{(g)}}(\beta)\sqrt{J}\sqrt{\beta^2+(|s|+\pi)^2}e^{4\pi\sqrt{AJ}(1-\xi_{g})}e^{\frac{2A}{\beta}|s|^2}
	\end{equation}
	where $\beta>0$ and $s\in \mathbb{R}$. The quantity $\xi_g$ is defined as 
	\begin{equation}
		\label{an:taudef}
		\xi_g:=\min\left(\frac{3}{8},\frac{\min_{\{\gamma,k\in C_G(g)\}} (t_\gamma^{(k)})}{2A}\right)
	\end{equation}
	where $t_{\alpha}^{(g)}$ is defined in \eqref{tg:tgbound}.
	The vacuum integral given by \eqref{an:Fvac}  has exactly the form \eqref{fvac3}, with
	\begin{equation}\label{an:replacement}
		\frac{d_\alpha^2}{|G|}
		\quad\longrightarrow\quad
		\frac{(d_\alpha^{(g)})^2}{|C_G(g)|}.
	\end{equation}
	In particular, writing out the analogue of \eqref{rhoch} gives
	\begin{equation}\label{an:limitingdensity}
		\rho_{c,\alpha}^{(g)}(h)=
		\begin{cases}
			\begin{aligned}
				&\frac{(d_\alpha^{(g)})^2}{|C_G(g)|}\sqrt{\frac{2}{h-A}}\,
				\Bigl[\cosh\!\left(4\pi\sqrt{A(h-A)}\right)\\
				&\hspace{25mm}
				{}-\cosh\!\left(4\pi\sqrt{(A-1)(h-A)}\right)\Bigr]
			\end{aligned}
			& h>A,\\[2pt]
			0,&h\leqslant A.
		\end{cases}
	\end{equation}
	
	The subsequent smearing argument in section \ref{smr}, which includes the non-vacuum error estimates in Proposition \ref{errorvac} and uniform vacuum convergence in Proposition \ref{rhojvacc} follow in the same way with the aforementioned modification of the prefactor given by \eqref{an:replacement}. The minimum gap in those estimates is now $\min_{\{\gamma,k\in C_G(g)\}}
	(t_\gamma^{(k)})$ instead of $\min_g(\mathcal{T}(g))$ in \eqref{taudef}.
	
	\subsubsection{Consequences}
	
	As a consequence, we obtain an analogous conclusion to what we obtained in Corollary \ref{cor:statenumber} and \ref{corolsp}. We define the number of spin$-J$ Virasoro primaries within any window of twist satisfying $h\in [h_{\ast}-\delta J^{-\gamma},h_{\ast}+\delta J^{-\gamma}]$ in each projective irrep. resolved state-counting sector $(\alpha,(g))$ by
	\begin{equation}
		\label{an:number}
		\mathcal{N}_{\alpha,(g)}(h_*,\delta,\gamma,J)=2\int dh\, \theta_{[h_*-\delta J^{-\gamma},h_*+\delta J^{-\gamma}]}(h)\rho_{J,\alpha}^{(g)}(J+2h)
	\end{equation}
	where $\rho_{J,\alpha}^{(g)}(J+2h)$ is defined in \eqref{an:rhojalpdef} analogous to \eqref{rhojalpdef}. In \eqref{an:number}, $\theta_{[a,b]}(h)$ is indicator function defined in \eqref{indicdef}. Then in analogous to \eqref{corolnumst}, in case of anomalous symmetries, at the large spin limit, $\mathcal{N}_{\alpha,(g)}(h_*,\delta,\gamma,J)$ is estimated to be
	\begin{equation}
		\label{an:corolnumstni}
		\lim_{\substack{J\to+\infty\\J\in j_{[g],\alpha}+\mathbb{Z}}}
		\left[\sqrt{2J}e^{-4\pi\sqrt{AJ}} J^{\gamma}\mathcal{N}_{\alpha,(g)}(h_*,\delta,\gamma,J)\right]=
		\begin{cases}
			\int_{h_{\ast}-\delta}^{h_{\ast}+\delta} dh\, \rho_{c,\alpha}^{(g)}(h), & \gamma=0\\
			2\delta \rho_{c,\alpha}^{(g)}(h_{\ast}), & \gamma \in (0,1/4)	
		\end{cases}
	\end{equation}
	where $\rho_{c,\alpha}^{(g)}(h)$ is defined in \eqref{an:limitingdensity}. Analogously to Corollary \ref{corolsp}, in this anomalous symmetry case, if we define $\ell_{J,\alpha}^{(g)}(h_1,h_2)$ be the maximum spacing between adjacent spin$-J$ states with $h\in(h_1,h_2)$ with $A<h_1<h_2<\infty$ in the projective symmetry sector $(\alpha,(g))$, then we conclude 
	\begin{equation}
		\lim_{\substack{J\to+\infty\\J\in j_{[g],\alpha}+\mathbb{Z}}} J^{1/4-\epsilon}\,\ell_{J,\alpha}^{(g)}(h_1,h_2)=0, \quad \forall \epsilon>0
	\end{equation}
	Setting the anomaly $\omega=1$ and $g=e$ in the above analysis recovers the original analysis in case of invertible non-anomalous symmetry, as we earlier discussed.
	\subsection{Non-Invertible Discrete Symmetries}\label{sec:noninvertible}
	Let $\mathcal C$ be a unitary fusion category containing finitely many topological defect lines. Its simple objects are $a,b,c,\ldots$, and corresponding quantum dimensions are $d_a,d_b,d_c,\dots$. The fusion between the simple objects is given by
	\begin{equation}
		a\otimes b\simeq\bigoplus_c N_{ab}^{c}\,c
	\end{equation}
	and since these simple lines are not necessarily invertible, fusion between a simple object a and its dual $a^{\vee}$ gives
	\begin{equation}
		a\otimes a^{\vee}\simeq 1+\bigoplus_{d\neq 1} N_{aa^\vee}^{d}\,d
	\end{equation}
	On the other hand, the dimension of the fusion category 
	\begin{equation}\label{ni:dimensions}
		\mathrm{Dim}(\mathcal C)=\sum_a d_a^2
	\end{equation}
	The tube algebra ${\rm Tube}(\mathcal{C})$ and its fixed-defect corner $A_a$ are defined as follows
	\begin{equation}\label{ni:tube}
		\mathrm{Tube}(\mathcal C)=\bigoplus_{a,b,c}
		\mathrm{Hom}(c\otimes a,b\otimes c),
		\qquad A_a=e_a\mathrm{Tube}(\mathcal C)e_a.
	\end{equation}
	A tube operation in $\mathrm{Hom}(c\otimes a,b\otimes c)$ maps $\mathcal H_a$ to $\mathcal H_b$ due to insertion of simple object $c$. The quantity $e_a$ in the above equation is the identity operator in the defect sector$-a$ which also acts as a projection operator onto the defect sector$-a$. An operator in $A_a$ acting on a state in the defect sector$-a$ maps to another state in the same defect sector. Now if we think of tracing over a specific defect in a partition function with an insertion, the insertion operator should map states in the same Hilbert space. So the operator insertion inside a trace over a given defect sector in a partition function involves an operator from a given corner algebra. Let $\{T_{a,I}\}$ be a basis of $A_a$, where the index $I$ labels both the symmetry line and junction labels. We discuss this in detail in the next paragraph.\\[-3pt]
	
	A generic tube algebra operator in ${\rm Tube}(\mathcal{C})$ can be represented as
	\begin{equation}\label{ni:lassomap}
		\mathcal L_{c,x}^{a\to b}:\mathcal H_a\longrightarrow\mathcal H_b,
		\qquad x\in\mathrm{Hom}(c\otimes a,b\otimes c).
	\end{equation}
	which is sometimes called a Lasso operator. Here $c$ labels the insertion, $x$ specifies the junction
	that changes incoming defect $a$ into the outgoing defect $b$. A single lasso operator that maps the defect sector $\mathcal{H}_b$ to $\mathcal{H}_a$ with $b\neq a$ does not define an endomorphism of $\mathcal H_a$ and hence cannot by itself be the insertion in the trace restricted to a particular defect sector in the partition function, see \eqref{ni:Ztrace}. However, several lassos
	can return to the initial sector:
	\begin{equation}\label{ni:closedlasso}
		\mathcal L_{c_r,x_r}^{a_{r-1}\to a}\cdots
		\mathcal L_{c_1,x_1}^{a\to a_1}
		\in A_a.
	\end{equation}
	The linear span of the tube operations with incoming and outgoing defect both equal to $a$ is the corner algebra $A_a$. Thus it is a subalgebra of the tube algebra; the individual operations are not required to be invertible.
	For the partition functions it is convenient to choose the graphical basis with one encircling simple line $c$ and one junction basis label $x$. With this choice
	\begin{equation}
		\label{ni:graphicalbasis}
		A_a=\bigoplus_c\mathrm{Hom}(c\otimes a,a\otimes c),
		\qquad I=(c,x),\qquad
		T_{a,I}=T_{a,(c,x)}=\mathcal L_{c,x}^{a\to a}.
	\end{equation}
	In a sum over $x$, the label runs over a fixed basis of
	$\mathrm{Hom}(c\otimes a,a\otimes c)$.
	In particular,
	\begin{align}
		\sum_I&\equiv\sum_c
		\sum_{x=1}^{\dim\mathrm{Hom}(c\otimes a,a\otimes c)},
		\label{ni:graphicalsum}\\
		\sum_I1&=\sum_c\dim\mathrm{Hom}(c\otimes a,a\otimes c)
		=\dim A_a.\label{ni:graphicalcount}
	\end{align}
	The single junction in \eqref{ni:graphicalbasis} can itself be resolved
	into two trivalent junctions and an intermediate simple line $d$:
	\begin{equation}\label{ni:resolvedjunction}
		\mathrm{Hom}(c\otimes a,a\otimes c)
		\simeq\bigoplus_d
		\mathrm{Hom}(c\otimes a,d)\otimes
		\mathrm{Hom}(d,a\otimes c).
	\end{equation}
	If $x\in\mathrm{Hom}(c\otimes a,d)$ and $y\in\mathrm{Hom}(d,a\otimes c)$ are chosen junction basis vectors, then a more resolved graphical label is $I=(c,d,x,y)$. The operators may also be described by more elaborate networks with many junctions and symmetry insertions. These networks give equivalent descriptions of the same corner algebra. For convenience, we denote $I=(c,x)$.
	
	For $\mathcal C=\mathrm{Vec}_G^\omega$, set $a=g$ and label the encircling simple line by $c=h$. Since the tensor product of simple objects is group multiplication,
	\begin{equation}\label{ni:pointedjunctioncount}
		\dim\mathrm{Hom}(h\otimes g,g\otimes h)
		=\begin{cases}1,&hg=gh,\\0,&hg\neq gh.\end{cases}
	\end{equation}
	Thus $h\in C_G(g)$, and $x=1$ labels the single chosen junction basis
	vector in each nonzero space. On the physical Hilbert space,
	\begin{align}
		T_{g,(h,1)}&=U_g(h),\qquad
		\sum_I=\sum_{h\in C_G(g)},\label{ni:pointedinsertions}\\
		\dim A_g&=\sum_{h\in G}\dim\mathrm{Hom}(h\otimes g,g\otimes h)
		=|C_G(g)|.\label{ni:pointedcornerdimension}
	\end{align}
	Consequently the graphical trace $Z_{g,(h,1)}$ is exactly $Z_{g,h}$ in \eqref{an:Ztrace}. The tube irreducible representations are labelled by
	$\mu\in Z(\mathcal C)$ \cite{Lin:2022etc}. The defect Hilbert space exhibits the following decomposition 
	\begin{align}
		\mathcal H_a&=\bigoplus_{\mu:n_{\mu,a}>0}W_a^\mu\otimes V_\mu,
		&\dim W_a^\mu&=n_{\mu,a}\in \mathbb{Z}_{\geqslant 0},\label{ni:decomp}\\
		\mathsf F(\mu)&\simeq\bigoplus_a n_{\mu,a}\,a,
		&\implies d_\mu&=\sum_a n_{\mu,a}d_a.\label{ni:forget}
	\end{align}
	Here $\mathsf F$ is the forgetful functor, $W_a^\mu=e_a W^\mu$ is the finite dimensional irrep.$-\mu$ tube algebra space and $V_\mu$ is the space that contains the conformal spectrum and its multiplicities carrying tube algebra irrep.$-\mu$. In particular, $d_\mu$ is a quantum dimension. We write down the character 
	\begin{equation}\label{ni:character}
		\chi_{\mu,a}(T)=\Tr_{W_a^\mu}\pi_{\mu,a}(T),
		\qquad
		\pi_{\mu,a}(e_a)=\mathbf1_{n_{\mu,a}},
		\qquad \chi_{\mu,a}(e_a)=n_{\mu,a}
	\end{equation}
	Here, $\pi_{\mu,a}(T)$ is a representation matrix and $\mathbf1_{n_{\mu,a}}$ is a $n_{\mu,a}\times n_{\mu,a}$ identity matrix.  In the fixed corner, the decomposition of the corner algebra in terms of endomorphism algebras is as follows
	\begin{align}
		A_a\simeq\bigoplus_{\mu:n_{\mu,a}>0}\mathrm{End}(W_a^\mu)
		\label{ni:wedderburncorner}
	\end{align}
	One basis of this operator vector space is the Wedderburn basis which is given by
	\begin{equation}
		E_{\lambda\rho}^{\mu,aa}
		=|\mu,a,\lambda\rangle\langle\mu,a,\rho|
		\qquad 1\leqslant\lambda,\rho\leqslant n_{\mu,a}
		\label{ni:wedderburnunits}
	\end{equation}
	The kets in \eqref{ni:wedderburnunits} are basis vectors of the finite-dimensional space $W_a^\mu$. The two defect labels are both $a$ because we are in $A_a$. On the other hand, the full tube algebra also contains matrix units between different defect components of the same tube irreducible representation. Another choice of the basis is the graphical basis which is related to the Wedderburn basis of the particular corner algebra in the following way 
	\begin{equation}\label{ni:wedderburninsertion}
		T_{a,I}=\sum_{\lambda,\rho,\mu}U_{I}^{\lambda,\rho,\mu}
		E_{\lambda\rho}^{\mu,aa}
	\end{equation}
	where the $U_{I}^{\lambda,\rho,\mu}$ are the entries of an invertible basis transformation matrix. Both choices contain the same number of independent elements:
	\begin{equation}\label{ni:twobasiscounts}
		\sum_c\dim\mathrm{Hom}(c\otimes a, a\otimes c)
		=\dim A_a
		=\sum_{\mu:n_{\mu,a}>0} n_{\mu,a}^{\,2}
	\end{equation}
	\textbf{Character Orthogonality}
	\\[10pt]
	Now, in order to obtain the dual basis, we choose the Markov trace over the corner algebra
	\begin{equation}\label{ni:markov}
		\theta_a(X)=\sum_\mu\frac{d_\mu}{\mathrm{Dim}(\mathcal C)}
		\chi_{\mu,a}(X)
	\end{equation}
	with the normalization
	\begin{equation}
		\label{ni:mkvnormalization}
		\theta_a(e_a)=d_a
	\end{equation}
	The dual basis of $T_{a,I}$, which is $T_{a,I}^\vee$ is then defined as
	\begin{equation}
		\label{markovdual}
		\theta_a(T_{a,I}T_{a,J}^{\vee})=\delta_{IJ}
	\end{equation}
	with the particular definition of trace, the character orthogonality takes the form
	\begin{equation}\label{ni:orthog}
		\sum_I\chi_{\mu,a}(T_{a,I}^{\vee})\chi_{\nu,a}(T_{a,I})
		=\delta_{\mu\nu}\frac{\mathrm{Dim}(\mathcal C)n_{\mu,a}}{d_\mu}.
	\end{equation}
	The normalization of the character orthogonality in eqn. \eqref{ni:orthog} depends on the definition of trace, for example in this study we chose Markov trace over the corner algebra since we consider the partition function which is a trace over a particular defect sector. Appendix \ref{app:cornerorthogonality} gives the full derivation of the character orthogonality from the Markov corner trace definition. We can also have other definitions of trace, namely the regular and categorical trace over the full tube algebra
	\begin{align}
		\tau_{\rm reg}(X=\oplus X_{\mu})&=\sum_\mu \frac{N_\mu}{\dim({\rm Tube}(\mathcal{C}))}\Tr_{W^\mu}(X_\mu)	\\ \tau_{\rm cat}(X=\oplus X_{\mu})&=\sum_\mu \frac{d_\mu^2}{\mathrm{Dim}(\mathcal{C})^2 N_\mu}\Tr_{W^\mu}(X_\mu)\\
		N_\mu:=\dim W^\mu=\sum_a &n_{\mu,a}\quad {\rm ;}\quad \dim(\mathrm{Tube}(\mathcal{C}))=\sum_{\mu}N_{\mu}^2
	\end{align}
	which changes the normalization of the character orthogonality theorem due to different definition of the dual basis vectors and also includes an additional sum over the defect sectors in the left hand side of \eqref{ni:orthog} since the trace there is over the full tube algebra which includes all the defect sectors. Although the above two full tube algebra trace definitions and Markov trace definition over the corner algebra have different normalization for general fusion categories, but for pointed fusion categories they reduce to the same character orthogonality theorem.
	\\[10pt]
	\textbf{Partition Functions}
	\\[10pt]
	The tube-twining partition function $Z_{a,I}$, multiplicity space partition function $Z_{\mu}$ and $\mu-$resolved partition function in the $a-$defect sector are given by 
	\begin{align}
		Z_{a,I}(\beta_L,\beta_R)
		&=\Tr_{\mathcal H_a}\!\left[
		T_{a,I}e^{-\beta_L(L_0-c/24)-\beta_R(\bar L_0-c/24)}
		\right],\label{ni:Ztrace}\\
		\label{ni:zmutrace}
		Z_\mu(\beta_L,\beta_R)
		&=\Tr_{V_\mu}
		e^{-\beta_L(L_0-c/24)-\beta_R(\bar L_0-c/24)}\\
		Z_{a,\mu}(\beta_L,\beta_R)
		&=n_{\mu,a}Z_\mu(\beta_L,\beta_R)
		\label{ni:Zmultiplicity}
	\end{align}
	where $n_{\mu,a}$ is defined in \eqref{ni:decomp} and in \eqref{ni:Zmultiplicity}, $Z_{a,\mu}$ is the state counting partition function in the $\mu$ resolved symmetry sector whereas $Z_{\mu}$ is the multiplet counting partition function of the tube irrep.$-\mu$. Here, $n_{\mu,a}$ multiplies $Z_{\mu}$ since $n_{\mu,a}$ is the number of states in the $a$-component of one copy
	of the tube irrep-$\mu$.
	If we explicitly obtain the functional expressions for the partition functions given by \eqref{ni:Ztrace} and \eqref{ni:zmutrace}, we obtain
	\begin{equation}
		Z_{a,I}(\beta_L,\beta_R)
		=\sum_{\mu:n_{\mu,a}>0}
		\frac{\chi_{\mu,a}(T_{a,I})}{n_{\mu,a}}
		Z_{a,\mu}(\beta_L,\beta_R).\label{ni:Zdecompose}
	\end{equation}
	Now, using the character orthogonality given by \eqref{ni:orthog}, we further write
	\begin{equation}
		\label{ni:zamutrace}
		Z_{a,\mu}(\beta_L,\beta_R)=\Tr_{\mathcal H_a}\!\left[
		P_{a,\mu}e^{-\beta_L(L_0-c/24)-\beta_R(\bar L_0-c/24)}
		\right]
	\end{equation}
	\begin{equation}
		P_{a,\mu}
		=\frac{d_\mu}{\mathrm{Dim}(\mathcal C)}
		\sum_I\chi_{\mu,a}(T_{a,I}^{\vee})T_{a,I},
		\label{ni:projector}\\
	\end{equation}
	Now, let $i$ label non-vacuum primary multiplets in $V_\mu$ of weights $(h_{\mu,i},\bar{h}_{\mu,i})$. In $\mathcal H_a$ each copy supplies $n_{\mu,a}$ states. Consequently,
	\begin{equation}\label{ni:rho}
		\rho_{\mu,a}(h,\bar h)
		=n_{\mu,a}\sum_{i~{\rm nonvac}}
		\delta(h-h_{\mu,i})\delta(\bar h-\bar h_{\mu,i})
	\end{equation}
	The weights are independent of the choice of $a$ with $n_{\mu,a}>0$, as the multiplicity space is $V_{\mu}$. Appendix \ref{app:partitionnoninvertible} derives these partition functions from their trace definitions explicitly. Considering unique $(0,0)$ vacuum, we obtain that the tube-twined partition function $Z_{a,I}$ and $\mu-$ resolved partition function $Z_{a,\mu}$ in defect sector$-a$  take the forms
	\begin{multline}\label{ni:Zfunctional}
		Z_{a,I}(\beta_L,\beta_R)
		=\frac{e^{A(\beta_L+\beta_R)}}{\eta(\beta_L)\eta(\beta_R)}
		\Biggl[\delta_{a,e}\chi_{\mu_0,e}(T_{e,I})
		(1-e^{-\beta_L})(1-e^{-\beta_R})\\
		{}+\sum_{\mu:n_{\mu,a}>0}
		\frac{\chi_{\mu,a}(T_{a,I})}{n_{\mu,a}}
		\int_{t_{\mu,a}}^\infty dh\int_{t_{\mu,a}}^\infty d\bar h\,
		\rho_{\mu,a}(h,\bar h)e^{-\beta_Lh-\beta_R\bar h}
		\Biggr],
	\end{multline}
	\begin{multline}\label{ni:Zresolved}
		Z_{a,\mu}(\beta_L,\beta_R)
		=\frac{e^{A(\beta_L+\beta_R)}}{\eta(\beta_L)\eta(\beta_R)}
		\Biggl[\delta_{a,e}\delta_{\mu,\mu_0}
		(1-e^{-\beta_L})(1-e^{-\beta_R})\\
		{}+\int_{t_{\mu,a}}^\infty dh\int_{t_{\mu,a}}^\infty d\bar h\,
		\rho_{\mu,a}(h,\bar h)e^{-\beta_Lh-\beta_R\bar h}
		\Biggr].
	\end{multline}
	Here $\mu_0$ is the trivial tube irrep. of $Z(\mathcal C)$ and $n_{\mu_0,a}=\delta_{a,e}$. The vacuum character in
	\eqref{ni:Zfunctional} is evaluated only for $a=e$.
	The absence of the other twist-zero primary families of the form $(0,\bar h)$ and $(h,0)$ is
	proved in Appendix \ref{app:nochiral}. We similarly define two kinds of reduced partition functions as follows
	\begin{align}
		\label{redtube}
		\hat Z_{a,\mu}(x,y)=\eta(x)\eta(y)Z_{a,\mu}(x,y)&\qquad \hat Z_{a,I}(x,y)=\eta(x)\eta(y)Z_{a,I}(x,y)\\
		\label{reddtube}
		\widetilde Z_{a,\mu}(x,y)=\eta(x)\eta(y)e^{-A(x+y)}Z_{a,\mu}(x,y)&\qquad \widetilde Z_{a,I}(x,y)=\eta(x)\eta(y)e^{-A(x+y)}Z_{a,I}(x,y)
	\end{align}

	We write the modular covariance in the tube basis 
	\begin{equation}\label{ni:S}
		Z_{a,I}(\beta_L,\beta_R)
		=\sum_{b,J'}\zeta_{(a,I),(b,J')}
		Z_{b,J'}\!\left(\frac{4\pi^2}{\beta_L},
		\frac{4\pi^2}{\beta_R}\right).
	\end{equation}
	The index $J'$ labels the tube basis elements. The coefficients depend on the junction rotations and the chosen basis normalizations. All the sums in above eqn. are finite. For the symmetry resolved partition function, under modular transformation, we write
	\begin{equation}
		\label{ni:symmod}
		Z_\mu\!\left(\frac{4\pi^2}{\beta_L},
		\frac{4\pi^2}{\beta_R}\right)
		=\sum_\nu S_{\mu\nu}
		Z_\nu(\beta_L,\beta_R)
	\end{equation}
	where $S_{\mu\nu}$ is the modular transformation matrix. The above eqn. along with \eqref{ni:Zmultiplicity} further leads to 
	\begin{equation}
		Z_{a,\mu}(\beta_L,\beta_R)
		=n_{\mu,a}\sum_{\nu}
		\frac{1}{n_{\nu,b(\nu)}}
		[(S)^{-1}]_{\mu\nu}\,
		Z_{b(\nu),\nu}\!\left(
		\frac{4\pi^2}{\beta_L},
		\frac{4\pi^2}{\beta_R}\right),
		\label{tg:modular}
	\end{equation}
	From \eqref{ni:Zmultiplicity}, a defect sector $a$ contributes to a particular tube irrep $\mu$ only when $n_{\mu,a}>0$, otherwise $Z_{a,\mu}=0$. Thus when writing $Z_\nu$ in terms of $Z_{b,\nu}$ we have to pick a defect sector $b=b(\nu)$ with $n_{\nu,b(\nu)}>0$.
	\subsubsection{Large Spin Analysis for Non-Invertible Symmetries}
	However, for now let us move ahead and define $F_{\mu,a}(\bl,J)$ from $\rho_{J,\mu,a}(J+2h)$ as in \eqref{Fdef}.
	\begin{equation}
		F_{\mu,a}\left(\beta_{L}, J\right):=2 \int_{t_{\mu,a}}^{\infty} d h \,\rho_{J, \mu,a}(J+2 h) e^{-\beta_{L}(h-A)}
	\end{equation}
	where $\rho_{J,\mu,a}$ is the fixed spin$-J$ symmetry resolved density of states in a particular defect sector which is related to $\rho_{\mu,a}(h,\bar h)$ in \eqref{ni:Zresolved} in the following way 
	\begin{equation}
		2\sum_{J}\rho_{J,\mu,a}(J+2h)\delta(J+h-\bar h)=\rho_{\mu,a}(h,\bar h)
	\end{equation}
	which is analogous to \eqref{rhojalpdef}  and \eqref{an:rhojalpdef} for the non-anomalous and anomalous cases respectively.
	For $n_{\mu,a}>0$, following the comment above \eqref{keyresin}, in each tube sector $J,J'\in j_{\mu}+\mathbb{Z}$ with $j_{\mu}\in [0,1)$, implying $\int_{-\pi}^{\pi} \frac{dt}{2\pi}e^{it(J-J')}=\delta_{JJ'}$. Substituting this projection at sufficiently large $J$ gives
	\begin{multline}\label{ni:Fdual}
		F_{\mu,a}(\beta_L,J)
		=\frac{d_\mu}{\mathrm{Dim}(\mathcal C)}
		\int_{C_{z}}\frac{dz}{2\pi i}\,
		e^{zJ}\sqrt{\frac{4\pi^2}{z(\beta_L-z)}}\\
		{}\times\sum_{I,J',b}\chi_{\mu,a}(T_{a,I}^{\vee})
		\zeta_{(a,I),(b,J')}
		\hat Z_{b,J'}\!\left(\frac{4\pi^2}{\beta_L-z},
		\frac{4\pi^2}{z}\right).
	\end{multline}
	analogous to \eqref{an:Fdual}. Decomposing $F_{\mu,a}(\bl,J)$ in terms of the vacuum and non-vacuum contribution of $\hat Z_{b,J'}\left(\frac{4\pi^2}{\bl-z},\frac{4\pi^2}{z}\right)$ and thus, we obtain 
	\begin{multline}\label{ni:Fvacsum}
		F_{\mu,a,{\rm vac}}(\beta_L,J)
		=\frac{d_\mu}{\mathrm{Dim}(\mathcal C)}
		\sum_{I,J'}\chi_{\mu,a}(T_{a,I}^{\vee})
		\zeta_{(a,I),(e,J')}\chi_{\mu_0,e}(T_{e,J'})\\
		{}\times\int_{C_{z}}\frac{dz}{2\pi i}\,
		e^{zJ}\sqrt{\frac{4\pi^2}{z(\beta_L-z)}}\,
		e^{\frac{4\pi^2A}{\beta_L-z}+\frac{4\pi^2A}{z}}
		\left(1-e^{-\frac{4\pi^2}{\beta_L-z}}\right)
		\left(1-e^{-\frac{4\pi^2}{z}}\right).
	\end{multline}
	Let us simplify the sum in the above equation further. Substituting \eqref{ni:S} in \eqref{ni:zamutrace}, and then substituting the unique dual channel vacuum contribution of $Z_{b,L}(\dbl,\dbr)$ as given by \eqref{ni:Zfunctional}, we get
	\begin{multline}
		\label{dualvactube}
		Z_{a,\mu}(\bl,\br)\biggl|_{\rm dual~channel~vac}=\frac{e^{A\left(\dbl+\dbr\right)}}{\eta\left(\dbl\right)\eta\left(\dbr\right)}\left(1-e^{-\dbl}\right)
		\left(1-e^{-\dbr}\right)\\
		\times\left[\frac{d_{\mu}}{\mathrm{Dim}(\mathcal{C})}\sum_{I,L}\chi_{\mu,a}(T_{a,I}^{\vee})\zeta_{(a,I),(e,L)}\chi_{\mu_0,e}(T_{e,L})\right]
	\end{multline}
	In \eqref{tg:modular}, substituting the dual channel unique vacuum contribution to $Z_{b,\nu}(4\pi^2/\bl,4\pi^2/\br)$ as given by \eqref{ni:Zresolved}, and \eqref{tg:vacuumcolumn} and  further comparing with \eqref{dualvactube}, one yields
	\begin{equation}\label{ni:vacuumcoefficient}
		\sum_{I,L}\chi_{\mu,a}(T_{a,I}^{\vee})
		\zeta_{(a,I),(e,L)}\chi_{\mu_0,e}(T_{e,L})
		=n_{\mu,a}
	\end{equation}
	Substituting \eqref{ni:vacuumcoefficient} into \eqref{ni:Fvacsum} yields
	\begin{equation}
		\label{ni:Fvac}
		F_{\mu,a,{\rm vac}}(\beta_L,J)
		=\frac{n_{\mu,a}d_\mu}{\mathrm{Dim}(\mathcal C)}
		\int_{C_{z}}\frac{dz}{2\pi i}\,
		e^{zJ}\sqrt{\frac{4\pi^2}{z(\beta_L-z)}}\,
		e^{\frac{4\pi^2A}{\beta_L-z}+\frac{4\pi^2A}{z}}\left(1-e^{-\frac{4\pi^2}{\beta_L-z}}\right)
		\left(1-e^{-\frac{4\pi^2}{z}}\right)
	\end{equation}
	Observe that the vacuum part of $F_{\mu,a}$ is of the same form as obtained for the non-anomalous case in \eqref{fvac3} except for the $z$ independent overall prefactor. We can check that inserting \eqref{co:pointeddimension} and \eqref{co:pointedmultiplicities} into \eqref{ni:Fvac} reproduces the expression of $F_{\alpha,{\rm vac}}^{(g)}(\bl,J)$ obtained for the anomalous group, namely \eqref{an:Fvac}. Hence, the analysis of absolute bound and limiting behaviour in the large spin limit goes in the same way as already discussed. In this case, we similarly obtain
	\begin{equation}
		\label{ni:fvacbound}
		|F_{\mu,a, {\rm vac}}(\beta+is,J)|
		\leqslant \frac{e^{4\pi\sqrt{AJ}}}{\sqrt{2J}}
		\frac{\mathcal D_{\mu,a}(\beta)}{(1+|s|)^{3/2}}.
	\end{equation}
	where $\mathcal{D}_{\mu,a}(\beta)$ is some $s$ and  $J$ independent prefactor. On the other hand, the non-vacuum contribution is
	\begin{equation}
		\label{an:fnvsum}
		F_{\mu,a,{\rm nonvac}}(\beta_L,J)=\sum_{i=1}^2 F_{\mu,a,{\rm nonvac}}^{(i)}(\beta_L,J)
	\end{equation}
	\begin{multline}\label{ni:Fnv1}
		F_{\mu,a,{\rm nonvac}}^{(1)}(\beta_L,J)
		=\frac{d_\mu}{\mathrm{Dim}(\mathcal C)}
		\int_{C_{z}}\frac{dz}{2\pi i}\,
		e^{zJ}\sqrt{\frac{4\pi^2}{z(\beta_L-z)}}\sum_{I,b,J'}\chi_{\mu,a}(T_{a,I}^{\vee})
		\zeta_{(a,I),(b,J')}\\
		{}\times
		\sum_{\nu:n_{\nu,b}>0}
		\frac{\chi_{\nu,b}(T_{b,J'})}{n_{\nu,b}}
		\int_{t_{\nu,b}}^\infty dh
		\int_{[t_{\nu,b},A)} d\bar h\,
		\rho_{\nu,b}(h,\bar h)
		e^{-\frac{4\pi^2}{\beta_L-z}(h-A)
			-\frac{4\pi^2}{z}(\bar h-A)}.
	\end{multline}
	\begin{multline}\label{ni:Fnv2}
		F_{\mu,a,{\rm nonvac}}^{(2)}(\beta_L,J)
		=\frac{d_\mu}{\mathrm{Dim}(\mathcal C)}
		\int_{C_{z}}\frac{dz}{2\pi i}\,
		e^{zJ}\sqrt{\frac{4\pi^2}{z(\beta_L-z)}}\sum_{I,b,J'}\chi_{\mu,a}(T_{a,I}^{\vee})
		\zeta_{(a,I),(b,J')}\\
		{}\times
		\sum_{\nu:n_{\nu,b}>0}
		\frac{\chi_{\nu,b}(T_{b,J'})}{n_{\nu,b}}
		\int_{t_{\nu,b}}^\infty dh
		\int_{A}^\infty d\bar h\,
		\rho_{\nu,b}(h,\bar h)
		e^{-\frac{4\pi^2}{\beta_L-z}(h-A)
			-\frac{4\pi^2}{z}(\bar h-A)}.
	\end{multline}
	
	We now give the absolute-value estimate of $F_{\mu,a,\rm nonvac}(\bl,J)$. 
	A unitary \(2d\) CFT with a finite non-invertible symmetry corresponds to a unitary fusion category \(\mathcal C\) which provides the adjoint and a positive Markov inner product. Given that, we choose an orthogonal Markov basis $T_{a,I}$ admitting an adjoint basis $T_{a,I}^{\dagger}$ defined through \eqref{co:matrixnorm}. Comparing \eqref{ni:orthog} and \eqref{co:matrixnorm}, we write 
	\begin{equation}
		\label{an:adjbasis}
		T_{a,I}^{\vee}=T_{a,I}^{\dagger}/h_{a,I} \qquad \implies \chi_{\mu,a}(T_{a,I}^{\vee})=\chi_{\mu,a}^*(T_{a,I})/h_{a,I};\qquad h_{a,I}=\theta_a(T_{a,I}^\dagger T_{a,I})
	\end{equation}
	Hence, using the above equation in character orthogonality relation given by \eqref{ni:orthog}, we write
	\begin{equation}
		\label{ni:chrorthineq}
		|\chi_{\mu,a}(T_{a,I})|\leqslant \sqrt{\frac{\mathrm{Dim}(\mathcal{C}) n_{\mu,a} h_{a,
					I}}{d_\mu}}\\        
	\end{equation}
	On the other hand, $d_{\mu}=\sum_a n_{\mu,a}d_a$ implies
	\begin{equation}
		\label{ni:dmug1}
		d_{\mu}\geqslant n_{\mu,a}d_a
	\end{equation}
	Inserting \eqref{ni:dmug1} in \eqref{ni:chrorthineq} and substituting $d_a\geqslant 1$, we obtain
	\begin{equation}
		\label{ni:ineq1}
		|\chi_{\mu,a}(T_{a,I})|\leqslant\sqrt{\frac{\mathrm{Dim}(\mathcal{C})n_{\mu,a}h_{a,I}}{d_{\mu}}}\leqslant \sqrt{\frac{\mathrm{Dim}(\mathcal{C})h_{a,I}}{d_{a}}}\leqslant \sqrt{\mathrm{Dim}(\mathcal{C})h_{a,I}}
	\end{equation}
	Since $n_{\mu,a(\mu)}$ is a positive integer,  \eqref{ni:ineq1} further becomes
	\begin{equation}\label{ni:charbound}
		\frac{|\chi_{\mu,a}(T_{a,I})|}{n_{\mu,a}}
		\leqslant |\chi_{\mu,a}(T_{a,I})| \leqslant \sqrt{\mathrm{Dim}(\mathcal C)h_{a,I}}~,\qquad {\rm for~~}n_{\mu,a}>0
	\end{equation}
	Now, taking absolute values in \eqref{ni:Fnv1} and \eqref{ni:Fnv2} and applying \eqref{ni:charbound}  yields the following upper bounds
	\begin{multline}\label{ni:majorant1}
		|F_{\mu,a,{\rm nonvac}}^{(1)}(\beta+is,J)|
		\leqslant \frac{d_\mu}{\sqrt{\mathrm{Dim}(\mathcal C)}}
		\frac{2\pi e^{\tilde\alpha J}}
		{\sqrt{\tilde\alpha(\beta-\tilde\alpha)}}
		\int_{-\pi}^{\pi}\frac{dt}{2\pi}\sum_{I,b,J'}|\chi_{\mu,a}(T_{a,I}^{\vee})|\,
		|\zeta_{(a,I),(b,J')}|
		\sqrt{h_{b,J'}}\\
		{}\times \sum_{\nu:n_{\nu,b}>0}\int_{t_{\nu,b}}^\infty dh
		\int_{t_{\nu,b}}^A d\bar h\,
		\rho_{\nu,b}(h,\bar h)
		e^{-\frac{4\pi^2(\beta-\tilde\alpha)}
			{(\beta-\tilde\alpha)^2+(s-t)^2}(h-A)
			-\frac{4\pi^2\tilde\alpha}
			{\tilde\alpha^2+t^2}(\bar h-A)}
	\end{multline}
	\begin{multline}\label{ni:majorant2}
		|F_{\mu,a,{\rm nonvac}}^{(2)}(\beta+is,J)|
		\leqslant \frac{d_\mu}{\sqrt{\mathrm{Dim}(\mathcal C)}}
		\frac{2\pi e^{\tilde\alpha J}}
		{\sqrt{\tilde\alpha(\beta-\tilde\alpha)}}
		\int_{-\pi}^{\pi}\frac{dt}{2\pi}\sum_{I,b,J'}|\chi_{\mu,a}(T_{a,I}^{\vee})|\,
		|\zeta_{(a,I),(b,J')}|
		\sqrt{h_{b,J'}}\\
		{}\times \sum_{\nu:n_{\nu,b}>0}\int_{t_{\nu,b}}^\infty dh
		\int_{A}^\infty d\bar h\,
		\rho_{\nu,b}(h,\bar h)
		e^{-\frac{4\pi^2(\beta-\tilde\alpha)}
			{(\beta-\tilde\alpha)^2+(s-t)^2}(h-A)
			-\frac{4\pi^2\tilde\alpha}
			{\tilde\alpha^2+t^2}(\bar h-A)}
	\end{multline}
	Now, consider the following partition function $Z_{b,0_b}$ defined as
	\begin{equation}
		Z_{b,0_b}(x,y)=\Tr_{\mathcal{H}_b}\left[e_b\, e^{-x(L_0-c/24)-y(\bar L_0-c/24)}\right]\qquad \hat Z_{b,0_b}(x,y):=\eta(x)\eta(y)Z_{b,0_b}(x,y)
	\end{equation}
	where $e_b$ is the identity tube operator in the $b-$ defect sector. Now, using 
	$\chi_{\nu,b}(e_b)=n_{\nu,b}$ in \eqref{ni:Zfunctional}, we write
	\begin{multline}\label{ni:positivesum}
		\sum_{\nu}
		\int_{t_{\nu,b}}^\infty dh\int_{t_{\nu,b}}^\infty d\bar h\,
		\rho_{\nu,b}(h,\bar h)e^{-x(h-A)-y(\bar h-A)}\\
		=\hat Z_{b,0_b}(x,y)
		-\delta_{b,e}\,e^{A(x+y)}(1-e^{-x})(1-e^{-y})
		\leqslant\hat Z_{b,0_b}(x,y),\qquad x,y>0.
	\end{multline}
	For $\bar h\in[t_{\nu,b},A)$, use \eqref{ext:lowleft} and \eqref{ext:low}, with $t_\gamma^{(k)}$ replaced by $t_{\nu,b:n_{\nu,b}>0}$. After that, bounding the latter uniformly in $\nu$ and $b$ by $\min_{\nu,b:n_{\nu,b}>0}t_{\nu,b}$, we get 
	\begin{multline}\label{ni:majorant3}
		|F_{\mu,a,{\rm nonvac}}^{(1)}(\beta+is,J)|
		\leqslant \frac{d_\mu}{\sqrt{\mathrm{Dim}(\mathcal C)}}
		\frac{2\pi e^{\tilde\alpha J}}
		{\sqrt{\tilde\alpha(\beta-\tilde\alpha)}} e^{\frac{4\pi^2 A}{\beta-\tilde\alpha}-\frac{4\pi^2(\beta-\tilde\alpha)A}{(\beta-\tilde\alpha)^2+(|s|+\pi)^2}}\\
		\times e^{-\left(\frac{4\pi^2}{\tilde\alpha}-2\pi \right)(\min_{\nu,b:n_{\nu,b>0}} t_{\nu,b}-A)}
		 \sum_{I,b,J'}|\chi_{\mu,a}(T_{a,I}^{\vee})|\,
		|\zeta_{(a,I),(b,J')}|
		\sqrt{h_{b,J'}}\\
		\times\hat Z_{b,0_b}\!\left(
		\frac{4\pi^2(\beta-\tilde\alpha)}
		{(\beta-\tilde\alpha)^2+(|s|+\pi)^2},2\pi\right)
	\end{multline}
	On the other hand, for $\bar h\geqslant A$ use 
	\eqref{ext:high}. Then one obtains
	\begin{multline}\label{ni:majorant4}
		|F_{\mu,a,{\rm nonvac}}^{(2)}(\beta+is,J)|
		\leqslant \frac{d_\mu}{\sqrt{\mathrm{Dim}(\mathcal C)}}
		\frac{2\pi e^{\tilde\alpha J}}
		{\sqrt{\tilde\alpha(\beta-\tilde\alpha)}} e^{\frac{4\pi^2 A}{\beta-\tilde\alpha}-\frac{4\pi^2(\beta-\tilde\alpha)A}{(\beta-\tilde\alpha)^2+(|s|+\pi)^2}}\\
		\times \sum_{I,b,J'}|\chi_{\mu,a}(T_{a,I}^{\vee})|\,
		|\zeta_{(a,I),(b,J')}|
		\sqrt{h_{b,J'}} \hat Z_{b,0_b}\!\left(
		\frac{4\pi^2(\beta-\tilde\alpha)}
		{(\beta-\tilde\alpha)^2+(|s|+\pi)^2},
		\frac{4\pi^2\tilde\alpha}{\tilde\alpha^2+\pi^2}\right)
	\end{multline}
	Now, consider the operator $\mathcal{L}_e^{(b)}$ defined in \eqref{nc:Sidentity} and \eqref{nc:L}. We use the trace-norm inequality as defined in \eqref{nc:traceineq} to obtain a similar eqn. like \eqref{nc:comparison}. For convenience, we write it below
	\begin{equation}\label{ni:thermalbound}
		0\leqslant\hat Z_{b,0_b}(x,y)
		\leqslant\|\mathcal{L}_e^{(b)}\|_{\rm op}
		\frac{2\pi}{\sqrt{xy}}\,
		\hat Z_{e,0_e}\!\left(\frac{4\pi^2}{x},\frac{4\pi^2}{y}\right).
	\end{equation}
	where $Z_{e,0_e}(x,y)$ is defined in \eqref{nc:zidentity}. So, using above relation to \eqref{ni:majorant3} and \eqref{ni:majorant4}, we get
	\begin{multline}\label{ni:majorant5}
		|F_{\mu,a,{\rm nonvac}}^{(1)}(\beta+is,J)|
		\leqslant \frac{d_\mu}{\sqrt{\mathrm{Dim}(\mathcal C)}}
		\sqrt{\frac{2\pi((\beta-\tilde\alpha)^2+(|s|+\pi)^2)}{{\tilde\alpha}(\beta-\tilde\alpha)^2}}e^{\tilde\alpha J}
		e^{\frac{4\pi^2 A}{\beta-\tilde\alpha}-\frac{4\pi^2(\beta-\tilde\alpha)A}{(\beta-\tilde\alpha)^2+(|s|+\pi)^2}}\\
		\times e^{-\left(\frac{4\pi^2}{\tilde\alpha}-2\pi \right)(\min_{\nu,b:n_{\nu,b>0}} t_{\nu,b}-A)}\hat Z_{e,0_e}\!\left(
		\frac{(\beta-\tilde\alpha)^2+(|s|+\pi)^2}
		{(\beta-\tilde\alpha)},
		2\pi\right)
		\mathcal{W}_{\mu,a}
	\end{multline}
	\begin{multline}\label{ni:majorant6}
		|F_{\mu,a,{\rm nonvac}}^{(2)}(\beta+is,J)|
		\leqslant \frac{d_\mu}{\sqrt{\mathrm{Dim}(\mathcal C)}}
		\sqrt{\frac{(\tilde\alpha^2+\pi^2)((\beta-\tilde\alpha)^2+(|s|+\pi)^2)}{\tilde\alpha^2(\beta-\tilde\alpha)^2}}e^{\tilde\alpha J} e^{\frac{4\pi^2 A}{\beta-\tilde\alpha}-\frac{4\pi^2(\beta-\tilde\alpha)A}{(\beta-\tilde\alpha)^2+(|s|+\pi)^2}}\\
		\times\hat Z_{e,0_e}\!\left(
		\frac{(\beta-\tilde\alpha)^2+(|s|+\pi)^2}
		{(\beta-\tilde\alpha)},\frac{\tilde\alpha^2+\pi^2}{\tilde\alpha}\right) \mathcal{W}_{\mu,a}
	\end{multline}
	
	where $\mathcal{W}_{\mu,a}$ in the above equations is defined as
	\begin{equation}
		\mathcal{W}_{\mu,a}:=\sum_{I,b,J'}|\chi_{\mu,a}(T_{a,I}^{\vee})|\,
		|\zeta_{(a,I),(b,J')}|
		\sqrt{h_{b,J'}}\|\mathcal{L}_e^{(b)}\|_{\rm op}
	\end{equation}
	Now, the operator $\mathcal{L}_{e}^{(b)}$ acts non-trivially on finite dimensional tube space $W_e^\mu$. Then the operator can be represented as a finite dimensional fixed matrix. So, its operator norm is the maximum among its finitely many matrix norms, which suggests $\|\mathcal{L}_{e}^{(b)}\|_{\rm op}$ is finite. A more rigorous proof can be found in Appendix \ref{nc:normproof}. For a unitary fusion category, Markov norm $h_{a,I}$ is positive and finite, see \eqref{an:adjbasis}. Eqn. \eqref{an:adjbasis} and \eqref{ni:chrorthineq} imply $|\chi_{\mu,a}(T_{a,I}^{\vee})|$ is upper bounded. Since there are finite number of defect sectors, $b$ runs over finite values. The sums over $I,J'$ are finite by \eqref{ni:graphicalcount} and $\zeta_{a,I},(b,J')$ are finite matrix components of modular transformation. Hence, $\mathcal{W}_{\mu,a}$ is a finite quantity.
	
	From \eqref{ni:majorant5} and \eqref{ni:majorant6}, we see that the upper bound on \eqref{ni:Fnv1} and \eqref{ni:Fnv2} reduce to the similar kind of positive spectral integrals as obtained in the RHS of \eqref{falmodtr} and \eqref{znv2b} with all extra factors give fixed finite coefficients. Then apply \eqref{zupbound}, \eqref{zl2bound} and \eqref{sineq} to the exact arguments, with $\tilde\alpha\leqslant\min(\beta/4,2\pi)$. So, at sufficiently large $J$
	\begin{align}
		\label{ni:fnvbnoninv}
		|F_{\mu,a,{\rm nonvac}}(\beta+is,J)|&\leqslant \tilde{C}_{\mu,a}(\beta)\sqrt{J}\sqrt{\beta^2+(|s|+\pi)^2}e^{4\pi\sqrt{AJ}(1-\xi_{\rm NI})}e^{\frac{2A}{\beta}s^2}\\
		\label{ni:xinidef}
		\xi_{\rm NI}&:=\min\left(\frac{3}{8},\frac{\min_{\mu,a:n_{\mu,a}>0}t_{\mu,a}}{2A}\right),\qquad 0<t_{\mu,a}\leqslant A
	\end{align}
	where $\tilde{C}_{\mu,a}(\beta)$ is a finite coefficient independent of $s$ and spin $J$. The above equation has similar form as obtained in \eqref{fnvb} and \eqref{an:fnvb}. So, the proof in section \ref{smr} applies here as well, with the minimum gap $\min_{b,\nu:n_{\nu,b}>0}t_{\nu,b}$ in the non-vacuum estimates. In the vacuum part, the prefactor replacement is as follows
	\begin{equation}\label{ni:replacement}
		\frac{d_\alpha^2}{|G|}
		\quad\longrightarrow\quad
		\frac{n_{\mu,a}d_\mu}{\mathrm{Dim}(\mathcal C)}
	\end{equation}
	\subsubsection{Consequences}
	
	Now, if we define the number of spin$-J$ Virasoro primaries in the tube symmetry resolved sector-$\mu$ associated with the defect sector-$a$ by
	\begin{equation}
		\mathcal{N}_{\mu,a}(h_*,\delta,\gamma,J)=2\int dh \theta_{[h_*-\delta J^{-\gamma},h_*+\delta J^{-\gamma}]}(h)\rho_{J,\mu,a}(J+2h)
	\end{equation}
	where $\theta_{[a,b]}(h)$ is indicator function defined in \eqref{indicdef}. Then analogous to \eqref{corolnumst}, in case of non-invertible symmetries, at the large spin limit, the number of Virasoro primaries in some symmetry resolved sector $(\mu,a)$ is estimated as follows
	\begin{equation}
		\label{corolnumstni}
		\lim_{\substack{J\to+\infty\\J\in j_{\mu}+\mathbb{Z}}}\left[\sqrt{2J}e^{-4\pi\sqrt{AJ}} J^{\gamma}\mathcal{N}_{\mu,a}(h_{\ast},\delta,\gamma,J)\right]=
		\begin{cases}
			\int_{h_{\ast}-\delta}^{h_{\ast}+\delta} dh\, \rho_{c,\mu,a}(h), & \gamma=0\\
			2\delta \rho_{c,\mu,a}(h_{\ast}), & \gamma \in (0,1/4)	
		\end{cases}
	\end{equation}
	where $\rho_{c,\mu,a}(h)$ is similarly obtained to be
	\begin{equation}\label{ni:limitingdensity}
		\rho_{c,\mu,a}(h)=
		\begin{cases}
			\begin{aligned}
				&\frac{n_{\mu,a}d_\mu}{\mathrm{Dim}(\mathcal C)}
				\sqrt{\frac{2}{h-A}}\,
				\Bigl[\cosh\!\left(4\pi\sqrt{A(h-A)}\right)\\
				&\hspace{25mm}
				{}-\cosh\!\left(4\pi\sqrt{(A-1)(h-A)}\right)\Bigr]
			\end{aligned}
			& h>A,\\[2pt]
			0,&h\leqslant A.
		\end{cases}
	\end{equation}
	At the $h=A$, the quantity $\rho_{c,\mu,a}(h)$ is continuous. Furthermore, in analogue to Corollary \ref{corolsp}, in the non- invertible case, we conclude that if $\ell_{J,\mu,a}(h_1,h_2)$ be the maximum spacing between adjacent spin$-J$ states with $h\in(h_1,h_2)$ with $A<h_1<h_2<\infty$ in the tube irrep. sector $\mu$ within the defect sector$-a$, then
	\begin{equation}
		\label{ni:corolsp}
		\lim_{\substack{J\to+\infty\\J\in j_{\mu}+\mathbb{Z}}}J^{1/4-\epsilon}\,\ell_{J,\mu,a}(h_1,h_2)=0, \quad \forall \epsilon>0
	\end{equation}
	
	\subsubsection{ Specialization to Finite Group Categories}
	
	Anomalous finite-group symmetries are a special case of the general fusion-category formalism. In the general fusion-category formalism, the role played by group elements in an ordinary finite-group symmetry is played by the simple objects $a$ of a unitary fusion category $\mathcal{C}$, which label elementary topological symmetry defect lines. Unlike the defects associated with an ordinary finite-group symmetry, these simple objects need not be invertible. In the pointed case, that is for
	\begin{equation}
		\mathcal{C}=\operatorname{Vec}_G^\omega
	\end{equation}
	however, all simple objects
	are invertible, while the anomaly is encoded in the associator $\omega$. This specialises to anomalous symmetries. In this case, the corner algebra is related to the centralizer in the following way
	\begin{equation}
		A_g\simeq\mathbb C^{\omega_g}[C_G(g)].
	\end{equation}
	For $\mathcal C=\mathrm{Vec}_G^\omega$ one has $\mathrm{Dim}(\mathcal C)=|G|$, $\mu=([g],\alpha)$, $n_{\mu,g}=d_\alpha^{(g)}$ and
	$d_\mu=|[g]|d_\alpha^{(g)}$. Hence
	\begin{equation}
		\frac{n_{\mu,g}d_\mu}{\mathrm{Dim}(\mathcal C)}
		=\frac{(d_\alpha^{(g)})^2}{|C_G(g)|},
	\end{equation}
	as in \eqref{an:Fvac}. Setting $\omega=1$ and $g=e$ recovers the original invertible non-anomalous expressions.

	\section{Discussion}\label{discus}
	
	In this project, we imposed modular covariance, unitarity, vacuum normalizability, and a twist-sparseness condition to obtain a universal asymptotic Cardy-like behaviour of the large-spin-$J$ spectral density of primary operators, smeared against a compactly supported smooth test function, in each symmetry sector of a $c>1$ 2d CFT  in the presence of three different global finite discrete symmetries. As a consequence, in each symmetry-resolved sector, the maximum spacing between adjacent states vanishes in the large spin limit. The number of large-spin-J primary states within a twist interval $2h\in [2h_{\ast}-2\delta J^{-\gamma},2h_{\ast}+2\delta J^{-\gamma}]$ with $0\leqslant \gamma <1/4$ at or above twist $2A$ exhibits an asymptotic growth $J^{-\gamma}\frac{1}{\sqrt{2J}}e^{4\pi\sqrt{AJ}}$, along with an irrep-dependent pre-factor. Earlier works have established Cardy-like asymptotics for each symmetry-resolved sector, in the usual Cardy regime which corresponds to high energy spectrum lying within the narrow domain $[\Delta-\delta,\Delta+\delta]$ as $\Delta\to\infty$ keeping $\delta$ finite, in the presence of topological defect lines, see e.g. \cite{PalSun2020}\cite{HarlowOoguri2021}\cite{cao2023}. In this current paper, we investigate a different domain, large spin with fixed twist spectrum and fixed central charge. 
	
	The analysis obtains upper bound on the twist gaps of the strictly positive non-vacuum spectrum in each symmetry resolved sectors for non-anomalous, anomalous finite group and non-invertible fusion category symmetries. In all three cases, the positive twist gaps admit the same upper bound, $\frac{c-1}{12}$. Eqn. \eqref{corolnumst} \eqref{an:corolnumstni} and \eqref{corolnumstni} imply that every twist above \((c-1)/12\) is an accumulation point of the large-spin primary spectrum in each symmetry-resolved sector. So, we conclude that the twist accumulation in the presence of an additional finite discrete symmetry occurs in each single symmetry-resolved sector. We don't need to sum over all symmetry sectors.
	
	One interesting direction is to investigate the large-spin asymptotics of the spectral density in each symmetry sector in some double-scaling limit where both the spin and the central charge become large, and study its possible holographic interpretation in semiclassical three dimensional Einstein gravity regime, also see for example \cite{Banados_1992, Strominger1998, MaloneyWitten,HartmanKellerStoica, qualls2015, Kraus_2017, Collier_2018, Gliozzi_2020, Ghosh_2020, Dey:2024nje}. In the present analysis, $A$ and $c$ have been kept fixed at finite values while taking $J\to\infty$.
	
	For CFTs with a semiclassical gravity description, a large-\(c\) analysis in general requires a sparseness condition on the energy and twist spectra, existence of a unique normalizable vacuum, and error estimates that remain uniform as \(c\to\infty\). A finite global symmetry \(G\) of the boundary CFT corresponds to a discrete gauge sector in the bulk. For an anomalous symmetry, the anomaly class \([\omega]\in H^3(G,U(1))\) can be dual to a three-dimensional Dijkgraaf–Witten topological term. More generally, a fusion-category symmetry \(\mathcal C\) is dual to the three-dimensional Turaev–Viro symmetry TFT. Its bulk topological lines are labelled by simple objects \(\mu\in\mathcal Z(\mathcal C)\), which are the irreducible representations of the tube algebra.

	 A concrete future direction is studying the simultaneous large \(c\) and large \(J\) limit in a unitary 2d CFT in the presence of discrete global symmetries. We can determine whether the symmetry-resolved spectral density can be interpreted as a count of rotating BTZ microstates. For this, we also need to specify  how twist grows with $c$. Classically, the Virasoro conformal left and right handed weights can be represented by the Mass \(M\) and Angular momentum \(J\) of rotating BTZ geometry
	\begin{equation}
		h-\frac{c}{24}=\frac{Ml-J}{2}:=\varepsilon\qquad \bar h -\frac{c}{24}=\frac{Ml+J}{2}=J+\varepsilon
	\end{equation}	
	$M$ and $J$ are given in terms of the inner and outer horizons $r_-$ and $r_+$ respectively as
	\begin{equation}
		Ml=\frac{c}{12l^2}(r_+^2+r_-^2)\qquad J=\frac{c}{6l^2}(r_+ r_-) \implies \frac{r_\pm}{l}=\sqrt{\frac{6}{c}}(\sqrt{J+\varepsilon}\pm \sqrt{\varepsilon})
	\end{equation}
	where $c=3l/2G$. Keeping $J/c$ and $\varepsilon/c$ fixed and positive gives a non-extremal rotating black hole with mass $Ml$ of order $c$. At fixed positive $\varepsilon$, the limits $J\ll c$, $J\sim c$ and $J\gg c$ instead describe near-extremal black holes whose horizon radii are respectively small, finite and large in AdS units, with $Ml\sim J$ where \(c\) is sufficiently large. If $\varepsilon/c$ remains fixed and positive, $J\ll c$ gives a slowly rotating macroscopic black hole, whereas $J\gg c$ gives a large black hole with $r_-/r_+\to1$. For a classical BTZ geometry, the left and right handed inverse temperatures are 
	\begin{equation}
		\beta_L=\pi\sqrt{\frac{c}{6\varepsilon}},
		\qquad
		\beta_R=\pi\sqrt{\frac{c}{6(J+\varepsilon)}}.
	\end{equation}
	In the semiclassical domain, BTZ dominates over thermal ${\rm AdS_3}$ when
	\begin{equation}
		\beta_L\beta_R<4\pi^2
		\quad\Longleftrightarrow\quad
		\varepsilon(J+\varepsilon)>\frac{c^2}{576},
	\end{equation}
	and thermal AdS dominates for the reverse inequality \cite{HartmanKellerStoica}. Thus, at fixed positive $\varepsilon$, BTZ starts dominating the ensemble for $J$ of order $c^2$ rather than $J\gg c$.
	Establishing the thermal dominance in individual symmetry sectors can be studied further in the 2d CFT language.
	
	We can also add continuous symmetries in the 2d CFT along with other assumptions. We can start with the $U(1)$ symmetries. Their conserved currents introduce
	zero-twist states, so the present assumptions must be chosen to incorporate the enlarged symmetry algebra. Using partition functions
	with chemical potentials, one could try to find universal large-spin growth in individual charge sectors at finite $c$, and then study a simultaneous large-$c$ and large-spin limit. For suitable holographic CFTs, this could map the charge-resolved spectrum to rotating BTZ microstates in gravity coupled to Chern--Simons gauge fields, and study how the charge affects the entropy
	\cite{Benjamin_2016,PalSun2020,kraus2006,Das_2017}.

	\section{Acknowledgments}\label{ackno}

	 ID is deeply grateful to Sridip Pal for valuable discussions, guidance and contribution to the development of this work. ID is also thankful to Sandip Trivedi for his encouragement and discussions. ID acknowledges the use of ChatGPT for assistance with questions and explanations during the preparation of this work. ID acknowledges support from the Government of India, Department of Atomic Energy, under Project Identification No. RTI-4012 and from the Quantum Space-Time Endowment of the Infosys Science Foundation. Most of all, ID is grateful to the people of India for generously supporting research in Quantum Gravity.
	
	
	\appendix

	\section{Absence of Non-vacuum Twist-zero Primaries}\label{app:nochiral}
	
	In this appendix, we establish that there cannot exist any twist zero primary states of the form $(0,\bar{h})$ or $(h,0)$ in the spectrum for non-invertible symmetries and specialize it to anomalous and non-anomalous finite groups.  
	
	\subsection{Non-Invertible Symmetries}\label{noninvabs}
	The identity $e_a=T_{a,0_a}$ of the corner algebra acts as the identity in every nonzero $W_a^\mu$. Its matrix representation and corresponding character is given by 
	\begin{equation}\label{nc:identity}
		\pi_{\mu,a}(e_a)=\mathbf1_{n_{\mu,a}},
		\qquad \chi_{\mu,a}(e_a)=n_{\mu,a}.
	\end{equation}
	For real $x,y>0$, here we use the notation
	\begin{equation}\label{nc:Q}
		Q(x,y)=e^{-x(L_0-c/24)-y(\bar L_0-c/24)}.
	\end{equation}
	This is a positive trace class operator. So the identity inserted twisted-twining and symmetry resolved partition functions are positive
	\begin{align}
		Z_{a,0_a}(x,y)
		&=\Tr_{\mathcal H_a}[e_aQ(x,y)]
		=\Tr_{\mathcal H_a}Q(x,y)\geqslant0,\label{nc:positive}\\
		Z_{a,\mu}(x,y)
		&=\Tr_{\mathcal H_a}[P_{a,\mu}Q(x,y)]\geqslant0.\nonumber
	\end{align}
	where $P_{a,\mu}$ is the projection operator as already discussed in \eqref{ni:projector}
	\begin{equation}
		P_{a,\mu}
		=\frac{d_\mu}{\mathrm{Dim}(\mathcal C)}
		\sum_I\chi_{\mu,a}(T_{a,I}^{\vee})T_{a,I}.
		\label{nc:projector}
	\end{equation}
	The character orthogonality which gives rise to the above expression of the projection operator in \eqref{nc:projector} is given by
	\begin{equation}
		\sum_I\chi_{\mu,a}(T_{a,I}^{\vee})\chi_{\nu,a}(T_{a,I})
		=\delta_{\mu\nu}
		\frac{\mathrm{Dim}(\mathcal C)n_{\mu,a}}{d_\mu}
	\end{equation}
	Putting \eqref{nc:identity} in \eqref{ni:Zdecompose} yields
	\begin{equation}\label{nc:resolvedsum}
		Z_{a,0_a}(x,y)
		=\sum_{\mu}Z_{a,\mu}(x,y)
	\end{equation}
	which further implies 
	\begin{equation}
		\label{nc:zamuineq}
		0\leqslant Z_{a,\mu}(x,y)\leqslant Z_{a,0_a}(x,y)
	\end{equation}
	because of the positivity of the partition functions as mentioned in \eqref{nc:positive}.
	Now, under modular S-transformation of $Z_{a,0_a}$, the $a$ defect
	becomes an insertion acting on the untwisted Hilbert space.
	Thus the only spatial defect label on the transformed side is
	$b=e$, and \eqref{ni:S} reduces to
	\begin{equation}
		Z_{a,0_a}(x,y)
		=\sum_{J'}\zeta_{(a,0_a),(e,J')}
		Z_{e,J'}\!\left(\frac{4\pi^2}{x},\frac{4\pi^2}{y}\right)
		=\Tr_{\mathcal{H}_e}\!\left[
		\left(\sum_{J'}\zeta_{(a,0_a),(e,J')}T_{e,J'}\right)
		Q\!\left(\frac{4\pi^2}{x},\frac{4\pi^2}{y}\right)\right].
		\label{nc:Sidentity}
	\end{equation}
	In the above, the index $J'$ is analogous to index $I$ as defined in \eqref{ni:graphicalbasis}. The above equation can be thought of as the following operator insertion in the untwisted Hilbert space $\mathcal{H}_e$
	\begin{equation}\label{nc:L}
		\mathcal L_e^{(a)}
		=\sum_{J'}\zeta_{(a,0_a),(e,J')}T_{e,J'}\in A_{a=e}.
	\end{equation}
	Here the superscript $(a)$ keeps track of which defect was rotated; the subscript $e$ keeps track that the operator acts on $\mathcal{H}_e$.Now, for a positive trace-class $Q$ and bounded operator $B$, we have so called trace-norm inequality
	\begin{equation}\label{nc:traceineq}
		|\Tr(BQ)|
		\leqslant
		\|B\|_{\rm op}\Tr(Q)
	\end{equation}
	where the operator-norm $\|B\|_{\rm op}$ is defined as
	\begin{equation}
		\|B\|_{\rm op}=\sup_{\|\psi\|=1} \| B\ket{\psi}\|
	\end{equation}
	Applying \eqref{nc:traceineq} to \eqref{nc:Sidentity} and using ordinary modular invariance of the untwisted identity trace yields
	\begin{align}
		0\leqslant Z_{a,0_a}(x,y)
		&\leqslant\|\mathcal{L}_e^{(a)}\|_{\rm op}
		\,Z_{e,0_e}\!\left(\frac{4\pi^2}{x},\frac{4\pi^2}{y}\right)
		\nonumber\\
		&=\|\mathcal{L}_e^{(a)}\|_{\rm op}\,Z_{e,0_e}(x,y).
		\label{nc:comparison}
	\end{align}
	where $Z_{e,0_e}(x,y)$ is defined as
	\begin{equation}
		\label{nc:zidentity}
		Z_{e,0_e}(x,y)=\Tr_{H_e}\left[Q(x,y)\right]
	\end{equation}
	Now, let us define the following reduced partition functions
	\begin{align}
		\widetilde Z_{a,I}(x,y)
		&=e^{-A(x+y)}\eta(x)\eta(y)Z_{a,I}(x,y),
		\label{nc:reduced}\\
		\widetilde Z_{a,\mu}(x,y)
		&=e^{-A(x+y)}\eta(x)\eta(y)Z_{a,\mu}(x,y).\nonumber
	\end{align}
	Above eqn. implies $\tilde{Z}$ differs from $\hat Z$ by the factor $e^{-A(x+y)}$.
	Since the multiplicative factor for $\tilde{Z}$ in terms of $Z$ is positive for $x,y>0$, \eqref{nc:comparison} becomes
	\begin{equation}\label{nc:reducedcomparison}
		0\leqslant\widetilde Z_{a,\mu}(x,y)
		\leqslant\widetilde Z_{a,0_a}(x,y)
		\leqslant\|\mathcal{L}_e^{(a)}\|_{\rm op}
		\widetilde Z_{e,0_e}(x,y).
	\end{equation}
	Let $2T>0$ be the untwisted non-vacuum primary twist gap.
	Then, the untwisted identity inserted reduced partition function 
	\begin{equation}\label{nc:untwisted}
		\widetilde Z_{e,0_e}(x,y)
		=(1-e^{-x})(1-e^{-y})
		+\sum_{p\ {\rm nonvac}}N_p\, e^{-xh_p-y\bar h_p},
		\qquad h_p,\bar h_p\geqslant T
	\end{equation}
	where $N_p$  is the multiplicity of the
	primary with weights $(h_{p},\bar h_p)$. At fixed $x>0$, choose $y_0>0$ and take $y\geqslant y_0$.
	The non-vacuum sum then satisfies
	\begin{align}
		0\leqslant\sum_{p\ {\rm nonvac}}N_p e^{-xh_p-y\bar h_p}
		&=\sum_{p\ {\rm nonvac}}N_pe^{-xh_p-y_0\bar h_p}
		e^{-(y-y_0)\bar h_p}\nonumber\\
		&\leqslant e^{-(y-y_0)T}
		\sum_{p\ {\rm nonvac}}N_pe^{-xh_p-y_0\bar h_p}
		\longrightarrow0\qquad(y\longrightarrow\infty).
		\label{nc:limitbound}
	\end{align}
	In the last inequality of the above eqn. the whole term converges to zero as $y\to\infty$ since the sum with fixed positive $(x,y_0)$ is finite. Consequently, taking $y\to\infty$ in \eqref{nc:untwisted} and using \eqref{nc:limitbound} leads to 
	\begin{equation}\label{nc:limit}
		\lim_{y\to\infty}\widetilde Z_{e,0_e}(x,y)=1-e^{-x}
		\qquad\hbox{for every fixed }x>0.
	\end{equation}
	Suppose that a primary $(h_*,0)$ occurs in the $(\mu,a)$ sector with state multiplicity $m_{\mu,a}\geqslant1$. At $c>1$, the left non-vacuum character and the right vacuum
	character give its contribution to $\widetilde Z_{a,\mu}$ as
	\begin{equation}\label{nc:chiralcharacter}
		m_{\mu,a}\,
		e^{-x h_*}
		(1-e^{-y})
	\end{equation}
	Therefore, from \eqref{nc:chiralcharacter} \eqref{nc:zamuineq} \eqref{nc:untwisted} and \eqref{nc:reducedcomparison}, we get
	\begin{equation}\label{nc:chiralcontribution}
		m_{\mu,a}e^{-xh_*}(1-e^{-y})
		\leqslant\widetilde Z_{a,\mu}(x,y)
		\leqslant\widetilde Z_{a,0_a}(x,y)
		\leqslant\|\mathcal{L}_e^{(a)}\|_{\rm op} \widetilde{Z}_{e,0_e}(x,y)
	\end{equation}
	First let $y\to\infty$ while keeping $x>0$ fixed. Then using \eqref{nc:limit} leads to
	\begin{equation}\label{nc:contradiction}
		m_{\mu,a}e^{-xh_*}
		\leqslant\|\mathcal{L}_e^{(a)}\|_{\rm op}(1-e^{-x})
		\qquad\hbox{for every }x>0.
	\end{equation}
	The assumed primary of the form $(h_*,0)$ must satisfy this inequality at every positive $x$. Appendix \ref{nc:normproof} proves that the operator norm of $\mathcal{L}_e^{(a)}$ is finite. Therefore taking $x\to0^+$ after the $y\to\infty$ limit on both sides of \eqref{nc:contradiction} leads to a contradiction. Equivalently, the inequality already fails for sufficiently small positive $x$. This leads to the conclusion that $Z_{a,\mu}$ contains no primary $(h_{\ast},0)$ state with $h_*>0$. Exchanging $x$ and $y$ in the same argument excludes $(0,\bar h_*)$.\\
	This also proves the assertion for the general tube operator-inserted trace:
	\begin{equation}\label{nc:allinsertions}
		Z_{a,I}(x,y)
		=\sum_{\mu:n_{\mu,a}>0}
		\frac{\chi_{\mu,a}(T_{a,I})}{n_{\mu,a}}Z_{a,\mu}(x,y).
	\end{equation}
	Although $Z_{a,I}$ need not be positive, it is a linear combination of resolved traces whose spectra have no such primary families. It therefore has no contribution from them either.
	
	The exclusion of an additional $(0,0)$ primary in a non-identity simple defect sector is shown in \cite{Lin:2022etc}. The identity sector, $a=e$ has the unique vacuum by assumption. Thus only the $(0,0)$ vacuum family appears in the vacuum parts of \eqref{ni:Zfunctional} and \eqref{ni:Zresolved}.

	\subsubsection{Finiteness of the Operator Norm}\label{nc:normproof}
	We now rigorously prove the finiteness of the norm used in \eqref{nc:comparison} and \eqref{nc:contradiction}. The operator norm of $\mathcal{L}_e^{(a)}$ is defined as
	\begin{equation}
		\label{nc:lopnormdef}
		\| \mathcal{L}_e^{(a)}\|=\sup_{\||\psi\rangle \|=1}\|\mathcal{L}_e^{(a)}|\psi\rangle \|
	\end{equation}
	Fixing $a$, on the $\mu$ block, we define
	\begin{equation}\label{nc:matrix}
		M_\mu=\pi_{\mu,e}(\mathcal{L}_e^{(a)})
		=\sum_J\zeta_{(a,0_a),(e,J)}
		\pi_{\mu,e}(T_{e,J}).
	\end{equation}
	This is a finite $n_{\mu,e}\times n_{\mu,e}$ matrix.
	It commutes with the left and right Virasoro generators $L_n$, $\bar L_n$ and acts only on $W_e^\mu$. Now, we choose the following basis 
	\begin{equation}
		\label{app:monomials}
		L_{-1}^{n_1}L_{-2}^{n_2}...\bar{L}_{-1}^{\bar n_1}\bar L_{-2}^{\bar n_2}...|\mu,a=e,i,\lambda\rangle \equiv |\{\mathbf{n}\},\{\mathbf{\bar{n}}\};\mu,a=e,i,\lambda\rangle
	\end{equation}
	where $\{\mathbf{n}\}$ and $\{\bar{\mathbf{n}}\}$ refer to descendants, $\mu$ labels the particular tube algebra irrep. sector and $e$ refers to the identity or non-defect sector, $a=e$, $i$ labels a particular copy of the $\mu$-irrep and inside each copy of the $\mu-$irrep, $1\leqslant\lambda\leqslant n_{\mu,e}$ and $|\mu,e,i,\lambda\rangle$ is a primary state of weights $(h_{\mu,i},\bar{h}_{\mu,i})$. The states obtained by these ordered Virasoro monomials in \eqref{app:monomials} are not orthogonal in general within a fixed $(\mu,e,i,\lambda, N:=\sum_{k} k n_k, \bar{N}:=\sum_{l} l \bar{n}_l)$ subspace. Overlap of states within that subspace is defined by the Gram matrix as follows
	\begin{equation}
		\label{gramdef}
		G^{(\mu\,i;N \bar{N})}_{(\{\mathbf{m}\},\{\mathbf{\bar m}\}),(\{\mathbf{n}\},\{\mathbf{\bar n}\})}:=\langle \{\mathbf{m}\},\{\mathbf{\bar m}\};\mu,e, i,\lambda|\{\mathbf{n}\},\{\mathbf{\bar n}\}; \mu,e,i,\lambda\rangle
	\end{equation}
	It is independent of $\lambda$ since descendants live in $V_{\mu}$ while $\lambda$ labels $W_e^\mu$, see \eqref{ni:decomp}. In the above, $N$ and $\bar N$ are left and right levels respectively
	\begin{equation}
		\label{leveldef}
		N=\sum_k k n_k ,\qquad \bar N=\sum_l l \bar{n}_l
	\end{equation}
	Different $(\mu,i,\lambda, N,\bar N)$ blocks are mutually orthonormal in this set up with normalized primary state $\ket{\mu,a,i,\lambda}$. Within each block the quotient-monomial basis has Gram matrix. For a unitary 2d CFT, the Gram matrix is positive semi-definite. In $c>1$ theory, the Gram matrix  of ordered monomials corresponding to $h,\bar{h}>0$ is positive definite since there is no null states. For the Gram matrix associated with $h=0$, we remove the null Virasoro submodule generated by $L_{-1}$. So, for the $h=0$ case, we choose the monomials with $n_1=0$. For $\bar{h}=0$, we similarly put restrictions to $\bar n_1=0$. On this quotient basis the new Gram matrix is positive definite. Then we can change basis and construct an orthonormal basis as follows
	\begin{equation}
		\ket{\widehat{\alpha};\mu,e,i,\lambda}_{\rm orth}=\sum_{(\{\mathbf{n}\},\{\mathbf{\bar n}\})}\ket{\{\mathbf{n}\},\{\mathbf{\bar n}\};\mu,e,i,\lambda} \left[\left(\tilde U^{(\mu\,i)}\right)\right]_{(\{\mathbf{n}\},\{\mathbf{\bar n}\}),\widehat \alpha}
	\end{equation} 
	where $\tilde{U}^{(\mu,i)}$ is some basis transformation matrix. We choose the transformation separately for every pair of \(N,\bar N\) levels with $\tilde U^{\dagger}G \tilde{U}=I$. In the above, the labels $(N,\bar N)$ in $\tilde U$ are suppressed. One special choice is $\tilde U=G^{-1/2}$. The orthonormality condition for the new basis
	\begin{equation}
		{}_{\rm orth}\langle\widehat \beta;\nu,e,j,\rho|\widehat \alpha;\mu,e,i,\lambda\rangle_{\rm orth}=\delta_{\mu\nu}\delta_{ij}\delta_{\rho\lambda}\delta_{\widehat{\alpha},\widehat{\beta}}
	\end{equation}
	whereas for raw non-orthogonal monomials, if the two states have different left or right levels defined in \eqref{leveldef}, their overlap vanishes. For two states of equal left and right levels $(N,\bar N)$, the overlap is
	\begin{equation}
		\langle\{\mathbf{m}\},\{\mathbf{\bar m}\};\nu,e,j,\rho|\{\mathbf{n}\},\{\mathbf{\bar n}\};\mu,e,i,\lambda\rangle=\delta_{\mu\nu}\delta_{ij}\delta_{\rho\lambda}G^{(\mu\,i;N \bar{N})}_{(\{\mathbf{m}\},\{\mathbf{\bar m}\}),(\{\mathbf{n}\},\{\mathbf{\bar n}\})}
	\end{equation}
	
	The tube operator action on the orthonormal basis remains the same
	\begin{equation}\label{nc:descendantaction}
		T_{e,J}|\widehat{\alpha};\mu,e,i,\lambda\rangle_{\rm orth}
		=\sum_{\rho=1}^{n_{\mu,e}}
		[\pi_{\mu,e}(T_{e,J})]_{\rho\lambda}
		|\widehat{\alpha};\mu,e,i,\rho\rangle_{\rm orth}
	\end{equation}
	A fully normalized CFT state $|\psi\rangle $ in this orthonormal basis can be written as
	\begin{align}
		|\psi\rangle
		&=\sum_{\widehat{\alpha},\mu,i,\lambda}
		C_{\widehat{\alpha};\mu,i,\lambda}
		|\widehat{\alpha};\mu,e,i,\lambda\rangle_{\rm orth},\\ 
		&\sum_{\widehat{\alpha},\mu,i}
		\sum_{\lambda=1}^{n_{\mu,e}}
		|C_{\widehat{\alpha};\mu,i,\lambda}|^2=1
		\label{nc:normalizedstate}
	\end{align}
	For each fixed $\hat \alpha$, $\mu$ and $i$, collect precisely the tube-index coefficients $\lambda$ into the finite column
	\begin{equation}\label{nc:coefficientcolumn}
		\underline{\mathbf{C}}_{\widehat{\alpha};\mu,i}
		=\begin{pmatrix}
			C_{\widehat{\alpha};\mu,i,1}\\
			\vdots\\
			C_{\widehat{\alpha};\mu,i,n_{\mu,e}}
		\end{pmatrix}.
	\end{equation}
	Then  $\mathcal{L}_e^{(a)}|\psi\rangle$ replaces every column vector $\underline{\mathbf{C}}_{\widehat{\alpha};\mu,i}$ by
	$M_\mu\underline{\mathbf{C}}_{\widehat{\alpha};\mu,i}$. Orthonormality then gives
	\begin{align}
		\label{nc:lopnorm}
		\|\mathcal{L}_e^{(a)}|\psi\rangle \|^2
		&=\sum_{\widehat{\alpha},\mu,i}
		\|M_\mu\underline{\mathbf{C}}_{\widehat{\alpha};\mu,i}\|^2
	\end{align}
Now, we can upper bound the right side of the above equation further as
	\begin{align}
		\sum_{\widehat{\alpha},\mu,i}\| M_\mu \underline{\mathbf{C}}_{\widehat{\alpha};\mu,i}\|^2&\leqslant \sum_{\widehat{\alpha},\mu,i}\| M_{\mu}\|_{\rm op}^2 \|\underline{\mathbf{C}}_{\widehat{\alpha};\mu,i}\|^2 
		\\
		\label{nc:lop1}&\leqslant \max_{\mu\ {\rm in}\ \mathcal H_e}\|M_{\mu}\|_{\rm op}^2 \sum_{\widehat{\alpha},\mu,i} \|\underline{\mathbf{C}}_{\widehat{\alpha};\mu,i}\|^2= \max_{\mu\ {\rm in}\ \mathcal{H}_e}\|M_{\mu}\|_{\rm op}^2
	\end{align}
	Then, using \eqref{nc:lopnormdef}, \eqref{nc:lopnorm} and \eqref{nc:lop1}, we obtain
	\begin{equation}
		\label{nc:lopfinal}
		\|\mathcal{L}_e^{(a)}\|_{\rm op}\leqslant \max_{\mu\ {\rm occurring\ in}\ \mathcal H_e}\|M_{\mu}\|_{\rm op}
	\end{equation}
	Now, by the definition of the operator norm, we can write 
	
	\begin{equation}\label{nc:norm}
		\|M_\mu\|_{\rm op}^2=
		\lambda_{\max}(M_\mu^\dagger M_\mu).
	\end{equation}
	Here,  $M_{\mu}$ is a $n_{\mu,e}\times n_{\mu,e}$ matrix and $\lambda_{\max}(M_\mu^\dagger M_\mu)$ is the maximum eigenvalue of $M_{\mu}^{\dagger}M_{\mu}$.  Now, Markov trace for a generic operator $X$ is defined in \eqref{ni:markov}. In case of a unitary fusion category, the Markov trace provides a positive inner product
	\begin{equation}\label{nc:orthogonalbasis}
		\theta_e(T_{e,J}^\dagger T_{e,K})=h_{e,J}\delta_{JK},
		\qquad h_{e,J}>0.
	\end{equation}
	 The adjoint exists because the category is unitary. In this orthogonal basis $T_{e,L}^{\vee}=T_{e,L}^\dagger/h_{e,L}$. Now, we can further write
	\begin{align}
		\label{nc:norml}
		\theta_e\!\left((\mathcal{L}_e^{(a)})^\dagger
		\mathcal{L}_e^{(a)}\right)
		&=\sum_{L,K}\zeta_{(a,0_a),(e,L)}^*
		\zeta_{(a,0_a),(e,K)}
		\theta_e(T_{e,L}^\dagger T_{e,K})\\
		\label{nc:normh1j}            
		&=\sum_L|\zeta_{(a,0_a),(e,L)}|^2h_{e,L}\\
		&=\sum_{\mu}
		\frac{d_\mu}{\mathrm{Dim}(\mathcal C)}
		\Tr_{W_e^\mu}(M_\mu^\dagger M_\mu).
		\label{nc:markovidentity}
	\end{align}
	In order to obtain \eqref{nc:norml} and \eqref{nc:normh1j}, we used \eqref{nc:L} and \eqref{nc:orthogonalbasis} respectively and in \eqref{nc:markovidentity}, we related the answer with the definition of Markov trace given by \eqref{ni:markov}. Therefore, for each $\mu$, we can write
	\begin{equation}
		\lambda_{\max}(M_\mu^\dagger M_\mu)
		\leqslant\Tr_{W_e^\mu}(M_\mu^\dagger M_\mu)
		\leqslant\frac{\mathrm{Dim}(\mathcal C)}{d_\mu}
		\sum_L|\zeta_{(a,0_a),(e,L)}|^2h_{e,L}
		\label{nc:blockbound}
	\end{equation}
	In the first inequality, we used $\Tr_{W_e^\mu}(M_\mu^\dagger M_\mu)=\sum_{i=1}^{n_{\mu,e}}\lambda_i(M_\mu^\dagger M_\mu)$ where all eigenvalues $\lambda_i$ are non-negative. The second inequality is achieved using \eqref{nc:normh1j} and \eqref{ni:markov} and the fact that every term in the sums in those equations are non-negative.
	Combining \eqref{nc:blockbound} with \eqref{nc:lopfinal} and \eqref{nc:norm} proves
	\begin{equation}\label{nc:markovbound}
		\|\mathcal{L}_e^{(a)}\|_{\rm op}^2
		\leqslant
		\max_{\mu}\frac{\mathrm{Dim}(\mathcal C)}{d_\mu}
		\sum_L|\zeta_{(a,0_a),(e,L)}|^2h_{e,L}
	\end{equation}
	In the above, composite index $L$ takes finitely many values, see \eqref{ni:graphicalcount}. The quantity $\zeta_{(a,0_a),(e,L)}$ is the co-efficient involving S-modular transformation which is finite. This proves the upper bound in \eqref{nc:markovbound} is finite.
	
	\subsection{Anomalous Symmetries}\label{absvacanom}
	For the anomalous group case, substituting $k=e$ in \eqref{an:primrel} followed by \eqref{an:chr} leads to
	\begin{equation}
		\label{nc:sumz}
		\tilde{Z}_{g,e}(x,y)=\sum_{\alpha}\tilde{Z}_{\alpha}^{(g)}(x,y)
	\end{equation}
	where $\tilde{Z}_{g,e}$ and $\tilde{Z}_{\alpha}^{(g)}$ are reduced partition functions defined in \eqref{an:zgkredd}. Due to the positivity of $\tilde{Z}_{\alpha}^{(g)}$ for $x,y>0$ as can be realized \eqref{an:Zresolved},  \eqref{nc:sumz} implies
	\begin{equation}
		\label{nc:zgkalpcom}
		0\leqslant \widetilde Z_{\alpha}^{(g)}(x,y)\leqslant \widetilde{Z}_{g,e}(x,y)
	\end{equation}
	Now, substituting \eqref{an:Ztrace} in \eqref{an:S}, one obtains
	\begin{equation}\label{nc:anomaly}
		Z_{g,e}(x,y)
		=\epsilon_S^\omega(g,e)\,
		\Tr_{\mathcal H_e}\!\left[
		U_e(g^{-1})Q\!\left(\frac{4\pi^2}{x},
		\frac{4\pi^2}{y}\right)\right].
	\end{equation}
	Comparing the above equation with \eqref{nc:Sidentity} and \eqref{nc:L}, we see that the anomalous counterpart of $\mathcal{L}_e^{(a)}$ is
	$\epsilon_S^\omega(g,e)U_e(g^{-1})$. Its operator norm is exactly one
	\begin{equation}\label{nc:unitarynorm}
		\|\epsilon_S^\omega(g,e)U_e(g^{-1})\|_{\rm op}=1.
	\end{equation}
	because the anomaly phase has unit modulus and $U_e(g^{-1})$ is unitary. So, by the trace-norm inequality as defined in \eqref{nc:traceineq}, in the anomalous case, \eqref{nc:anomaly} yields
	\begin{equation}\label{nc:groupcomparison}
		0\leqslant \widetilde{Z}_{\alpha}^{(g)}(x,y)\leqslant
		\widetilde Z_{g,e}(x,y)
		\leqslant \widetilde Z_{e,e}(x,y).
	\end{equation}
	In the above, we also used \eqref{nc:zgkalpcom}. Now, $\widetilde{Z}_{e,e}(x,y)\equiv \widetilde{Z}_{e,0_e}(x,y)$ as introduced in the non-invertible case, see \eqref{nc:zidentity} and \eqref{nc:untwisted}. Therefore, similarly, by \eqref{nc:limitbound}, we readily obtain
	\begin{equation}
		\label{nc:zeelim}
		\lim_{y\to\infty}\widetilde Z_{e,e}(x,y)=1-e^{-x}
		\qquad\hbox{for every fixed }x>0
	\end{equation}
	If a symmetry sector contained Virasoro primaries with weights of the form $(h_*,0)$ with $h_*>0$
	and multiplicity $m_{\alpha,g}\geqslant1$, then for $c>1$ 2d CFT, the corresponding contribution to $\widetilde{Z}_{\alpha}^{(g)}(x,y)$ is 
	\begin{equation}
		m_{\alpha,g}e^{-x h_{\ast}}(1-e^{-y})
	\end{equation}
	
	which is positive, implying
	\begin{equation}
		\label{ineqappa}
		m_{\alpha,g}e^{-x h_{\ast}}(1-e^{-y})\leqslant \widetilde{Z}_{\alpha}^{(g)}(x,y)\leqslant \widetilde{Z}_{e,e}(x,y)
	\end{equation}
	Then taking $y\to\infty$ in \eqref{ineqappa} and substituting \eqref{nc:zeelim} leads to the key inequality
	\begin{equation}
		m_{\alpha,g}e^{-xh_*}\leqslant 1-e^{-x}
		\qquad\hbox{for every }x>0.
	\end{equation}
	Taking $x\to0^+$ leads to a contradiction. Thus, we conclude that there are no Virasoro primaries of weights $(h_*,0)$ with $h_*>0$ in $Z_{\alpha}^{(g)}(x,y)$. Interchanging
	left and right excludes $(0,\bar h_*)$. Since, $Z_{\alpha}^{(g)}(x,y)$ does not contain any primary with weights $(0,h_*)$ and $(h_*,0)$, then decomposition in \eqref{an:primrel} also excludes these primary families from $Z_{g,k}(x,y)$. 
	
	\subsection{Non-Anomalous Symmetries}
	\label{absvacnon}
	
	The non-anomalous finite-group case is obtained from the anomalous construction by
	setting the three-cocycle to the trivial representative \(\omega=1\). So,
	the induced multiplier obeys \(\omega_g=1\) for every \(g\in G\). Then the projective representations of \(C_G(g)\) reduce to ordinary representations, and the modular
	phase \(\epsilon_S^\omega(g,k)=1\). In particular, 
	the identifications are
	\begin{equation}
		\label{nc:nonzanz}
		Z_{e,k}|_{\omega=1}=Z^k(\beta_L,\beta_R),\qquad
		Z_\alpha^{(e)}|_{\omega=1}=Z_\alpha(\beta_L,\beta_R),
	\end{equation}
	\begin{equation}
		\nonumber
		Z_{g,e}|_{\omega=1}=Z_g(\beta_L,\beta_R)
	\end{equation}
	We have already proved in Appendix \ref{absvacanom} that none of the twisted-twining partition functions $Z_{g,k}$ receive contributions from primaries of weights $(0,h_*)$ and $(h_*,0)$. Therefore, by \eqref{nc:nonzanz}, $Z_g$ and $Z^g$ also do not contain such Virasoro primary contribution.

	\section{Upper Bound on the Twist Gap}\label{app:twistgap}
	
	In this appendix, we prove the upper bound on the twist gap in every existing resolved sector of each defect Hilbert space, for the non-invertible, anomalous and non-anomalous symmetries. The proof only depends on the structure of the partition function and modular transformation properties.
	
	\subsection{Non-Invertible Symmetries}
	The half twist gap in an existing resolved sector for the non-invertible symmetries is
	\begin{equation}\label{tg:definition}
		t_{\mu,a}
		=\inf_{\substack{\text{non-vacuum primaries}\\
				\text{in }W_a^\mu\otimes V_\mu}}
		\min(h,\bar h).
	\end{equation}
	Thus every non-vacuum primary in this sector has
	$h,\bar h\geqslant t_{\mu,a}$. 
	\begin{proposition}\label{prop:twistgap}
		For every existing resolved sector labelled by $(\mu,a)$,
		\begin{equation}\label{tg:bound}
			t_{\mu,a}\leqslant A=\frac{c-1}{24}
		\end{equation}
	\end{proposition}
	\begin{proof}
		Recall that, the partition function for the particular $\mu-$irrep. $Z_{a,\mu}(x,y)$ exhibits the form given by \eqref{ni:Zmultiplicity} and \eqref{ni:zmutrace}.
		Now, further recalling \eqref{ni:Zresolved} and \eqref{ni:rho}, the reduced symmetry resolved partition function defined in \eqref{redtube} takes the form
		\begin{equation}
			\label{tg:spectral}
			\frac{\hat Z_{b(\nu),\nu}(x,y)}{n_{\nu,b(\nu)}}
			=e^{A(x+y)}
			\Biggl[\delta_{b(\nu),e}\delta_{\nu,\mu_0}
			(1-e^{-x})(1-e^{-y})
			+\sum_{i\ {\rm nonvac}}
			e^{-xh_{\nu,i}-y\bar h_{\nu,i}}\Biggr]
		\end{equation}
		where $n_{\nu,b(\nu)}>0$. The above equation is consistent, as for a unique vacuum, for trivial tube-irrep. $\nu=\mu_0$ and $b(\mu_0)=e$ and $n_{\mu_0,e}=1$. At fixed $x>0$ and $y\geqslant y_0>0$, the non-vacuum contribution to the above partition function exhibits the following bound
		\begin{align}
			0\leqslant\sum_{i\ {\rm nonvac}}
			e^{-xh_{\nu,i}-y\bar h_{\nu,i}}
			&=\sum_{i\ {\rm nonvac}}
			e^{-xh_{\nu,i}-y_0\bar h_{\nu,i}}
			e^{-(y-y_0)\bar h_{\nu,i}}\nonumber\\
			&\leqslant e^{-(y-y_0)t_{\nu,b}}
			\sum_{i\ {\rm nonvac}}
			e^{-xh_{\nu,i}-y_0\bar h_{\nu,i}}
			\rightarrow0 \quad (y\to\infty)
			\label{tg:decay}
		\end{align}
		In the above, $2t_{\nu,b}$ is the positive twist gap of the $\nu$ irrep. sector within the defect sector-$b$. So, we have both $(h_{\nu,i},\bar{h}_{\nu,i})\geqslant t_{\nu,b}$. The sum at $(x,y_0)$ is finite. Hence, it follows from \eqref{tg:decay} that
		\begin{equation}\label{tg:lowlimit}
			\lim_{y\to\infty}e^{-A(x+y)}
			\frac{\hat Z_{b(\nu),\nu}(x,y)}{n_{\nu,b(\nu)}}
			=\delta_{b(\nu),e}\delta_{\nu,\mu_0}(1-e^{-x}),
			\qquad x>0
		\end{equation}
		Analogous to \eqref{tg:modular}, the reduced symmetry resolved partition function in \eqref{redtube} satisfies
		\begin{equation}\label{tg:reducedmodular}
			\hat Z_{a,\mu}(\beta_L,\beta_R)
			=\frac{2\pi n_{\mu,a}}{\sqrt{\beta_L\beta_R}}
			\sum_{\nu:n_{\nu,b(\nu)}>0}[(S)^{-1}]_{\mu\nu}
			\frac{\hat Z_{b(\nu),\nu}\!\left(\frac{4\pi^2}{\beta_L},
				\frac{4\pi^2}{\beta_R}\right)}{n_{\nu,b(\nu)}}.
		\end{equation}
		In order to obtain the above, we substituted \eqref{dedtrans}. Multiply the above by $\sqrt{\beta_R}e^{-4\pi^2A/\beta_R}$ and
		take $\beta_R\to0^+$ with $\beta_L>0$ fixed.
		The sum over $\nu$ is finite. Equation \eqref{tg:lowlimit},
		with $x=4\pi^2/\beta_L$ and $y=4\pi^2/\beta_R$, then gives
		\begin{equation}
			\label{tg:multvac}
			\lim_{\beta_R\to0^+}
			\sqrt{\beta_R}e^{-\frac{4\pi^2A}{\beta_R}}
			\hat Z_{a,\mu}(\beta_L,\beta_R)
			=\frac{2\pi n_{\mu,a}}{\sqrt{\beta_L}}\,
			e^{\frac{4\pi^2A}{\beta_L}}
			\sum_{\nu,n_{\nu,b}>0}[(S)^{-1}]_{\mu\nu}
			\delta_{\nu,\mu_0}\delta_{b(\nu),e}\left(1-e^{-\frac{4\pi^2}{\beta_L}}\right)
		\end{equation}
		In particular, the dual vacuum $\nu=\mu_0$ is represented
		by $b(\mu_0)=e$, since $n_{\mu_0,b}=\delta_{b,e}$.
		The S-transformation matrix $S_{\mu\nu}$ satisfies the following identity 
		\begin{equation}\label{tg:vacuumcolumn}
			[(S)^{-1}]_{\mu\mu_0}
			=\frac{d_\mu}{\mathrm{Dim}(\mathcal C)}>0.
		\end{equation}
		Substituting the above equation in \eqref{tg:multvac} yields
		\begin{equation}
			\lim_{\beta_R\to0^+}
			\sqrt{\beta_R}e^{-\frac{4\pi^2A}{\beta_R}}
			\hat Z_{a,\mu}(\beta_L,\beta_R)=\frac{2\pi n_{\mu,a}d_\mu}
			{\sqrt{\beta_L}\,\mathrm{Dim}(\mathcal C)}
			e^{\frac{4\pi^2A}{\beta_L}}
			\left(1-e^{-\frac{4\pi^2}{\beta_L}}\right)>0.
			\label{tg:highlimit}
		\end{equation}
		This limit is non-zero for all existing $(\mu,a)$.On the right hand side of \eqref{tg:highlimit} there is no factor $\delta_{a,e}$. The vacuum condition fixes the \emph{dual} sector $b=e$, leaving the external defect $a$ free. Now, on the other hand, the non-vacuum reduced partition function is
		\begin{equation}\label{tg:nonvacuum}
			\hat Z_{a,\mu}^{\rm nonvac}(\beta_L,\beta_R)
			=\hat Z_{a,\mu}(\beta_L,\beta_R)
			-\delta_{a,e}\delta_{\mu,\mu_0}
			e^{A(\beta_L+\beta_R)}
			(1-e^{-\beta_L})(1-e^{-\beta_R}).
		\end{equation}
		The subtracted direct-channel vacuum has zero scaled limit,
		since $A>0$ and, for each fixed $\beta_L>0$,
		\begin{equation}
			\label{tg:vaclimt}
			\lim_{\beta_R\to0^+}
			\sqrt{\beta_R}e^{-\frac{4\pi^2A}{\beta_R}}
			e^{A(\beta_L+\beta_R)}
			(1-e^{-\beta_L})(1-e^{-\beta_R})=0.
		\end{equation}
		Consequently the full expression for the non-vacuum limit is obtained by putting \eqref{tg:vaclimt} and \eqref{tg:highlimit} in \eqref{tg:nonvacuum}
		\begin{equation}\label{tg:nonvaclimit}
			\lim_{\beta_R\to0^+}
			\sqrt{\beta_R}e^{-\frac{4\pi^2A}{\beta_R}}
			\hat Z_{a,\mu}^{\rm nonvac}(\beta_L,\beta_R)
			=\frac{2\pi n_{\mu,a}d_\mu}
			{\sqrt{\beta_L}\,\mathrm{Dim}(\mathcal C)}
			e^{\frac{4\pi^2A}{\beta_L}}
			\left(1-e^{-\frac{4\pi^2}{\beta_L}}\right).
		\end{equation}
		
		Now, suppose $t_{\mu,a}>A$, then we define
		$\delta=t_{\mu,a}-A>0$. Then both $h-A,\bar h-A\geqslant\delta$
		since both $(h,\bar{h})\geqslant t_{\mu,a}$. Now, choose $\beta_{L,0}>0$
		and take $\beta_L\geqslant\beta_{L,0}$.  Then we can write
		\begin{align}
			\hat Z_{a,\mu}^{\rm nonvac}(\beta_L,\beta_R)
			&=\int_{t_{\mu,a}}^\infty dh\int_{t_{\mu,a}}^\infty d\bar h\,
			\rho_{\mu,a}(h,\bar h)
			e^{-\beta_{L,0}(h-A)-\beta_R(\bar h-A)}
			e^{-(\beta_L-\beta_{L,0})(h-A)}\nonumber\\
			&\leqslant e^{-\delta(\beta_L-\beta_{L,0})}
			\int_{t_{\mu,a}}^\infty dh\int_{t_{\mu,a}}^\infty d\bar h\,
			\rho_{\mu,a}(h,\bar h)
			e^{-\beta_{L,0}(h-A)-\beta_R(\bar h-A)}\nonumber\\
			&=e^{-\delta(\beta_L-\beta_{L,0})}
			\hat Z_{a,\mu}^{\rm nonvac}(\beta_{L,0},\beta_R).
			\label{tg:gapcomparison}
		\end{align}
		Multiply by the positive factor
		$\sqrt{\beta_R}e^{-4\pi^2A/\beta_R}$ and take
		$\beta_R\to0^+$ first. Substituting \eqref{tg:nonvaclimit}
		on both sides gives the explicit inequality
		\begin{equation}\label{tg:explicitcomparison}
			\frac{2\pi n_{\mu,a}d_\mu}
			{\sqrt{\beta_L}\,\mathrm{Dim}(\mathcal C)}
			e^{\frac{4\pi^2A}{\beta_L}}
			\left(1-e^{-\frac{4\pi^2}{\beta_L}}\right)
			\leqslant e^{-\delta(\beta_L-\beta_{L,0})}
			\frac{2\pi n_{\mu,a}d_\mu}
			{\sqrt{\beta_{L,0}}\,\mathrm{Dim}(\mathcal C)}
			e^{\frac{4\pi^2A}{\beta_{L,0}}}
			\left(1-e^{-\frac{4\pi^2}{\beta_{L,0}}}\right).
		\end{equation}
		The right-hand side is a fixed finite number after multiplying by $e^{\delta\beta_L}$. But the left-hand side
		\begin{equation}\label{tg:contradiction}
			\frac{2\pi n_{\mu,a}d_\mu}
			{\sqrt{\beta_L}\,\mathrm{Dim}(\mathcal C)}
			e^{\delta\beta_L+\frac{4\pi^2A}{\beta_L}}
			\left(1-e^{-\frac{4\pi^2}{\beta_L}}\right)\\
			\underset{\beta_L\to\infty}{\sim}
			\frac{8\pi^3 n_{\mu,a}d_\mu}{\mathrm{Dim}(\mathcal C)}
			\frac{e^{\delta\beta_L}}{\beta_L^{3/2}}
			\longrightarrow\infty.
		\end{equation}
		This contradicts \eqref{tg:explicitcomparison} and proves the inequality $t_{\mu,a}\leqslant A$. The two limits are taken in the order, $\beta_R\to0^+$ at fixed $\beta_L$ and then $\beta_L\to\infty$.
	\end{proof}
	\subsection{Translation to Anomalous and Non-Anomalous Symmetries}\label{talpgbound}
	\begin{proposition}
		For anomalous symmetries, the twist gap associated to each $\omega_g$-projective irreducible representation $\alpha$ satisfies the upper bound
		\begin{equation}
			\label{tg:anombound}
			t_{\alpha}^{(g)}\leqslant A
		\end{equation}
		Similarly, for the non-anomalous group, in each symmetry resolved sector$-\alpha$ and defect sector$-g$ separately, the associated half twist gaps $t_{\alpha}$ and $\mathcal{T}(g)$ respectively, satisfy the upper bound
		\begin{equation}
			\label{tg:nonanbound}
			t_{\alpha}\leqslant A,\qquad \mathcal{T}(g)\leqslant A
		\end{equation}
	\end{proposition}
	\begin{proof}
		Using \eqref{an:S}followed by \eqref{an:primrel} in \eqref{an:zalpexp} and then using \eqref{dedtrans}, the reduced partition function $\hat Z_{\alpha}^{(g)}$ as given by \eqref{an:zgkred} obeys the following relation
		\begin{multline}
			\label{an:zalpg}
			\frac{\hat Z_\alpha^{(g)}(\beta_L,\beta_R)}{d_\alpha^{(g)}}
			={}\frac{1}{|C_G(g)|}\frac{2\pi}{\sqrt{\bl\br}}\sum_{k\in C_G(g)}
			\chi_\alpha^{(g)*}(k)\,\epsilon_S^\omega(g,k)\\
			\times\sum_{\gamma\in\operatorname{Irr}_{\omega_k}(C_G(k))}
			\chi_\gamma^{(k)}(g^{-1})\,
			\frac{\hat Z_\gamma^{(k)}\left(\dbl,\dbr\right)}{d_\gamma^{(k)}}
		\end{multline}
		Now, substituting the definition \eqref{an:density} in \eqref{an:Zresolved}, and then applying the generic result obtained in \eqref{tg:decay}, one easily yields an analogous eqn to \eqref{tg:lowlimit}
		\begin{equation}
			\label{an:limit}
			\lim_{y\to\infty} e^{-A(x+y)}
			\frac{\widehat Z_\gamma^{(k)}(x,y)}{d_\gamma^{(k)}}
			=\delta_{k,e}\delta_{\gamma,\alpha_0}(1-e^{-x})\qquad x>0
		\end{equation}
		Multiplying both sides of \eqref{an:zalpg} by $\sqrt{\br}e^{-\dbra}$ and then substituting \eqref{an:limit} with the consideration $x=\dbl$ and $y=\dbr$; and taking $\br\to0^+$, we get
		\begin{equation}
			\label{an:limitzalpg}
			\lim_{\beta_R\to0^+}\sqrt{\beta_R}\,e^{-4\pi^2 A/\beta_R}
			\hat Z_\alpha^{(g)}(\beta_L,\beta_R)
			=\frac{2\pi(d_\alpha^{(g)})^2}{|C_G(g)|\sqrt{\beta_L}}\,
			e^{4\pi^2 A/\beta_L}
			\bigl(1-e^{-4\pi^2/\beta_L}\bigr)>0 .
		\end{equation}
		In order to obtain the above result, we further substituted $\chi_{\alpha_0}^{(e)}(g^{-1})=1$ and $\chi_\alpha^{(g)*}(e)=d_{\alpha}^{(g)}$.
		The domain of anomalous symmetry is achieved when fusion category $\mathcal C=\mathrm{Vec}_G^\omega$. In that case, using the identifications $\mu=([g],\alpha)$, $n_{\mu,g}=d_\alpha^{(g)}$ and
		$d_\mu=|[g]|d_\alpha^{(g)}$, the eqn. \eqref{tg:highlimit} reduces to \eqref{an:limitzalpg}. Now, decomposing the LHS of \eqref{an:limitzalpg} into vacuum and non-vacuum contributions and substituting the generic identity obtained in \eqref{tg:vaclimt}, one yields
		\begin{equation}\label{tg:anomalouscoefficient}
			\lim_{\beta_R\to0^+}
			\sqrt{\beta_R}e^{-\frac{4\pi^2A}{\beta_R}}
			\hat Z_{\alpha,{\rm nonvac}}^{{(g)}}(\beta_L,\beta_R)=\frac{2\pi(d_\alpha^{(g)})^2}
			{\sqrt{\beta_L}\,|C_G(g)|}
			e^{\frac{4\pi^2A}{\beta_L}}
			\left(1-e^{-\frac{4\pi^2}{\beta_L}}\right).
		\end{equation}
		Now, we consider $t_{\alpha}^{(g)}>A$, and hence define
		$\delta=t_{\alpha}^{(g)}-A>0$. Then both $h-A,\bar h-A\geqslant\delta$
		since both $h,\bar{h}\geqslant t_{\alpha}^{(g)}$. Now, choose some finite $\beta_{L,0}>0$ such that $\beta_L\geqslant\beta_{L,0}$. Following the same route as we followed in obtaining \eqref{tg:gapcomparison} and \eqref{tg:explicitcomparison}, we similarly obtain
		\begin{equation}
			\hat Z_{\alpha,{\rm nonvac}}^{(g)}(\bl,\br)\leqslant e^{-\delta(\bl-\beta_{L,0})}\hat Z_{\alpha,{\rm nonvac}}^{(g)}(\beta_{L,0},\br)
		\end{equation}
		\begin{equation}
			\label{an:keyinqbound}
			\frac{e^{4\pi^2 A/\beta_L}}{\sqrt{\beta_L}}
			\bigl(1-e^{-4\pi^2/\beta_L}\bigr)
			\leqslant 
			e^{-\delta(\beta_L-\beta_{L,0})}
			\frac{e^{4\pi^2 A/\beta_{L,0}}}{\sqrt{\beta_{L,0}}}
			\bigl(1-e^{-4\pi^2/\beta_{L,0}}\bigr)
		\end{equation}
		respectively. Now, considering $\beta_L\to \infty$ keeping $\beta_{L,0}$ finite by definition, we face a contradiction as $\delta>0$, which leads to the conclusion
		\begin{equation}
			\label{nonabound}
			t_\alpha^{(g)}\leqslant A
		\end{equation}
		which proves \eqref{tg:anombound}.\\[6pt]
		\textbf{\underline{Non-Anomalous Symmetries}}\\[6pt]
		Then, further, setting $\omega=1$ and $g=e$ in the partition functions $Z_{g,k}(\bl,\br)$ and $Z_{\alpha}^{(g)}$ associated to the anomalous symmetries, and hence identifying $C_G(e)=G$ and $d_{\alpha}^{(e)}=d_{\alpha}$ reduce to the case of non-anomalous discrete symmetries. Since the non-anomalous case is a trivial-anomaly special case of the general formalism for anomalous symmetries, proving $t_{\alpha}^{(g)}\leqslant A$ for the anomalous case automatically implies
		\begin{equation}
			t_\alpha\leqslant A
		\end{equation}
		for the non-anomalous symmetry case, which by the definition \eqref{Talpharel} further implies 
		\begin{equation}
			T\leqslant A
		\end{equation}
		Now, the relation obtained in \eqref{an:nonanom} and the result we derived in \eqref{nonabound} readily conclude that
		\begin{equation}
			\mathcal{T}(g)\leqslant A
		\end{equation}
		as written in \eqref{tboun} and \eqref{deftwgpos}. This completes the proof of the Proposition \ref{talpgbound}
	\end{proof}
	
	\section{Check for Applying Dominated Convergence Theorem}\label{dctappen}
	As given by proposition \ref{propfvaclim}, in the large spin limit, vacuum expression has the pointwise limit
	\begin{equation}
		\sqrt{2J}e^{-4\pi\sqrt{AJ}}F_{\alpha,{\rm vac}}(\beta+is,J)\underset{J\to\infty}{\sim} f(\beta+is),
	\end{equation}
	where $f$ is given by \eqref{fbldef}. As we discussed in the proof of Proposition \ref{rhojvacc}, in order to move the large spin limit across the s integral in \eqref{rhodiff}, we need to check whether the following integral is convergent or not
	\begin{multline}\label{dct}
		\int_{-\infty}^{\infty}\frac{ds}{2\pi}
		\left|\sqrt{2J}e^{-4\pi\sqrt{AJ}}
		F_{\alpha,{\rm vac}}(\beta+is,J)-f(\beta+is)\right|\\
		\leqslant  \int_{-\infty}^{\infty}\frac{ds}{2\pi}
		\left[\frac{\mathcal D_\alpha(\beta)}{(1+|s|)^{3/2}}
		+|f(\beta+is)|\right].
	\end{multline}
	Using $|1-e^{-w}|\leqslant|w|$ for $\Re w\geqslant0$ in \eqref{fbldef},
	\begin{equation}\label{dct2}
		|f(\beta+is)|\leqslant\frac{d_\alpha^2}{|G|}
		4\pi^2\sqrt{2\pi}\,e^{4\pi^2A/\beta}
		|\beta+is|^{-3/2}
		\leqslant\frac{D'_\alpha(\beta)}{(1+|s|)^{3/2}}.
	\end{equation}
	In the last eqn. we used \eqref{bmzb}. Substituting \eqref{dct2} in \eqref{dct}  therefore supplies a $J$-independent integrand in the RHS of \eqref{dct}  which converges under integration over $s$ 
	\begin{equation}\label{dctcond}
		\frac{
			[\mathcal D_\alpha(\beta)+D'_\alpha(\beta)]}
		{(1+|s|)^{3/2}}\in L^1(\mathbb R).
	\end{equation}
	Thus we may apply dominated convergence to \eqref{rhodiff}. For large spin, $E_J(\beta,s)\to 0$ for every $s$. So, the dominated convergence gives $\int_{\mathbb{R}}ds \lim_{J\to\infty}|E_J(\beta,s)|=0$ used in \eqref{rhodiff}.

	\section{Character Orthogonality from the Corner Trace}
	\label{app:cornerorthogonality}
	In this appendix, we first derive the character orthogonality relation used in \eqref{ni:orthog} from the corner Markov trace $\theta_a$ on $A_a=e_a\mathrm{Tube}(\mathcal C)e_a$, normalized by $\theta_a(e_a)=d_a$, and obtain its anomalous and non-anomalous group reductions and corresponding projectors.
	
	\subsection{General Fusion Categories}
	We first derive the character orthogonality relation for a general unitary fusion category $\mathcal{C}$ using the Markov trace over the Corner algebra. This framework encompasses both invertible and non-invertible symmetries. The corresponding character orthogonality relations for anomalous and non-anomalous finite group symmetries are derived subsequently by specializing to pointed fusion categories.
	\subsubsection{The Markov trace over the Corner Algebra}
	\label{co:normalization}
	For a unitary fusion category, the corner algebra decomposes as
	\begin{equation}\label{co:corner}
		A_a=e_a\mathrm{Tube}(\mathcal C)e_a
		\simeq\bigoplus_{\mu:n_{\mu,a}>0}\mathrm{End}(W_a^\mu),
		\qquad \dim W_a^\mu=n_{\mu,a}.
	\end{equation}
	Here $\mu$ labels a simple object of $Z(\mathcal C)$, $a$ is the label for a particular defect sector and $W_a^\mu$ carries the corner-algebra action of the $\mu$ block. For $X\in A_a$, the Markov trace is defined as
	\begin{equation}
		\theta_a(X)
		=\sum_{\mu:n_{\mu,a}>0}
		\frac{d_\mu}{\mathrm{Dim}(\mathcal C)}
		\Tr_{W_a^\mu}\pi_{\mu,a}(X_\mu),\label{co:trace}
	\end{equation}
	where 
	\begin{equation}
		\label{co:defxmu}
		X=\bigoplus X_\mu \qquad X\in A_a\qquad X_\mu\in {\rm End}(W_\mu^a)
	\end{equation}
	the corner characters are
	\begin{equation}
		\chi_{\mu,a}(X_{\mu})
		=\Tr_{W_a^\mu}\pi_{\mu,a}(X_{\mu})
	\end{equation}
	where $\pi_{\mu,a}(X_{\mu})$ is the matrix representation of \(X_\mu\) of size $n_{\mu,a}\times n_{\mu,a}$. Now, we write the following identity
	\begin{equation}\label{co:dimensionidentity}
		\sum_\mu d_\mu n_{\mu,a}=\mathrm{Dim}(\mathcal C)d_a\qquad {\rm where}\qquad\mathrm{Dim}(\mathcal C)=\sum_{c\in\mathrm{Irr}(\mathcal C)}d_c^2
	\end{equation}
	Since $e_a$ acts as the identity in every nonzero $W_a^\mu$, it follows that
	\begin{equation}\label{co:identitytrace}
		\theta_a(e_a)
		=\sum_{\mu:n_{\mu,a}>0}
		\frac{d_\mu}{\mathrm{Dim}(\mathcal C)}
		\Tr_{W_a^\mu}\mathbf1_{n_{\mu,a}}
		=\frac{\sum_\mu d_\mu n_{\mu,a}}{\mathrm{Dim}(\mathcal C)}
		=d_a.
	\end{equation}
	If we divide the trace by $d_a$, the trace for $e_a$ would be normalized to one and every trace-dual basis vector would be multiplied by $d_a$, leading to a slightly different normalization in the character orthogonality theorem. But for the corner calculations in this paper we keep the normalization in \eqref{co:identitytrace} and \eqref{co:trace}. In the case of pointed fusion categories, i.e. for anomalous and non- anomalous symmetry, $d_a=1$, and the trace is normalized to unity.
	
	\subsubsection{Character Orthogonality Relations}
	\label{co:matrixproof}
	Since $A_a$ is an operator vector space, we consider a generic basis operator $E_{\lambda\rho}^{\mu,aa}\in A_a$. The label $\mu$ specifies a matrix block, and $\lambda,\rho=1,\ldots,n_{\mu,a}$ are its row and column indices. The superscript $aa$ means that the operator starts and ends in the same defect sector. Their products are
	\begin{equation}
		\label{co:matrixproduct}
		E_{\lambda\rho}^{\mu,aa}E_{ij}^{\nu,aa}
		=\delta_{\mu\nu}\delta_{\rho i}
		E_{\lambda j}^{\mu,aa}
	\end{equation}
	Consequently,
	\begin{equation}
		\label{co:matrixpairing}
		\theta_a\!\left(
		E_{\lambda\rho}^{\kappa,aa}E_{ij}^{\sigma,aa}\right)
		=\frac{d_\kappa}{\mathrm{Dim}(\mathcal C)}
		\delta_{\kappa\sigma}\delta_{\rho i}\delta_{\lambda j}
	\end{equation}
	where indices $\mu,\kappa$ label the irrep. sectors. The dual basis is defined by the bilinear trace pairing
	without defining the adjoint. Equation \eqref{co:matrixpairing} explicitly gives
	\begin{equation}\label{co:matrixdual}
		\left(E_{\lambda\rho}^{\kappa,aa}\right)^\vee
		=\frac{\mathrm{Dim}(\mathcal C)}{d_\kappa}
		E_{\rho\lambda}^{\kappa,aa},
		\qquad
		\theta_a\!\left[
		E_{\lambda\rho}^{\kappa,aa}
		\left(E_{ij}^{\sigma,aa}\right)^\vee\right]
		=\delta_{\kappa\sigma}\delta_{\lambda i}\delta_{\rho j}
	\end{equation}
	Taking the character on the $\mu-$ block and on the $\nu-$block, respectively, gives 
	\begin{align}
		\chi_{\mu,a}(E_{\lambda\rho}^{\kappa,aa})
		&=\delta_{\mu\kappa}\delta_{\lambda\rho}
		\label{co:matrixcharacter}\\
		\chi_{\nu,a}\!\left[
		\left(E_{\lambda\rho}^{\kappa,aa}\right)^\vee\right]
		&=\frac{\mathrm{Dim}(\mathcal C)}{d_\kappa}
		\delta_{\nu\kappa}\delta_{\rho\lambda}
		\nonumber
	\end{align}
	Evaluating the character contraction, we get
	\begin{align}
		\sum_{\kappa}
		\sum_{\lambda,\rho=1}^{n_{\kappa,a}}
		\chi_{\nu,a}\!\left[
		\left(E_{\lambda\rho}^{\kappa,aa}\right)^\vee\right]
		\chi_{\mu,a}(E_{\lambda\rho}^{\kappa,aa})&=
		\sum_{\kappa}
		\frac{\mathrm{Dim}(\mathcal C)}{d_\kappa}
		\delta_{\nu\kappa}\delta_{\mu\kappa}
		\sum_{\lambda,\rho=1}^{n_{\kappa,a}}
		\delta_{\rho\lambda}\delta_{\lambda\rho}
		\nonumber\\
		&=\delta_{\mu\nu}
		\frac{\mathrm{Dim}(\mathcal C)}{d_\mu}
		\sum_{\lambda=1}^{n_{\mu,a}}1
		=\delta_{\mu\nu}
		\frac{\mathrm{Dim}(\mathcal C)n_{\mu,a}}{d_\mu}.
		\label{co:matrixorthogonality}
	\end{align}
	We next change to the tube basis/graphical basis used in the traces. Here, $ T_{a,(c,x)}$ is the operator associated with an encircling line $c$ and a junction basis vector $x\in\mathrm{Hom}(c\otimes a,a\otimes c)$. It is the same basis element denoted by  $T_{a,I}$ in the main text, with $I=(c,x)$. Write the change of basis as
	\begin{equation}\label{co:basistransformation}
		E_{\lambda\rho}^{\kappa,aa}
		=\sum_{c,x}(U^a)_{\kappa,\lambda\rho}^{c,x}
		T_{a,(c,x)},
		\qquad
		\theta_a\!\left(
		T_{a,(c,x)}T_{a,(d,y)}^\vee\right)
		=\delta_{cd}\delta_{xy}
	\end{equation}
	 The trace-dual basis transforms with the inverse coefficients:
	\begin{equation}\label{co:dualtransformation}
		\left(E_{\lambda\rho}^{\kappa,aa}\right)^\vee
		=\sum_{d,y}
		[(U^a)^{-1}]_{d,y}^{\kappa,\lambda\rho}\,
		T_{a,(d,y)}^\vee.
	\end{equation}
	Substituting the above in the trace pairing relation gives
	\begin{equation}\label{co:inversecontraction}
		\sum_{\kappa}
		\sum_{\lambda,\rho=1}^{n_{\kappa,a}}
		(U^a)_{\kappa,\lambda\rho}^{c,x}
		[(U^a)^{-1}]_{d,y}^{\kappa,\lambda\rho}
		=\delta_{cd}\delta_{xy}.
	\end{equation}
	Linearity of the character then gives
	\begin{align}
		\chi_{\mu,a}(E_{\lambda\rho}^{\kappa,aa})
		&=\sum_{c,x}(U^a)_{\kappa,\lambda\rho}^{c,x}
		\chi_{\mu,a}(T_{a,(c,x)}),
		\nonumber\\
		\chi_{\nu,a}\!\left[
		\left(E_{\lambda\rho}^{\kappa,aa}\right)^\vee\right]
		&=\sum_{d,y}[(U^a)^{-1}]_{d,y}^{\kappa,\lambda\rho}
		\chi_{\nu,a}(T_{a,(d,y)}^\vee).
		\label{co:charactertransformation}
	\end{align}
	Substituting these expressions into
	\eqref{co:matrixorthogonality} and using
	\eqref{co:inversecontraction}, we obtain
	\begin{align}
		\sum_{c,x}\sum_{d,y}
		\sum_{\kappa:n_{\kappa,a}>0}
		\sum_{\lambda,\rho=1}^{n_{\kappa,a}}
		(U^a)_{\kappa,\lambda\rho}^{c,x}
		[(U^a)^{-1}]_{d,y}^{\kappa,\lambda\rho}
		\chi_{\nu,a}&(T_{a,(d,y)}^\vee)
		\chi_{\mu,a}(T_{a,(c,x)})
		\nonumber\\
		&\quad=
		\sum_{c,x}\chi_{\nu,a}(T_{a,(c,x)}^\vee)
		\chi_{\mu,a}(T_{a,(c,x)})
	\end{align}
	Therefore, the final form of the character orthogonality in the graphical basis followed from the Markov trace over corner algebra
	\begin{equation}
		\sum_{I}\chi_{\nu,a}(T_{a,I}^\vee)
		\chi_{\mu,a}(T_{a,I})
		=\delta_{\mu\nu}
		\frac{\mathrm{Dim}(\mathcal C)n_{\mu,a}}{d_\mu}.
		\label{co:tubeorthogonality}
	\end{equation}
	Unitarity provides an adjoint and the positive inner product $\theta_a(X^\dagger Y)$. For the chosen Markov-orthogonal graphical basis $T_{a,I}$ above,
	\begin{equation}\label{co:matrixnorm}
		\theta_a\!\left[
		\left(T_{a,I}\right)^\dagger
		T_{a,J}\right]
		=h_{a,I}\delta_{IJ} \qquad  h_{a,I}>0
	\end{equation}
	where $h_{a,I}$ is positive Markov norm squared. Thus their dual is the rescaled adjoint in
	\eqref{co:basistransformation}. In a
	Markov-orthogonal yet non-normalized graphical basis one has
	\begin{align}
		T_{a,I}^\vee&=h_{a,I}^{-1}T_{a,I}^\dagger,
		&\chi_{\mu,a}(T_{a,I}^\vee)
		&=h_{a,I}^{-1}\, \chi_{\mu,a}^*(T_{a,I})
	\end{align}
	Correspondingly, the character orthogonality in \eqref{co:tubeorthogonality} becomes
	\begin{equation}
		\sum_Ih_{a,I}^{-1}\chi_{\nu,a}^*(T_{a,I})
		\chi_{\mu,a}(T_{a,I})
		=\delta_{\mu\nu}
		\frac{\mathrm{Dim}(\mathcal C)n_{\mu,a}}{d_\mu}
		\label{co:orthogchrorthog}
	\end{equation}
	\subsection{Translation to Pointed Fusion Categories}
	\label{co:pointedtrace}
	For pointed fusion categories, $\mathcal C=\mathrm{Vec}_G^\omega$, the simple objects
	are the group elements and each has quantum dimension one.
	Hence
	\begin{equation}\label{co:pointeddimension}
		d_a=1,\qquad
		\mathrm{Dim}(\mathcal{C}=\mathrm{Vec}_G^\omega)
		=\sum_{a\in G}d_a^2=|G|.
	\end{equation}
	The tube irreducible representations are labeled by
	$\mu=([a],\alpha)$, where $\alpha$ is an irreducible projective
	representation of the centralizer $C_G(a)$ with the induced multiplier.
	For a fixed corner $a$, only the conjugacy class containing
	$a$ occurs. In these blocks,
	\begin{equation}\label{co:pointedmultiplicities}
		n_{([a],\alpha),a}=d_\alpha^{(a)},\qquad
		d_{([a],\alpha)}=|[a]|d_\alpha^{(a)},\qquad
		|[a]|\,|C_G(a)|=|G|.
	\end{equation}
	If $a\notin[g]$, then $W_a^{([g],\alpha)}=0$, so the corresponding corner character is zero. The dimension of the corresponding junction space for this anomalous group is 
	\begin{equation}\label{co:centralizerjunction}
		\dim\mathrm{Hom}(h\otimes a,a\otimes h)
		=\begin{cases}
			1,&ha=ah,\\
			0,&ha\neq ah.
		\end{cases}
	\end{equation}
	Thus the tube index 
	
	\begin{equation}
		\label{co:junclabel}
		I=(c,x)\xrightarrow{\mathcal{C}={\rm Vec}_G^\omega}I=(h,1)\quad {\rm with}\quad
		h\in C_G(a)
	\end{equation}
	Write the corresponding basis as
	\begin{equation}
		\{T_{a,h}\}_{h\in C_G(a)} ~~\quad{\rm with}\quad~~
		T_{a,h}\equiv T_{a,(h,1)},~~~~
		T_{a,e}=e_a.
	\end{equation}
	In particular, in this case
	\begin{equation}
		\dim A_a=|C_G(a)|
	\end{equation}
	In the normalized junction convention
	the multiplication within this one corner is
	\begin{equation}\label{co:twistedmultiplication}
		T_{a,h}T_{a,k}
		=\omega_a(h,k)T_{a,hk},
		\qquad h,k\in C_G(a).
	\end{equation}
	It obeys the following properties
	\begin{gather}
		|\omega_a(h,k)|=1,\qquad
		\omega_a(e,k)=\omega_a(k,e)=1,\nonumber\\
		\omega_a(h,k)\omega_a(hk,l)
		=\omega_a(k,l)\omega_a(h,kl).
		\label{co:cocycle}
	\end{gather}
	Operators in \eqref{co:twistedmultiplication} preserve $\mathcal H_a$. Substituting \eqref{co:pointedmultiplicities} into the Markov trace in \eqref{co:trace} gives
	\begin{align}
		\mathcal{C}={\rm Vec}_{G}^{\omega}: \theta_a(X)
		&=\sum_\alpha\frac{|[a]|d_\alpha^{(a)}}{|G|}
		\Tr_{W_a^{([a],\alpha)}}\rho_{([a],\alpha),a}(X_{[a],\alpha})
		\nonumber\\
		&=\frac{1}{|C_G(a)|}\sum_\alpha d_\alpha^{(a)}
		\Tr_{W_a^{([a],\alpha)}}\rho_{([a],\alpha),a}(X_{[a],\alpha}),
		\qquad X=\bigoplus_{\mu}X_{\mu}\in A_a.
		\label{co:pointedmarkov}
	\end{align}
	Let $L_X:A_a\to A_a$ be left multiplication
	\begin{align}
		L_X(Y)&=XY, \qquad X,Y\in A_a\\
		L_{X_\mu}(Y_\mu)&=X_{\mu}Y_{\mu}, \qquad X_\mu,Y_\mu\in {\rm End(W_\mu^a)}
	\end{align}
	where $X,Y$ are related to $X_\mu,Y_{\mu}$ respectively as
	\begin{equation}
		X=\bigoplus X_\mu, \qquad Y=\bigoplus Y_\mu
	\end{equation}
	where $A_a$ is the corner algebra defined as
	\begin{equation}
		\label{co:cornermatend}
		A_a\simeq \bigoplus_{\mu}{\rm  End}(W_a^\mu)\simeq \bigoplus_{\mu}{\rm Mat}_{n_{\mu,a}}(\mathbb{C}),\qquad \dim {\rm End}( W_a^\mu)=n_{\mu,a}^2
	\end{equation} 
	where ${\rm Mat}_{n_{\mu,a}}(\mathbb{C})$ is the vector space of $n_{\mu,a}\times n_{\mu,a}$ complex matrices.  So, X and Y both are the direct sum of the tube-irrep blocks where a generic $\mu-$ block is a $n_{\mu,a}\times n_{\mu,a}$ complex matrices. So, $L_X(Y)=XY=\bigoplus_{\mu}X_{\mu}Y_{\mu}$ acquires a representation where $L_X=\bigoplus_{\mu}\mathbf{1}_{n_{\mu,a}}\otimes X_{\mu}$ where $X_{\mu}$ is represented as a $n_{\mu,a}\times n_{\mu,a}$ matrix, and $Y_{\mu}$ is a $n_{\mu,a}^2\times 1$ column matrix instead of $n_{\mu,a}\times n_{\mu,a}$ complex matrix.

	\begin{equation}
		\begin{aligned}
			X_{\mu} Y_{\mu}&\equiv \left(X_{\mu}\right)_{n_{\mu,a}\times n_{\mu,a}}
			\left(
			\begin{array}{cccc}
				|y_1\rangle & |y_2\rangle & \cdots
				& |y_{n_{\mu,a}}\rangle 
			\end{array}
			\right)_{n_{\mu,a}\times n_{\mu,a}}
			\\[8pt]
			&=
			\left(
			\begin{array}{cccc}
				X_{\mu}|y_1\rangle
				& X_{\mu}|y_2\rangle
				& \cdots
				& X_{\mu}|y_{n_{\mu,a}}\rangle
			\end{array}
			\right)_{n_{\mu,a}\times n_{\mu,a}} .
		\end{aligned}
	\end{equation}
	
	\begin{equation}
		\label{co:lxmu}
		\begin{aligned}
			L_{X_{\mu}}Y_{\mu}&\equiv
			\left(
			\begin{array}{cccc}
				\boxed{X_{\mu}} & 0 & \cdots & 0 \\
				0 & \boxed{X_{\mu}} & \cdots & 0 \\
				\vdots & \vdots & \ddots & \vdots \\
				0 & 0 & \cdots & \boxed{X_{\mu}}
			\end{array}
			\right)_{n_{\mu,a}^{2}\times n_{\mu,a}^{2}}		
			\left(
			\begin{array}{c}
				|y_1\rangle \\
				|y_2\rangle \\
				\vdots \\
				|y_{n_{\mu,a}}\rangle
			\end{array}
			\right)_{n_{\mu,a}^{2}\times 1}=\left(
			\begin{array}{c}
				X_{\mu}|y_1\rangle \\
				X_{\mu}|y_2\rangle \\
				\vdots \\
				X_{\mu}|y_{n_{\mu,a}}\rangle
			\end{array}
			\right)_{n_{\mu,a}^{2}\times 1}.
		\end{aligned}
	\end{equation}
	Therefore, we can write
	\begin{equation}
		L_{{X_\mu}}: {\rm End}(W_a^\mu)\to {\rm End}(W_a^\mu) \qquad L_{X_{\mu}}\in \mathrm{End}(\mathrm{End}(W_a^\mu))\simeq {\rm Mat}_{n_{\mu,a}^2}(\mathbb{C})
	\end{equation}
	Therefore, the above implies
	\begin{equation}\label{co:leftmarkovtr}
		\Tr_{A_a}(L_X)
		=\sum_{\mu}
		n_{\mu,a}\Tr_{W_a^\mu}\pi_{\mu,a}(X_\mu)
	\end{equation}
	Therefore, for the case of Anomalous symmetries, using \eqref{co:pointedmultiplicities} in the above 
	\begin{equation}
		\label{co:leftregulartrace}
		\mathcal{C}={\rm Vec}_{G}^{\omega}:~~\Tr_{A_a}(L_X)=\sum_\alpha d_\alpha^{(a)}
		\Tr_{W_a^{([a],\alpha)}}\rho_{([a],\alpha),a}(X_{[a],\alpha}).
	\end{equation}
	 Comparing
	\eqref{co:pointedmarkov} and \eqref{co:leftregulartrace}
	proves
	\begin{equation}\label{co:normalizedregular}
		\theta_a(X)=\frac{1}{|C_G(a)|}\Tr_{A_a}(L_X)
		\qquad
		\left(\mathcal C=\mathrm{Vec}_G^\omega,\ X\in A_a\right).
	\end{equation}
	We can now compute the trace of each tube basis element. On the operator vector-space $A_a$, the operator basis satisfies
	\begin{equation}\label{co:leftaction}
		L_{T_{a,h}}(T_{a,k})=T_{a,h}T_{a,k}
		=\omega_a(h,k)T_{a,hk},
		\qquad k\in C_G(a).
	\end{equation}
	A diagonal matrix element of this linear map requires
	$hk=k$, which implies $h=e$. If $h\neq e$ there are no
	diagonal terms; if $h=e$, all $|C_G(a)|$ basis vectors
	are fixed with coefficient $\omega_a(e,k)=1$. Explicitly,
	\begin{equation}\label{co:regularbasis}
		\Tr_{A_a}(L_{T_{a,h}})
		=\sum_{k\in C_G(a)}\omega_a(h,k)\delta_{hk,k}
		=|C_G(a)|\delta_{h,e}.
	\end{equation}
	Together with \eqref{co:normalizedregular}, this yields for the anomalous group case
	\begin{equation}\label{co:basisidentitytrace}
		\theta_a(T_{a,h})=\delta_{h,e}.
	\end{equation}
	Using \eqref{co:twistedmultiplication} and \eqref{co:cocycle} and the fact that $T_{a,h}^{\dagger}T_{a,h}=T_{a,e}$, we obtain the adjoint for the unitary twisted group basis
	\begin{equation}\label{co:groupadjoint}
		T_{a,h}^\dagger
		=T_{a,h}^{-1}
		=\frac{1}{\omega_a(h,h^{-1})}T_{a,h^{-1}}.
	\end{equation}
	Using \eqref{co:basisidentitytrace} and \eqref{co:groupadjoint}, for the anomalous group, we find
	\begin{align}
		\theta_a(T_{a,k}T_{a,h}^\dagger)
		&=\frac{\omega_a(k,h^{-1})}{\omega_a(h,h^{-1})}
		\theta_a(T_{a,kh^{-1}})\nonumber\\
		&=\frac{\omega_a(k,h^{-1})}{\omega_a(h,h^{-1})}
		\delta_{kh^{-1},e}
		=\delta_{kh}.
		\label{co:groupdualpairing}
	\end{align}
	Therefore, this particular basis above is orthonormal under Markov trace. Comparing the above with the trace dual definition, we obtain 
	\begin{equation}\label{co:groupdual}
		T_{a,h}^\vee=T_{a,h}^\dagger,\qquad
		\chi_{\mu,a}(T_{a,h}^\vee)
		=\chi_{\mu,a}(T_{a,h})^*.
	\end{equation}
	In the notation of \eqref{co:matrixnorm}, we have
	$h_{a,h}:=h_{a,(h,1)}$. The calculation above gives
	\[
	h_{a,h}
	=\theta_a(T_{a,h}^{\dagger}T_{a,h})
	=\theta_a(e_a)=d_a=1.
	\]
	Thus $T_{a,h}^{\vee}=h_{a,h}^{-1}T_{a,h}^{\dagger}$
	reduces to the first eqn. in \eqref{co:groupdual} because the operator which now is unitary has unity Markov norm.
	
	\subsubsection{Specialization to Anomalous and Non-Anomalous Symmetries}
	\label{co:anomalousreduction}
	At fixed $a$, take $\mu=([a],\alpha)$ and
	$\nu=([a],\beta)$. We write the corner
	characters as $\chi_{\alpha,a}$ and $\chi_{\beta,a}$;
	in the notation of Section \ref{sec:anomalous} these are
	\begin{equation}\label{co:characternotation}
		\chi_{([a],\alpha),a}(T_{a,h})=\chi_{\alpha,a}(T_{a,h})
		:=\chi_\alpha^{(a)}(h).
	\end{equation}
	The labels $\alpha$ and $\beta$ range over irreducible
	projective representations with the same fixed multiplier
	$\omega_a$. Substituting \eqref{co:pointeddimension},
	\eqref{co:pointedmultiplicities} \eqref{co:junclabel} and \eqref{co:groupdual} into \eqref{co:tubeorthogonality} and interchanging the two character labels if necessary, the result is
	\begin{align}
		\sum_{h\in C_G(a)}
		\chi_{\alpha,a}(T_{a,h})^*
		\chi_{\beta,a}(T_{a,h})
		&=\delta_{\alpha\beta}
		\frac{d_\alpha^{(a)}|G|}
		{|[a]|d_\alpha^{(a)}}\nonumber\\
		&=\delta_{\alpha\beta}\frac{|G|}{|[a]|}
		=\delta_{\alpha\beta}|C_G(a)|.
		\label{co:fixedcornergroup}
	\end{align}
	 Replacing $g$ with $a$ in the above eqn. leads to
	\begin{equation}\label{co:anomalousorthogonality}
		\frac{1}{|C_G(g)|}
		\sum_{\tilde h\in C_G(g)}
		\chi_{\alpha,g}(T_{g,\tilde h})^*
		\chi_{\beta,g}(T_{g,\tilde h})
		=\delta_{\alpha\beta}.
	\end{equation}
	Equivalently, in the notation of \eqref{an:orthog}, \eqref{co:anomalousorthogonality} can be rewritten as
	\begin{equation}\label{co:anomalousmainnotation}
		\frac{1}{|C_G(g)|}
		\sum_{h\in C_G(g)}
		\chi_\alpha^{(g)}(h)^*\chi_\beta^{(g)}(h)
		=\delta_{\alpha\beta}.
	\end{equation}

	When the anomaly class is trivial, we may choose the cocycle
	representative $\omega=1$, so the induced multiplier is
	$\omega_g=1$. The projective representations in
	\eqref{co:anomalousmainnotation} then become ordinary irreducible
	representations of $C_G(g)$, with the same orthogonality relation.
	In particular, for the untwisted sector $g=e$,
	$C_G(e)=G$ and $\chi_\alpha^{(e)}(h)=\chi_\alpha(h)$, giving
	\begin{equation}\label{co:nonanomalousorthogonality}
		\frac{1}{|G|}\sum_{h\in G}
		\chi_\alpha(h)^*\chi_\beta(h)=\delta_{\alpha\beta}.
	\end{equation}
	This is precisely the character orthogonality used for the
	invertible non-anomalous symmetry in the main text.
	
	\subsubsection{The Projector and Partition-Function Normalization}
	\label{co:projectorcheck}
	The projection operator that projects onto the symmetry resolved Hilbert space is given by 
	\begin{equation}\label{co:tubeprojector}
		P_{a,\mu}
		=\frac{d_\mu}{\mathrm{Dim}(\mathcal C)}
		\sum_{c,x}\chi_{\mu,a}(T_{a,(c,x)}^\vee)
		T_{a,(c,x)},
	\end{equation}
	which is \eqref{ni:projector}. In the pointed category, $\mathcal{C}={\rm Vec}_{G}^{\omega}$, we write $a=g$ and $\mu=([g],\alpha)$, then its full reduction is obtained from \eqref{co:pointeddimension} and \eqref{co:characternotation}
	\begin{align}
		P_{g,([g],\alpha)}
		&=\frac{|[g]|d_\alpha^{(g)}}{|G|}
		\sum_{h\in C_G(g)}
		\chi_\alpha^{(g)}(h)^*T_{g,h}\nonumber\\
		&=\frac{d_\alpha^{(g)}}{|C_G(g)|}
		\sum_{h\in C_G(g)}
		\chi_\alpha^{(g)}(h)^*U_g(h)
		=P_\alpha^{(g)}.
		\label{co:anomalousprojector}
	\end{align}
	In the second line the tube operator acts on the physical
	defect Hilbert space as $U_g(h)$. The symmetry resolved partition function of the tube algebra $Z_{a,\mu}(\bl,\br)$ in the anomalous group case reduces as follows
	\begin{align}
		Z_{g,([g],\alpha)}(\beta_L,\beta_R)
		&=\Tr_{\mathcal H_g}\!\left[
		P_{g,([g],\alpha)}
		e^{-\beta_L(L_0-c/24)-\beta_R(\bar L_0-c/24)}\right]
		\nonumber\\
		&=\frac{d_\alpha^{(g)}}{|C_G(g)|}
		\sum_{h\in C_G(g)}\chi_\alpha^{(g)}(h)^*
		\Tr_{\mathcal H_g}\!\left[
		U_g(h)e^{-\beta_L(L_0-c/24)-\beta_R(\bar L_0-c/24)}
		\right]\nonumber\\
		&=\frac{d_\alpha^{(g)}}{|C_G(g)|}
		\sum_{h\in C_G(g)}\chi_\alpha^{(g)}(h)^*
		Z_{g,h}(\beta_L,\beta_R)
		=Z_\alpha^{(g)}(\beta_L,\beta_R).
		\label{co:anomalouspartition}
	\end{align}
	We put $g=e$ along with trivial anomaly $\omega=1$ in the above eqn. to obtain the corresponding non-anomalous quantity. Thus, the corner Markov trace  reproduces both the anomalous and non-anomalous character orthogonality and symmetry resolved partition-function projector, as exactly mentioned in the main text.

	\section{Partition Functions from Defect-Sector Traces}
	\label{app:partitiontraces}
	In this appendix, we derive the partition functions stated in \eqref{ni:Zfunctional}--\eqref{ni:Zresolved} and \eqref{an:Zfunctional}--\eqref{an:Zresolved} for non-invertible and anomalous symmetries respectively, directly from their trace definitions. The corresponding partition functions for the non-anomalous symmetries given by \eqref{zupl}\eqref{zalpha} and \eqref{zdwnl} are recovered by specializing the anomalous case to a trivial anomaly class.

	\subsection{Non-invertible Symmetries}
	\label{app:partitionnoninvertible}
	The Hilbert space of the defect sector$-a$ is decomposed as given by \eqref{ni:decomp}
	\begin{equation}
		\mathcal H_a=\bigoplus_{\mu:n_{\mu,a}>0}	\mathcal H_{a,\mu}=\bigoplus_{\mu:n_{\mu,a}>0} W_a^\mu\otimes V_\mu\qquad \dim W_a^\mu=n_{\mu,a}
	\end{equation}
	where $W_a^\mu=e_a W^\mu$ is the finite dimensional irrep.$-\mu$ tube algebra space in the defect sector$-a$ that carries the corner-algebra action and has dimension
	\begin{equation}
		\dim W_a^\mu=n_{\mu,a}\qquad n_{\mu,a}\in \mathbb{Z}_{\geqslant 0}
	\end{equation}
	and $V_\mu$ is the space that contains conformal states and their multiplicities. Here, we evaluate the functional form of the partition functions in the vacuum and non-vacuum sectors.
	\subsubsection{The Vacuum Trace}
	We now evaluate \eqref{ni:Ztrace} in a basis of vacuum descendants.
	We have proved in Appendix \ref{noninvabs} that for defect Hilbert space $\mathcal{H}_{a\neq e}$, there are no Virasoro primaries of weights $(0,h_*)$ and $(h_*,0)$ with $h_*>0$. Also, it is well known that the pure defect Hilbert space $\mathcal{H}_{a\neq e}$ also does not contain $(0,0)$ vacuum. Therefore, the vacuum occurs only for $a=e$, and belongs to the trivial representation.
	So, in order to obtain vacuum sector contribution to partition function, we restrict to $a=e$ and let $m_\mu^{(0)}$  be the multiplicity of $(0,0)$ primary multiplets. A primary in one such multiplet is denoted by $|\mu,a=e,i,\lambda\rangle_{(0)}$, where $i=1,\ldots,m_\mu^{(0)}$ labels the copies and
	$\lambda=1,\ldots,n_{\mu,e}$ labels the states within one copy.
	It obeys
	\begin{align}\label{ni:vacprimaryconditions}
		L_0|\mu,a=e,i,\lambda\rangle_{(0)}
		&=\bar L_0|\mu,a=e,i,\lambda\rangle_{(0)}=0\\
		L_{-1}|\mu,a=e,i,\lambda\rangle_{(0)}
		&=\bar L_{-1}|\mu,a=e,i,\lambda\rangle_{(0)}=0.
	\end{align}
	Thus, the vacuum subspace $\mathcal{H}_{a,\mu}^{\rm vac}$ is spanned by the following quotient-monomial basis which are generally non-orthogonal 
	\begin{multline}
		\mathcal H_{a,\mu}^{\rm vac}
		=\delta_{a,e}\,\mathrm{Span}\!\left\{
		\left(\prod_{\ell=2}^{\infty}L_{-\ell}^{\,n_\ell}\right)
		\left(\prod_{m=2}^{\infty}\bar L_{-m}^{\,\bar n_m}\right)
		|a,\mu,i,\lambda\rangle^{(0)}
		\right\}_{i=1,\lambda=1}^{m_{\mu}^{(0)}, n_{\mu,a}}\\\
		\equiv \delta_{a,e}\,{\rm Span}\left\{|\{\mathbf{n}\},\{\mathbf{\bar n}\};a,\mu,i,\lambda\rangle^{(0)} \right\}\Bigr|_{i=1,\lambda=1}^{m_{\mu}^{(0)}, n_{\mu,a}}\qquad n_\ell,\bar n_m\in\mathbb Z_{\geqslant0}
		\label{ni:spanhilberttube}
	\end{multline}
	where $i$ index labels the copy of the tube irrep.$-\mu$ in the defect sector$-a$ and $\lambda$ index runs within a particular copy of the irrep. from $1$ to $n_{\mu,a}$ which is analogous to label $a$ for the anomalous symmetry case, see \eqref{an:vachilbertdescendants}.
	The tube action is on $W_a^\mu$, while the Virasoro action is on $V_\mu$; in particular, the action of tube algebra operator 
	\begin{equation}\label{ni:vacprimaryaction}
		T_{a=e,I}|\mu,a=e,i,\lambda\rangle^{(0)}
		=\sum_{\sigma=1}^{n_{\mu,e}}
		[\pi_{\mu,e}(T_{a=e,I})]_{\sigma\lambda}
		|\mu,a=e,i,\sigma\rangle^{(0)},
	\end{equation}
	\begin{equation}\label{ni:tubevirasoro}
		[T_{e,I},L_n]=[T_{e,I},\bar L_n]=0.
	\end{equation}
	The vacuum contribution to the partition function defined by \eqref{ni:Ztrace} can be expanded as follows
	\begin{multline}
		Z_{a,I}^{\rm vac}(\bl,\br)
		=\delta_{a,e}\sum_{\mu}\sum_{\lambda=1}^{n_{\mu,a}}\sum_{i=1}^{m_{\mu}^{(0)}}\sum_{\{n_l\}_{l\geqslant 2}}\sum_{\{\bar n_m\}_{m\geqslant 2}} {}^{(0)}_{\rm dual}\langle \{\mathbf{n}\},\{\mathbf{\bar n}\}; \mu,a,i,\lambda|\\
		T_{a,I} e^{-\beta_L(L_0-c/24)-\br(\bar L_0-c/24)}| \{\mathbf{n}\},\{\mathbf{\bar n}\}; \mu,a,i,\lambda\rangle^{(0)}
		\label{ni:ztubeexpfur}
	\end{multline}
	The above vacuum dual basis ${}_{\rm dual}^{(0)}\langle \{\mathbf{n}\},\{\mathbf{\bar n}\}; \mu,e,i,\lambda|$ is defined as
	\begin{multline}
		{}_{\rm dual}^{(0)}\!
		\left\langle
		\{\mathbf{n}\},\{\mathbf{\bar n}\};
		\mu,e,i,\lambda
		\right|\\
		:=
		\sum_{(\{\mathbf{m}\},\{\mathbf{\bar m}\})~{\rm at~levels~ (N,\bar N)}}
		\left[
		\left(G_{\rm vac}^{(\mu\,i;N\bar N)}\right)^{-1}
		\right]_{
			(\{\mathbf{n}\},\{\mathbf{\bar n}\}),
			(\{\mathbf{m}\},\{\mathbf{\bar m}\})
		}
		{}^{(0)}\left\langle
		\{\mathbf{m}\},\{\mathbf{\bar m}\};
		\mu,e,i,\lambda
		\right| 
		\label{ni:dualdescendantbasis}
	\end{multline}
	with $n_1=\bar n_1=m_1=\bar m_1=0$. In the above equation, $(G_{\rm vac}^{(\mu\,i;N\bar N)})_{(\{\mathbf{n}\},\{\mathbf{\bar n}\}), (\{\mathbf{m}\},\{\mathbf{\bar m}\}}$ is the Gram matrix for the vacuum sector
	\begin{equation}
		\label{ni:gramdef}
		(G_{\rm vac}^{(\mu\,i;N \bar{N})})_{(\{\mathbf{m}\},\{\mathbf{\bar m}\}),(\{\mathbf{n}\},\{\mathbf{\bar n}\})}:={}^{(0)}\langle \{\mathbf{m}\},\{\mathbf{\bar m}\};\mu,e, i,\lambda|\{\mathbf{n}\},\{\mathbf{\bar n}\}; \mu,e,i,\lambda\rangle^{(0)}
	\end{equation}
	which is positive definite since we already have quotiented out the null submodule generated by $L_{-1}|\mu,i,a,\lambda\rangle^{(0)}$. In the above, $N=\sum_{k\geqslant 2} k n_k$ and $\bar N=\sum_{l \geqslant 2} l \bar{n}_l$. Eqn.\eqref{ni:dualdescendantbasis} gives rise to the condition 
	\begin{equation}
		{}_{\rm dual}^{(0)}\!
		\left\langle
		\{\mathbf{m}\},\{\mathbf{\bar m}\};
		\nu,e,j,\rho
		\middle|
		\{\mathbf{n}\},\{\mathbf{\bar n}\};
		\mu,e,i,\lambda
		\right\rangle^{(0)}=
		\delta_{\mu\nu}\delta_{ij}\delta_{\rho\lambda}
		\delta_{\mathbf{m},\mathbf{n}}
		\delta_{\mathbf{\bar m},\mathbf{\bar n}} 	\label{ni:dualdesorth}
	\end{equation}
	In eqn. \eqref{ni:ztubeexpfur}, $m_{\mu}^{(0)}$ is the number of copies of tube irrep.$-\mu$ having weight $(0,0)$. On the other hand, the action of Virasoro generators acting on the primary state $| \mu,a,i,\lambda\rangle_{(0)}$ is given by 
	\begin{align}
		\label{ni:l0ptubeaction}
		L_0^p\left(\prod_{l=2}^{\infty}L_{-l}^{n_l}\right)|\mu,e,i,\lambda\rangle^{(0)}=\left(\sum_{k=2}^{\infty}k n_k\right)^p\left(\prod_{l=2}^{\infty}L_{-l}^{n_l}\right)|\mu,e,i,\lambda\rangle^{(0)}\\
		\label{ni:l0bartubepaction}
		\bar L_0^p\left(\prod_{l=2}^{\infty}\bar L_{-l}^{\bar n_l}\right)|\mu,e,i,\lambda\rangle^{(0)}=\left(\bar \sum_{k=2}^{\infty}k \bar n_k\right)^p\left(\prod_{l=2}^{\infty}\bar L_{-l}^{\bar n_l}\right)|\mu,e,i,\lambda\rangle^{(0)}		
	\end{align}
	where $p$ is a non-negative integer. Inserting \eqref{ni:vacprimaryaction} \eqref{ni:tubevirasoro} \eqref{ni:l0ptubeaction} and \eqref{ni:l0bartubepaction} in \eqref{ni:ztubeexpfur} and using dual basis pairing \eqref{ni:dualdescendantbasis} therefore gives
	\begin{align}
		Z_{a,I}^{\rm vac}(\beta_L,\beta_R)
		&=\Tr_{\mathcal H_{a}^{\rm vac}}\!\left[
		T_{a,I}e^{-\beta_L(L_0-c/24)-\beta_R(\bar L_0-c/24)}\right]
		\nonumber\\
		&=\delta_{a,e}\,e^{\frac{c}{24}(\beta_L+\beta_R)}
		\sum_{\mu}\sum_{i=1}^{m_\mu^{(0)}}
		\sum_{\lambda,\sigma=1}^{n_{\mu,e}}
		[\pi_{\mu,e}(T_{e,I})]_{\sigma\lambda}\delta_{\lambda\sigma}\nonumber\\[-2pt]
		&\hspace{35mm}\times
		\sum_{\{n_\ell\}_{\ell\geqslant2},\{\bar n_m\}_{m\geqslant2}}
		e^{-\beta_L\sum_{\ell=2}^{\infty}\ell n_\ell
			-\beta_R\sum_{m=2}^{\infty}m\bar n_m}\\
		\label{ni:vactrace}
		&=\delta_{a,e}\,e^{\frac{c}{24}(\beta_L+\beta_R)}
		\prod_{\ell=2}^{\infty}\frac{1}{1-e^{-\ell\beta_L}}
		\prod_{m=2}^{\infty}\frac{1}{1-e^{-m\beta_R}}
		\sum_{\mu}m_\mu^{(0)}\chi_{\mu,a=e}(T_{a=e,I})
	\end{align}
	Therefore, we have 
	\begin{equation}
		Z_{a,I}^{\rm vac}(\beta_L,\beta_R)=\frac{e^{A(\beta_L+\beta_R)}}{\eta(\beta_L)\eta(\beta_R)}\delta_{a,e}\,
		(1-e^{-\beta_L})(1-e^{-\beta_R})
		\sum_{\mu}m_\mu^{(0)}
		\chi_{\mu,e}(T_{e,I}).\label{ni:vactracecalculation}
	\end{equation}
	In the above equation, $\chi_{\mu,e}(T_{e,I})$ is the tube- character defined in \eqref{ni:character}, implying
	\begin{equation}
		\label{ni:tubechrdef}
		\chi_{\mu,a}(T_{a,I})=\sum_{\lambda=1}^{n_{\mu,a}}\left[\pi_{\mu,a}(T_{a,I})\right]_{\lambda\lambda}
	\end{equation}
	The level-one generators are absent from the vacuum module. Hence, the definition of Dedekind eta in \eqref{dedef} explains the factors  $(1-e^{-\beta_L})(1-e^{-\beta_R})$. \\
	In a similar way as discussed above, it is easy to show that, from \eqref{ni:zmutrace} and \eqref{ni:Zmultiplicity}, we obtain
	\begin{equation}
		Z_{a,\mu}^{\rm vac}(\bl,\br)=\frac{e^{A(\beta_L+\beta_R)}}{\eta(\beta_L)\eta(\beta_R)}\delta_{a,e}n_{\mu,e}m_{\mu}^{(0)}(1-e^{-\beta_L})(1-e^{-\beta_R})
	\end{equation}
	where $m_{\mu}^{(0)}$ is the multiplicities of vacuum multiplets of weights $(0,0)$ transforming under tube irrep.-$\mu$ and $n_{\mu,e}$ is the number of states in each vacuum multiplet with irrep. $\mu$.
	\\[10pt]
	\textbf{\underline{Unique Vacuum}}
	\\[10pt]
	Now impose the unique normalizable vacuum. In that case, in the trivial irrep. sector $\mu_0$ of $Z(\mathcal C)$, we have
	$n_{\mu_0,a}=\delta_{a,e}$. The uniqueness condition is
	\begin{equation}\label{ni:uniquevacmultiplicity}
		\sum_{\mu:n_{\mu,e}>0}n_{\mu,e}m_\mu^{(0)}=1,
		\qquad m_{\mu_0}^{(0)}=1,\qquad
		m_\mu^{(0)}=0\quad(\mu\neq\mu_0).
	\end{equation}
	under the stated assumptions above, along with the absence of a $(0,0)$ primary in a nontrivial defect
	sector $a\neq e$, yields
	\begin{align}
		Z_{a,I}^{\rm vac}(\beta_L,\beta_R)
		&=\delta_{a,e}\chi_{\mu_0,e}(T_{e,I})
		\frac{e^{A(\beta_L+\beta_R)}}{\eta(\beta_L)\eta(\beta_R)}
		(1-e^{-\beta_L})(1-e^{-\beta_R})
		\label{ni:vacfunctionalderived}\\
		Z_{a,\mu}^{\rm vac}(\beta_L,\beta_R)
		&=\delta_{a,e}\delta_{\mu,\mu_0}
		\frac{e^{A(\beta_L+\beta_R)}}{\eta(\beta_L)\eta(\beta_R)}
		(1-e^{-\beta_L})(1-e^{-\beta_R})
		\label{ni:resolvedvacfunctionalderived}
	\end{align}
	where $\mu_0$ is the trivial tube-irreducible representation.
	\subsubsection{The Non-Vacuum Trace}
	For one copy of the $i$-th non-vacuum multiplet in sector $(\mu,a)$,
	write its primary states as $|\mu,a,i,\lambda\rangle$, with
	$\lambda=1,\ldots,n_{\mu,a}$. They have weights
	$(h_{\mu,i},\bar h_{\mu,i})$ independent of $\lambda$ and transform in the following way under tube operation
	\begin{equation}\label{ni:nonvacprimaryaction}
		T_{a,I}|\mu,a,i,\lambda\rangle
		=\sum_{\sigma=1}^{n_{\mu,a}}
		[\pi_{\mu,a}(T_{a,I})]_{\sigma\lambda}
		|\mu,a,i,\sigma\rangle.
	\end{equation}
	In the non-vacuum sector, the non-vacuum defect Hilbert space for the tube symmetry sector is the following span
	\begin{multline}\label{ni:nonvacdescendants}
		\mathcal{H}_{a,\mu}^{\rm nonvac}\equiv {\rm Span}\left\{\left(\prod_{\ell=1}^{\infty}L_{-\ell}^{\,n_\ell}\right)
		\left(\prod_{m=1}^{\infty}\bar L_{-m}^{\,\bar n_m}\right)
		|\mu,a,i,\lambda\rangle\right\}_{ \lambda=1,...,n_{\mu,a};i\in\mathcal{I}_{\mu}^{\rm nonvac}}\\
		\equiv\mathrm{Span}\left\{ \ket{\{\mathbf{n}\},\{\mathbf{\bar n}\};\mu,a,i,\lambda}\right\}_{ \lambda=1,...,n_{\mu,a};i\in\mathcal{I}_{\mu}^{\rm nonvac}}
	\end{multline}
	Here, \(\mathcal I_\mu^{\mathrm{nonvac}}\) is the index set of all non-vacuum Virasoro primary multiplets transforming under the tube irrep \(\mu\). Analogous to \eqref{an:l0action}--\eqref{an:l0barpaction}, here for the non-invertible case we write
	\begin{align}
		\label{an:l0tubeaction}
		L_0|\mu,a,i,\lambda\rangle =h_{\mu,i}|\mu,a,i,\lambda\rangle \qquad \bar L_0|\mu,a,i,\lambda\rangle=\bar h_{\mu,i} |\mu,a,i,\lambda\rangle \\
		\label{an:l0ptubeaction}
		L_0^p|\{\mathbf{n}\},\{\mathbf{\bar n}\};\mu,a,i,\lambda\rangle=\left(h_{\mu,i}+\sum_{k=1}^{\infty}k n_k\right)^p|\{\mathbf{n}\},\{\mathbf{\bar n}\};\mu,a,i,\lambda\rangle\\
		\label{an:l0tubebarpaction}
		\bar L_0^p|\{\mathbf{n}\},\{\mathbf{\bar n}\};\mu,a,i,\lambda\rangle=\left(\bar h_{\mu,i}+\sum_{k=1}^{\infty}k \bar n_k\right)^p|\{\mathbf{n}\},\{\mathbf{\bar n}\};\mu,a,i,\lambda\rangle		
	\end{align}
	Hence, from the above equations \eqref{ni:nonvacprimaryaction} to \eqref{an:l0tubebarpaction}, we similarly obtain
	\begin{align}
		Z_{a,I}^{\rm nonvac}(\beta_L,\beta_R)
		&=e^{\frac{c}{24}(\beta_L+\beta_R)}
		\prod_{\ell=1}^{\infty}\frac{1}{1-e^{-\ell\beta_L}}
		\prod_{m=1}^{\infty}\frac{1}{1-e^{-m\beta_R}}
		\nonumber\\[-2pt]
		&\hspace{100pt}\times\sum_{\mu}
		\sum_{i~{\rm nonvac}}
		e^{-\beta_Lh_{\mu,i}-\beta_R\bar h_{\mu,i}}
		\sum_{\lambda=1}^{n_{\mu,a}}
		[\pi_{\mu,a}(T_{a,I})]_{\lambda\lambda}
		\\
		&=\frac{e^{A(\beta_L+\beta_R)}}{\eta(\beta_L)\eta(\beta_R)}
		\sum_{\mu}\chi_{\mu,a}(T_{a,I})
		\sum_{i~{\rm nonvac}}
		e^{-\beta_Lh_{\mu,i}-\beta_R\bar h_{\mu,i}}
		\\
		&=\frac{e^{A(\beta_L+\beta_R)}}{\eta(\beta_L)\eta(\beta_R)}
		\sum_{\mu,n_{\mu,a>0}}
		\frac{\chi_{\mu,a}(T_{a,I})}{n_{\mu,a}}
		\sum_{i~{\rm nonvac}}n_{\mu,a}
		e^{-\beta_Lh_{\mu,i}-\beta_R\bar h_{\mu,i}}.
		\label{ni:nonvactracecalculation}
	\end{align}
	Therefore, the non-vacuum contribution to the tube-twined partition function associated with the defect sector $\mathcal{H}_a$ is written as
	\begin{multline}\label{ni:nonvacfunctionalderived}
		Z_{a,I}^{\rm nonvac}(\beta_L,\beta_R)
		=\frac{e^{A(\beta_L+\beta_R)}}{\eta(\beta_L)\eta(\beta_R)}
		\sum_{\mu:n_{\mu,a}>0}
		\frac{\chi_{\mu,a}(T_{a,I})}{n_{\mu,a}}
		\int_{t_{\mu,a}}^\infty dh
		\int_{t_{\mu,a}}^\infty d\bar h\,
		\rho_{\mu,a}(h,\bar h)e^{-\beta_Lh-\beta_R\bar h}.
	\end{multline}
	where $\rho_{\mu,a}(h,\bar h)$ defined in \eqref{ni:rho} is the density of states in the symmetry resolved sector $(\mu,a)$. The quantity $2t_{\mu,a}$ is the corresponding twist gap in each symmetry resolved sector labelled by $(\mu,a)$ which satisfies 
	\begin{equation}
		t_{\mu,a}\leqslant A
	\end{equation}
	as proved in Appendix \ref{app:twistgap}. Following the above derivation, one can easily obtain the symmetry resolved partition function for tube irrep$-\mu$ in defect sector$-a$ as defined in \eqref{ni:Zmultiplicity} and \eqref{ni:zmutrace}. It can be directly obtained from \eqref{ni:nonvacfunctionalderived} by keeping only one particular tube irrep.-$\mu$, and hence removing $\mu$-sum and replacing the operator insertion by identity, $T_{a,I}=e_a$ in \eqref{ni:nonvacfunctionalderived} 
	\begin{equation}\label{ni:resolvednonvacfunctionalderived}
		Z_{a,\mu}^{\rm nonvac}(\beta_L,\beta_R)
		=\frac{e^{A(\beta_L+\beta_R)}}{\eta(\beta_L)\eta(\beta_R)}
		\int_{t_{\mu,a}}^\infty dh
		\int_{t_{\mu,a}}^\infty d\bar h\,
		\rho_{\mu,a}(h,\bar h)e^{-\beta_Lh-\beta_R\bar h}.
	\end{equation}
	Combining \eqref{ni:vacfunctionalderived} with
	\eqref{ni:nonvacfunctionalderived} yields \eqref{ni:Zfunctional}.
	Similarly, eqn. \eqref{ni:resolvedvacfunctionalderived} and \eqref{ni:resolvednonvacfunctionalderived} yield the corresponding symmetry resolved partition function \eqref{ni:Zresolved}.

	\subsection{Anomalous Symmetries}
	\label{app:partitionanomalous}
	The defect Hilbert space $\mathcal{H}_g$ can be decomposed into several projective irrep. sectors labelled by $\gamma$ in the following way
	\begin{equation}
		\mathcal H_g=\bigoplus_\gamma\mathcal H_{g,\gamma},
		\label{an:hilbertprojective}
	\end{equation}
	Now, the trace of the partition function below is expanded as follows
	\begin{align}
		\label{an:pfanom}
		Z_{g,k}(\bl,\br)&=\Tr_{\mathcal{H}_{g}}\left[U_g(k)e^{-\beta_L(L_0-c/24)-\br(\bar L_0-c/24)}\right]\\
		\label{an:zghexp}
		&=\sum_{\gamma} \Tr_{\mathcal{H}_{g,\gamma}}\left[U_{g}(k)e^{-\beta_L(L_0-c/24)-\br(\bar L_0-c/24)}\right]\
	\end{align}
	\textbf{The~Non-vacuum~Trace}\\[10pt]
	Now, $\mathcal{H}_{g,\gamma}$ is spanned by the following basis states in the non-vacuum sector
	\begin{multline}
		\mathcal H_{g,\gamma}^{\rm nonvac}
		=\mathrm{Span}\!\left\{
		\left(\prod_{\ell=1}^{\infty}L_{-\ell}^{\,n_\ell}\right)
		\left(\prod_{m=1}^{\infty}\bar L_{-m}^{\,\bar n_m}\right)
		|g,\gamma,i,a\rangle
		\right\}_{ a=1,2,...,d_{\gamma}^{(g)};i\in\mathcal{I}_{g,\gamma}^{\rm nonvac}}\\\
		\equiv {\rm Span}\left\{|\{\mathbf{n}\},\{\mathbf{\bar n}\}; g,\gamma,i,a\rangle \right\}_{ a=1,2,...,d_{\gamma}^{(g)};i\in\mathcal{I}_{g,\gamma}^{\rm nonvac}}
		\label{an:hilbertdescendants}
	\end{multline}
	Null states are removed from these spans. In the above, \(\mathcal I_{g,\gamma}^{\mathrm{nonvac}}\) is the index set of all non-vacuum Virasoro primary multiplets transforming under the projective irrep \((g,\gamma)\). Here, $a$ is the index inside a projective multiplet that runs from $1$ to $d_{\gamma}^{(g)}$ where $d_{\gamma}^{(g)}$ is the dimension of the projective irrep. $(g,\gamma)$. Each $i$-th projective multiplet copy of the projective irrep. $(g,\gamma)$ has weights $(h_{\gamma,i},\bar h_{\gamma,i})>0$, independent of $a$. The action of $L_{-l}^{n_l}$ and $\bar{L}_{-l}^{\bar n_l}$ on the primary state $|g,\gamma,i,a\rangle$ gives descendant contributions. 
	Now, based on \eqref{an:hilbertdescendants}, \eqref{an:zghexp} is expanded further as follows
	\begin{multline}
		Z_{g,k}(\bl,\br)^{\rm nonvac}=\sum_{\gamma}\sum_{a=1}^{d_{\gamma}^{(g)}}\sum_{i~{\rm nonvac}}\sum_{n_1,n_2,\dots}\sum_{\bar n_1,\bar n_2,\dots}{}_{\rm dual}\langle \{\mathbf{n}\},\{\mathbf{\bar n}\}; g,\gamma,i,a|U_{g,\gamma}(k)\\
		\times e^{-\beta_L(L_0-c/24)-\br(\bar L_0-c/24)}| \{\mathbf{n}\},\{\mathbf{\bar n}\}; g,\gamma,i,a\rangle
		\label{an:zghexpfur}
	\end{multline}
	The above dual basis ${}_{\rm dual}\langle \{\mathbf{n}\},\{\mathbf{\bar n}\}; g,\gamma,i,a|$ is defined as
	\begin{multline}
		{}_{\rm dual}\!
		\left\langle
		\{\mathbf{n}\},\{\mathbf{\bar n}\};
		g,\gamma,i,a
		\right|\\
		:=
		\sum_{(\{\mathbf{m}\},\{\mathbf{\bar m}\})~{\rm at~levels~ (N,\bar N)}}
		\left[
		\left(G^{(g,\gamma,i;N\bar N)}\right)^{-1}
		\right]_{
			(\{\mathbf{n}\},\{\mathbf{\bar n}\}),
			(\{\mathbf{m}\},\{\mathbf{\bar m}\})
		}
		\left\langle
		\{\mathbf{m}\},\{\mathbf{\bar m}\};
		g,\gamma,i,a
		\right| 
		\label{dualdescendantbasis}
	\end{multline}
	In the above equation, $(G^{(g,\gamma,i;N\bar N)})_{(\{\mathbf{n}\},\{\mathbf{\bar n}\}), (\{\mathbf{m}\},\{\mathbf{\bar m}\}}$ is the Gram matrix defined in \eqref{gramdef} with the levels $N=\sum_{k\geqslant 1}k n_k$ and $\bar N=\sum_{l\geqslant 1} l \bar n_l$. Dual basis in \eqref{dualdescendantbasis} gives the pairing 
	\begin{equation}
		{}_{\rm dual}\!
		\left\langle
		\{\mathbf{m}\},\{\mathbf{\bar m}\};
		g,\gamma',j,b
		\middle|
		\{\mathbf{n}\},\{\mathbf{\bar n}\};
		g,\gamma,i,a
		\right\rangle=
		\delta_{\gamma\gamma'}\delta_{ij}\delta_{ab}
		\delta_{\mathbf{m},\mathbf{n}}
		\delta_{\mathbf{\bar m},\mathbf{\bar n}} 	\label{an:dualdesorth}
	\end{equation}
	In eqn. \eqref{an:zghexpfur}, $m_{\gamma}^{(g)}$ is the total number of copies of the projective irrep. $(g,\gamma)$. Now, the action of the unitary operator $U_{g}(k)$ on the state $|g,\gamma,i,a\rangle$ is given by
	\begin{equation}\label{an:primaryaction}
		U_{g}(k)|g,\gamma,i,a\rangle
		=\sum_{b=1}^{d_\gamma^{(g)}}
		[\pi_\gamma^{(g)}(U_{g}(k))]_{ba}|g,\gamma,i,b\rangle,
		\qquad [U_{g}(k),L_n]=[U_{g}(k),\bar L_n]=0.
	\end{equation}
	In the above, $\pi_{\gamma}^{(g)}(U_{g,\gamma}(k))$ represents the matrix representation of the unitary operator $U_{g,\gamma}(k)$. On the other hand, the action of Virasoro generators acting on the primary state $|g,\gamma,i,a\rangle$ is given by 
	\begin{align}
		\label{an:l0action}
		L_0|g,\gamma,i,a\rangle =h_{\gamma,i}|g,\gamma,i,a\rangle &\qquad \bar L_0|g,\gamma,i,a\rangle=\bar h_{\gamma,i} |g,\gamma,i,a\rangle \\
		\label{an:l0paction}
		L_0^p|\{\mathbf{n}\},\{\mathbf{\bar n}\};g,\gamma,i,a\rangle&=\left(h_{\gamma,i}+\sum_{k=1}^{\infty}k n_k\right)^p|\{\mathbf{n}\},\{\mathbf{\bar n}\};g,\gamma,i,a\rangle\\
		\label{an:l0barpaction}
		\bar L_0^p|\{\mathbf{n}\},\{\mathbf{\bar n}\};g,\gamma,i,a\rangle&=\left(\bar h_{\gamma,i}+\sum_{k=1}^{\infty}k \bar n_k\right)^p|\{\mathbf{n}\},\{\mathbf{\bar n}\};g,\gamma,i,a\rangle		
	\end{align}
	Now, using \eqref{an:primaryaction}--\eqref{an:l0barpaction},the non-vacuum part therefore becomes
	\begin{multline}
		Z_{g,k}^{\rm nonvac}(\beta_L,\beta_R)
		=e^{\frac{c}{24}(\beta_L+\beta_R)}
		\prod_{\ell=1}^{\infty}\frac{1}{1-e^{-\ell\beta_L}}
		\prod_{m=1}^{\infty}\frac{1}{1-e^{-m\beta_R}}\\[-2pt]
		\quad\times\sum_\gamma\sum_{i~{\rm nonvac}}
		\chi_\gamma^{(g)}(k)
		e^{-\beta_Lh_{\gamma,i}-\beta_R\bar h_{\gamma,i}}
		\label{an:zghnvexp}
	\end{multline}
	where $\chi_{\gamma}^{(g)}(k)$ is the character obtained from the definition 
	\begin{equation}
		\label{chidefano}
		\chi_{\gamma}^{(g)}(k)=\sum_{b=1}^{d_{\gamma}^{(g)}}\left[\pi_{\gamma}^{(g)}(U_g(k))\right]_{bb}
	\end{equation}
	Then, \eqref{an:zghnvexp} is further expressed as follows
	\begin{align}
		Z_{g,k}^{\rm nonvac}(\beta_L,\beta_R)&=\frac{e^{A(\beta_L+\beta_R)}}{\eta(\beta_L)\eta(\beta_R)}
		\sum_\gamma\frac{\chi_\gamma^{(g)}(k)}{d_\gamma^{(g)}}
		\sum_{i~{\rm nonvac}}d_\gamma^{(g)}
		e^{-\beta_Lh_{\gamma,i}-\beta_R\bar h_{\gamma,i}}
		\nonumber\\
		&=\frac{e^{A(\beta_L+\beta_R)}}{\eta(\beta_L)\eta(\beta_R)}
		\sum_\gamma\frac{\chi_\gamma^{(g)}(k)}{d_\gamma^{(g)}}
		\int_{t_\gamma^{(g)}}^\infty dh
		\int_{t_\gamma^{(g)}}^\infty d\bar h\,
		\rho_\gamma^{(g)}(h,\bar h)e^{-\beta_Lh-\beta_R\bar h}.
		\label{an:nonvactracecalculation}
	\end{align}
	In the last step, to derive \eqref{an:nonvactracecalculation}, we used \eqref{an:density}. Similarly, one can easily obtain the symmetry resolved partition function for the projective irrep$-\alpha$ in defect sector$-g$ as defined in \eqref{an:zalphag} by retaining only $\gamma=\alpha$ summand and replacing the insertion by identity in \eqref{an:nonvactracecalculation} that yields 
	\begin{equation}
		Z_{\alpha}^{(g),\rm nonvac}(\bl,\br)= \frac{e^{A(\beta_L+\beta_R)}}{\eta(\bl)\eta(\br)}\int_{t_{\alpha}^{(g)}}^{\infty} dh \int_{t_{\alpha}^{(g)}}^{\infty} d\bar h \rho_{\alpha}^{(g)}(h,\bar h)e^{-\bl h-\br \bar h}
		\label{an:resnvpf}
	\end{equation}
	where $\rho_{\alpha}^{(g)}(h,\bar h)$ is the state counting density of states in the projective symmetry sector $(g,\alpha)$ as defined in \eqref{an:density} and $2t_{\alpha}^{(g)}$ is the twist gap in the $\omega_g$-projective irrep. sector satisfying the bound \eqref{tg:tgbound}. Comparing \eqref{an:nonvactracecalculation} and \eqref{an:resnvpf}, we obtain the non-vacuum part of \eqref{an:primrel}, the vacuum terms are included below.
	
	Now, we derive the functional form of the partition functions for the non-vacuum and vacuum sectors separately.
	\\[10pt]
	\textbf{The Vacuum Trace}\\[10pt]
	We have proved in Appendix \ref{absvacanom} that for defect Hilbert space $\mathcal{H}_{g\neq e}$, there are no Virasoro primaries of weights $(0,h_*)$ and $(h_*,0)$ with $h_*>0$. Also, it is well known that the pure defect Hilbert space $\mathcal{H}_{g\neq e}$ also does not contain $(0,0)$ vacuum. Therefore, considering a unique vacuum with weights $(0,0)$, the vacuum Hilbert space is nontrivial  only for the untwisted sector $g=e$, which belongs to the trivial representation $\alpha=\alpha_0$. The vacuum Hilbert space is spanned by the quotient-monomial basis states, which are generally not orthogonal
	\begin{multline}
		\mathcal H_{g,\gamma}^{\rm vac}
		=\mathrm{Span}\!\left\{\delta_{g,e}\delta_{\gamma,\alpha_0}
		\left(\prod_{\ell=2}^{\infty}L_{-\ell}^{\,n_\ell}\right)
		\left(\prod_{m=2}^{\infty}\bar L_{-m}^{\,\bar n_m}\right)
		|g=e,\gamma=\alpha_0,i=1,a=1\rangle_{(0)}
		\right\}\\\
		\equiv {\rm Span}\left\{\delta_{g,e}\delta_{\gamma,\alpha_0}|\{\mathbf{n}\},\{\mathbf{\bar n}\}; 0\rangle \right\}
		\label{an:vachilbertdescendants}
	\end{multline}
	The trace in this basis uses the dual defined by the inverse vacuum Gram matrix at each pair of levels, after imposing $n_1=\bar n_1=0$. The unique vacuum supplies one primary; the non-vacuum multiplicities $m_\gamma^{(g)}$ do not enter this span. 
	The vacuum primary additionally satisfies
	\begin{equation}
		L_{0}\ket{0} = \bar L_{0}\ket{0}=0\qquad L_{-1}\ket{0} = \bar L_{-1}\ket{0}=0
	\end{equation}
	Proceeding in a similar fashion as for the nonvacuum sector, we obtain the vacuum contribution to the twisted twinned partition function  $Z_{g,k}(\bl,\br)$ defined in \eqref{an:pfanom} 
	\begin{align}
		Z_{g,k}^{\rm vac}(\beta_L,\beta_R)
		&=\delta_{g,e}\,e^{\frac{c}{24}(\beta_L+\beta_R)}
		\prod_{\ell=2}^{\infty}\frac{1}{1-e^{-\ell\beta_L}}
		\prod_{m=2}^{\infty}\frac{1}{1-e^{-m\beta_R}}
		\nonumber\\
		&=\delta_{g,e}\,
		\frac{e^{A(\beta_L+\beta_R)}}{\eta(\beta_L)\eta(\beta_R)}
		(1-e^{-\beta_L})(1-e^{-\beta_R}).
		\label{an:vactracecalculation}
	\end{align}
	where in order to obtain the above result, we used $\chi_{\alpha_0}^{(e)}(k)=1$ where $\chi_{\alpha}^{(g)}(k)$ is the projective character defined in \eqref{chidefano}. Expanding the trace in \eqref{an:zalphag} in a similar way, one obtains
	\begin{equation}
		Z_{\alpha}^{(g),\rm vac}(\bl,\br)=\frac{e^{A(\beta_L+\beta_R)}}{\eta(\bl)\eta(\br)}\delta_{g,e}\delta_{\alpha,\alpha_0}\,d_{\alpha}^{(g)}(1-e^{-\beta_L})(1-e^{-\beta_R}),\qquad d_{\alpha_0}^{(e)}=1
		\label{an:resvacpf}
	\end{equation}
	where $\alpha_0$ is the trivial ordinary irrep. in the untwisted sector $g=e$, the vacuum term vanishes for $g \neq e$. Adding \eqref{an:resnvpf} and \eqref{an:resvacpf} and inserting $d_{\alpha_0}^{(e)}=1$ gives
	\begin{multline}
		Z_{\alpha}^{(g)}(\bl,\br)=\frac{e^{A(\beta_L+\beta_R)}}{\eta(\bl)\eta(\br)}\Biggl[\delta_{g,e}\delta_{\alpha,\alpha_0}\,(1-e^{-\beta_L})(1-e^{-\beta_R})\\
		+\int_{t_{\alpha}^{(g)}}^{\infty} dh \int_{t_{\alpha}^{(g)}}^{\infty} d\bar h \rho_{\alpha}^{(g)}(h,\bar h)e^{-\bl h-\br \bar h}\Biggr]
		\label{an:resnvpfull}
	\end{multline}
	as written in \eqref{an:Zresolved}. Adding \eqref{an:vactracecalculation} and
	\eqref{an:nonvactracecalculation} gives \eqref{an:Zfunctional} as we rewrite below \\[-15pt]
	\begin{multline}
		Z_{g,k}(\bl,\br)=\frac{e^{A(\beta_L+\beta_R)}}{\eta(\beta_L)\eta(\beta_R)}\left[\delta_{g,e}
		(1-e^{-\beta_L})(1-e^{-\beta_R})\right.
		\\
		\left.+
		\sum_\gamma\frac{\chi_\gamma^{(g)}(k)}{d_\gamma^{(g)}}
		\int_{t_\gamma^{(g)}}^\infty dh
		\int_{t_\gamma^{(g)}}^\infty d\bar h\,
		\rho_\gamma^{(g)}(h,\bar h)e^{-\beta_Lh-\beta_R\bar h}\right]
		\label{an:tracefull}
	\end{multline}
	\subsection{Non-Anomalous Symmetries}\label{partnonanom}
	Here we recover the partition functions for the non-anomalous symmetries by taking the anomalous case and specializing to a trivial anomaly class. To obtain the non-anomalous theory, we set the underlying three-cocycle to the trivial representative $\omega\equiv1$. This implies $\omega_g\equiv1$ for every $g$. The identifications are
	\begin{equation}
		\label{nonred}
		Z_{e,k}(\bl,\br)|_{\omega=1}=Z^k(\beta_L,\beta_R),\qquad
		Z_\alpha^{(e)}(\bl,\br)|_{\omega=1}=Z_\alpha(\beta_L,\beta_R),
	\end{equation}
	\begin{equation}
		\nonumber
		Z_{g,e}(\bl,\br)|_{\omega=1}=Z_g(\beta_L,\beta_R)
	\end{equation}
	Using \eqref{nonred} in \eqref{an:resnvpfull} and \eqref{an:tracefull}, we immediately obtain the functional expression of the partition functions $Z^g$ and $Z_{\alpha}$ for the non-anomalous case, as given by \eqref{zupl} and \eqref{zalpha} respectively, with the identification $t_{\alpha}^{(e)}=t_{\alpha}$ and $T=\min_{\alpha}t_{\alpha}$.
	 Substituting \(\epsilon_S^\omega=1\) along with $g=e$ reduces Equation \eqref{an:S} to modular covariance for non-anomalous groups. Setting $k=e$ in \eqref{an:tracefull} gives \eqref{zdwnl} with
	\begin{equation}
		\label{an:nonanom}
		\mathcal{T}(g)=\min_{\gamma\in {\rm Irr}_{\omega_g=1}(C_G(g))}(t_{\gamma}^{(g)}) \qquad \rho_g(h,\bar h)=\sum_{\gamma\in {\rm Irr}_{\omega_g=1}(C_G(g))} \rho_{\gamma}^{(g)}(h,\bar h)
	\end{equation}
	where ${\rm Irr}_{\omega_g=1}(C_G(g))$ is the set of ordinary irreducible representations of $C_G(g)$ satisfying 
	\begin{equation}
		\label{an:nanommult}
		\pi_{\gamma,(g)}(k_1)\pi_{\gamma,(g)}(k_2)=\pi_{\gamma,(g)}(k_1 k_2)\qquad k_1,k_2 \in C_G(g)
	\end{equation}
	Here, $\pi_{\gamma,(g)}(k)$ is the matrix representation of the group operation $k$ in the $(\gamma,(g))$ sector.

	\bibliographystyle{JHEP}
	
	\bibliography{refs}

\providecommand{\href}[2]{#2}\begingroup\raggedright\begin{thebibliography}{10}

\bibitem{Cardy1986}
J.~L. Cardy, \emph{Operator content of two-dimensional conformally invariant
  theories}, \href{http://dx.doi.org/10.1016/0550-3213(86)90552-3}{\emph{Nucl.
  Phys. B} {\bf 270} (1986) 186--204}.

\bibitem{Kraus_2017}
P.~Kraus and A.~Maloney, \emph{A cardy formula for three-point coefficients or
  how the black hole got its spots},
  \href{http://dx.doi.org/10.1007/jhep05(2017)160}{\emph{Journal of High Energy
  Physics} {\bf 2017} (May, 2017) }.

\bibitem{Cardy_2017}
J.~Cardy, A.~Maloney and H.~Maxfield, \emph{A new handle on three-point
  coefficients: Ope asymptotics from genus two modular invariance},
  \href{http://dx.doi.org/10.1007/jhep10(2017)136}{\emph{Journal of High Energy
  Physics} {\bf 2017} (Oct., 2017) }.

\bibitem{Das:2017cnq}
D.~Das, S.~Datta and S.~Pal, \emph{Universal asymptotics of three-point
  coefficients from elliptic representation of virasoro blocks},
  \href{http://dx.doi.org/10.1103/PhysRevD.98.101901}{\emph{Phys. Rev. D} {\bf
  98} (2018) 101901}, [\href{http://arxiv.org/abs/1712.01842}{{\tt
  1712.01842}}].

\bibitem{MukhametzhanovZhiboedov}
B.~Mukhametzhanov and A.~Zhiboedov, \emph{Modular invariance, tauberian
  theorems and microcanonical entropy},
  \href{http://dx.doi.org/10.1007/JHEP10(2019)261}{\emph{JHEP} {\bf 10} (2019)
  261}, [\href{http://arxiv.org/abs/1904.06359}{{\tt 1904.06359}}].

\bibitem{Mukhametzhanov_2020}
B.~Mukhametzhanov and S.~Pal, \emph{Beurling-selberg extremization and modular
  bootstrap at high energies},
  \href{http://dx.doi.org/10.21468/scipostphys.8.6.088}{\emph{SciPost Physics}
  {\bf 8} (2020) }.

\bibitem{PalSun2020}
S.~Pal and Z.~Sun, \emph{High energy modular bootstrap, global symmetries and
  defects}, \href{http://dx.doi.org/10.1007/JHEP08(2020)064}{\emph{JHEP} {\bf
  08} (2020) 064}, [\href{http://arxiv.org/abs/2004.12557}{{\tt 2004.12557}}].

\bibitem{Pal_2020}
S.~Pal and Z.~Sun, \emph{Tauberian-cardy formula with spin},
  \href{http://dx.doi.org/10.1007/jhep01(2020)135}{\emph{Journal of High Energy
  Physics} {\bf 2020} (Jan., 2020) }.

\bibitem{Ganguly_2020}
S.~Ganguly and S.~Pal, \emph{Bounds on the density of states and the spectral
  gap in cft$_2$},
  \href{http://dx.doi.org/10.1103/PhysRevD.101.106022}{\emph{Phys. Rev. D} {\bf
  101} (2020) 106022}, [\href{http://arxiv.org/abs/1905.12636}{{\tt
  1905.12636}}].

\bibitem{HarlowOoguri2021}
D.~Harlow and H.~Ooguri, \emph{A universal formula for the density of states in
  theories with finite-group symmetry},
  \href{http://dx.doi.org/10.1088/1361-6382/ac5db2}{\emph{Class. Quant. Grav.}
  {\bf 39} (2022) 134003}, [\href{http://arxiv.org/abs/2109.03838}{{\tt
  2109.03838}}].

\bibitem{cao2023}
W.~Cao, T.~Melia and S.~Pal, \emph{Universal fine grained asymptotics of free
  and weakly coupled quantum field theory},  2023.

\bibitem{Benjamin_2019}
N.~Benjamin, H.~Ooguri, S.-H. Shao and Y.~Wang, \emph{Light-cone modular
  bootstrap and pure gravity},
  \href{http://dx.doi.org/10.1103/physrevd.100.066029}{\emph{Physical Review D}
  {\bf 100} (2019) }.

\bibitem{PQRychkov}
S.~Pal, J.~Qiao and S.~Rychkov, \emph{Twist accumulation in conformal field
  theory: A rigorous approach to the lightcone bootstrap},
  \href{http://dx.doi.org/10.1007/s00220-023-04767-w}{\emph{Commun. Math.
  Phys.} {\bf 402} (2023) 2169--2214},
  [\href{http://arxiv.org/abs/2212.04893}{{\tt 2212.04893}}].

\bibitem{Pal_2024}
S.~Pal and J.~Qiao, \emph{Lightcone modular bootstrap and tauberian theory: A
  cardy-like formula for near-extremal black holes},
  \href{http://dx.doi.org/10.1007/s00023-024-01441-2}{\emph{Annales Henri
  Poincaré} (May, 2024) }.

\bibitem{PalQiaoRees2025}
S.~Pal, J.~Qiao and B.~C. van Rees, \emph{Universality of the microcanonical
  entropy at large spin}, {\emph{Commun. Math. Phys.} (2025) },
  [\href{http://arxiv.org/abs/2505.02897}{{\tt 2505.02897}}].

\bibitem{Anand_2026}
H.~Anand, N.~Benjamin, V.~Kumar, S.~Minwalla, J.~Mukherjee, S.~Pal et~al.,
  \emph{Semi-universality of cft$_d$ entropy at large spin},
  \href{http://dx.doi.org/10.21468/scipostphys.21.2.042}{\emph{SciPost Physics}
  {\bf 21} (Aug., 2026) }.

\bibitem{Hellerman2009}
S.~Hellerman, \emph{A universal inequality for cft and quantum gravity},
  \href{http://dx.doi.org/10.1007/JHEP08(2011)130}{\emph{JHEP} {\bf 08} (2011)
  130}, [\href{http://arxiv.org/abs/0902.2790}{{\tt 0902.2790}}].

\bibitem{benedetti2024}
V.~Benedetti, H.~Casini, Y.~Kawahigashi, R.~Longo and J.~M. Magan,
  \emph{Modular invariance as completeness},  2024.

\bibitem{Mag_n_2021}
J.~M. Magán, \emph{Proof of the universal density of charged states in qft},
  \href{http://dx.doi.org/10.1007/jhep12(2021)100}{\emph{Journal of High Energy
  Physics} {\bf 2021} (Dec., 2021) }.

\bibitem{Lin:2022etc}
Y.-H. Lin, M.~Okada, S.~Seifnashri and Y.~Tachikawa, \emph{Asymptotic density
  of states in 2d cfts with non-invertible symmetries},
  \href{http://dx.doi.org/10.1007/JHEP03(2023)094}{\emph{JHEP} {\bf 03} (2023)
  094}, [\href{http://arxiv.org/abs/2208.05495}{{\tt 2208.05495}}].

\bibitem{Chang:2018iay}
C.-M. Chang, Y.-H. Lin, S.-H. Shao, Y.~Wang and X.~Yin, \emph{Topological
  defect lines and renormalization group flows in two dimensions},
  \href{http://dx.doi.org/10.1007/JHEP01(2019)026}{\emph{JHEP} {\bf 01} (2019)
  026}, [\href{http://arxiv.org/abs/1802.04445}{{\tt 1802.04445}}].

\bibitem{Lin2019}
Y.-H. Lin and S.-H. Shao, \emph{Anomalies and bounds on charged operators},
  \href{http://dx.doi.org/10.1103/physrevd.100.025013}{\emph{Physical Review D}
  {\bf 100} (2019) }.

\bibitem{CollierLinYin2016}
S.~Collier, Y.-H. Lin and X.~Yin, \emph{Modular bootstrap revisited},
  \href{http://dx.doi.org/10.1007/JHEP09(2018)061}{\emph{JHEP} {\bf 09} (2018)
  061}, [\href{http://arxiv.org/abs/1608.06241}{{\tt 1608.06241}}].

\bibitem{BenjaminU1}
N.~Benjamin, H.~Ooguri, S.-H. Shao and Y.~Wang, \emph{Twist gap and global
  symmetry in two dimensions},
  \href{http://dx.doi.org/10.1103/PhysRevD.101.106026}{\emph{Phys. Rev. D} {\bf
  101} (2020) 106026}, [\href{http://arxiv.org/abs/2003.02844}{{\tt
  2003.02844}}].

\bibitem{Petkova_2001}
V.~B. Petkova and J.-B. Zuber, \emph{Generalised twisted partition functions},
  \href{http://dx.doi.org/10.1016/S0370-2693(01)00276-3}{\emph{Phys. Lett. B}
  {\bf 504} (2001) 157--164}, [\href{http://arxiv.org/abs/hep-th/0011021}{{\tt
  hep-th/0011021}}].

\bibitem{hormander}
L.~H{\"o}rmander, \emph{The Analysis of Linear Partial Differential Operators
  I: Distribution Theory and Fourier Analysis}.
\newblock Classics in Mathematics. Springer Berlin Heidelberg, 2015.

\bibitem{Banados_1992}
M.~Ba{\~n}ados, C.~Teitelboim and J.~Zanelli, \emph{Black hole in
  three-dimensional spacetime},
  \href{http://dx.doi.org/10.1103/physrevlett.69.1849}{\emph{Physical Review
  Letters} {\bf 69} (1992) 1849–1851}.

\bibitem{Strominger1998}
A.~Strominger, \emph{Black hole entropy from near-horizon microstates},
  \href{http://dx.doi.org/10.1088/1126-6708/1998/02/009}{\emph{JHEP} {\bf 02}
  (1998) 009}, [\href{http://arxiv.org/abs/hep-th/9712251}{{\tt
  hep-th/9712251}}].

\bibitem{MaloneyWitten}
A.~Maloney and E.~Witten, \emph{Quantum gravity partition functions in three
  dimensions}, \href{http://dx.doi.org/10.1007/JHEP02(2010)029}{\emph{JHEP}
  {\bf 02} (2010) 029}, [\href{http://arxiv.org/abs/0712.0155}{{\tt
  0712.0155}}].

\bibitem{HartmanKellerStoica}
T.~Hartman, C.~A. Keller and B.~Stoica, \emph{Universal spectrum of 2d
  conformal field theory in the large c limit},
  \href{http://dx.doi.org/10.1007/JHEP09(2014)118}{\emph{JHEP} {\bf 09} (2014)
  118}, [\href{http://arxiv.org/abs/1405.5137}{{\tt 1405.5137}}].

\bibitem{qualls2015}
J.~D. Qualls, \emph{Universal bounds on operator dimensions in general 2d
  conformal field theories},  2015.

\bibitem{Collier_2018}
S.~Collier, P.~Kravchuk, Y.-H. Lin and X.~Yin, \emph{Bootstrapping the spectral
  function: on the uniqueness of liouville and the universality of btz},
  \href{http://dx.doi.org/10.1007/jhep09(2018)150}{\emph{Journal of High Energy
  Physics} {\bf 2018} (2018) }.

\bibitem{Gliozzi_2020}
F.~Gliozzi, \emph{Modular bootstrap, elliptic points, and quantum gravity},
  \href{http://dx.doi.org/10.1103/physrevresearch.2.013327}{\emph{Physical
  Review Research} {\bf 2} (Mar., 2020) }.

\bibitem{Ghosh_2020}
A.~Ghosh, H.~Maxfield and G.~J. Turiaci, \emph{A universal schwarzian sector in
  two-dimensional conformal field theories},
  \href{http://dx.doi.org/10.1007/jhep05(2020)104}{\emph{Journal of High Energy
  Physics} {\bf 2020} (May, 2020) }.

\bibitem{Dey:2024nje}
I.~Dey, S.~Pal and J.~Qiao, \emph{{A universal inequality on the unitary 2D CFT
  partition function}},  \href{http://arxiv.org/abs/2410.18174}{{\tt
  2410.18174}}.

\bibitem{Benjamin_2016}
N.~Benjamin, E.~Dyer, A.~L. Fitzpatrick and S.~Kachru, \emph{Universal bounds
  on charged states in 2d cft and 3d gravity},
  \href{http://dx.doi.org/10.1007/jhep08(2016)041}{\emph{Journal of High Energy
  Physics} {\bf 2016} (Aug., 2016) }.

\bibitem{kraus2006}
P.~Kraus, \emph{Lectures on black holes and the ${\rm ads_3 / cft_2}$
  correspondence},  2006.

\bibitem{Das_2017}
D.~Das, S.~Datta and S.~Pal, \emph{Charged structure constants from
  modularity}, \href{http://dx.doi.org/10.1007/jhep11(2017)183}{\emph{Journal
  of High Energy Physics} {\bf 2017} (Nov., 2017) }.

\end{thebibliography}\endgroup

\end{document}